\documentclass[journal]{IEEEtran}

\usepackage[T1]{fontenc}
\usepackage{amsthm,amsmath}
\usepackage{amssymb, amsfonts}
\usepackage{mathtools}
\usepackage{graphicx}
\usepackage{float}
\usepackage{booktabs}
\usepackage{multirow}
\usepackage{enumitem}
\usepackage{cite}
\usepackage{url}
\usepackage{comment}
\usepackage{tabularx}
\usepackage[table]{xcolor}
\usepackage{diagbox}
\usepackage{lscape}
\usepackage{algorithm}
\usepackage{algpseudocode}
\usepackage[acronym]{glossaries}
\newacronym{tbps}{Tbps}{terabit-per-second}
\newacronym{thz}{THz}{terahertz}
\newacronym{mimo}{MIMO}{multiple-input multiple-output}
\newacronym{um-mimo}{UM-MIMO}{ultra-massive multiple-input multiple-output}
\newacronym{pdf}{PDF}{probability density function}
\newacronym{ber}{BER}{bit-error rate}
\newacronym{mg}{MG}{mixture of gamma}
\newacronym{gm}{GM}{Gaussian mixture}
\newacronym{pep}{PEP}{pairwise error probability}
\newacronym{los}{LoS}{line-of-sight}
\newacronym{nlos}{NLoS}{non-LoS}
\newacronym{aosas}{AoSAs}{array of subarrays}
\newacronym{ofdm}{OFDM}{orthogonal frequency division multiplexing}
\newacronym{ml}{ML}{maximum-likelihood}
\newacronym{nf}{NF}{near-field}
\newacronym{ff}{FF}{far-field}
\newacronym{fpga}{FPGA}{field programmable gate arrays}
\newacronym{mmse}{MMSE}{minimum-mean-square-error}
\newacronym{svm}{SVM}{support-vector-machine}
\newacronym{sic}{SIC}{successive-interference-cancellation}
\newacronym{qrd}{QRD}{QR decompostion}
\newacronym{sqrd}{SQRD}{sorted-QR decompostion}
\newacronym{air}{AIR}{achievable information rate}
\newacronym{zf}{ZF}{zero-forcing}
\newacronym{sd}{SD}{sphere-decoding}
\newacronym{ttd}{TTD}{true-time-delay}
\newacronym{wm}{WM}{Wishart matrix}
\newacronym{lord}{LORD}{layered orthogonal lattice detector}
\newacronym{g-lord}{G-LORD}{global layered orthogonal lattice detector}
\newacronym{v-lord}{V-LORD}{vector-based LORD}
\newacronym{ssd}{SSD}{subspace detector}
\newacronym{pml}{PML}{punctured-ML}
\newacronym{flops}{FLOPs}{floating-point operations}
\newacronym{lr}{LR}{lattice reduction}
\newacronym{snr}{SNR}{signal-to-noise ratio}
\newacronym{llr}{LLR}{log likelihood ratio}
\newacronym{qpsk}{QPSK}{quadrature phase shift keying}
\newacronym{bpsk}{BPSK}{binary phase shift keying}
\newacronym{sa}{SA}{subarray}
\newacronym{sc}{SC}{single carrier}
\newacronym{mc}{MC}{multi carrier}
\newacronym{ae}{AE}{antenna element}
\newacronym{csi}{CSI}{channel state information}
\newacronym{swm}{SWM}{spherical wave model}
\newacronym{pwm}{PWM}{planar wave model}
\newacronym{hspwm}{HSPWM}{hybrid spherical-planar wave model}
\newacronym{so}{SO}{soft-output}
\newacronym{radd}{RADD}{real addition}
\newacronym{mgf}{MGF}{moment generating function}
\newacronym{rmul}{RMUL}{real multiplication}
\newacronym{kpi}{KPI}{key performance indicators}
\newacronym{v-blast}{V-BLAST}{vertical-bell laboratories layered space-time}
\newacronym{plr}{PLR}{partial lattice reduction}
\newacronym{sqld}{SQLD}{sorted-QR layered detector}
\newacronym{op}{OP}{outage probability}
\newacronym{cc}{CC}{channel capacity}
\newacronym{tx}{TX}{transmitter}
\newacronym{rx}{RX}{receiver}

\newacronym{ostbc}{OSTBC}{orthogonal space-time block coding}

\newacronym{awgn}{AWGN}{additive white Gaussian noise}
\newacronym{cbm}{CBM}{carrier based modulation}
\newacronym{i/o}{I/O}{input and output}
\newacronym{cdf}{CDF}{cumulative distribution function}
\newacronym{cd}{CD}{chase detector}
\newacronym{iid}{i.i.d.}{independent and identically distributed}
\newacronym{inid}{i.n.i.d.}{independent and non-identically distributed}

\newacronym{mmwave}{mmWave}{millimetre waves}
\newacronym{m-psk}{$M$-PSK}{$M$-ary Phase Shift Keying}
\newacronym{m-qam}{$M$-QAM}{$M$-ary Quadrature Amplitude Modulation}
\newacronym{pbm}{PBM}{Pulse Based Modulation}
\newacronym{psd}{PSD}{Power Spectral Density}
\newacronym{mrc}{MRC}{maximum ratio combining}
\newacronym{ris}{RIS}{reconfigurable intelligent surfaces}

\newacronym{rv}{RV}{random variable}
\newacronym{rf}{RF}{radio frequency}
\newacronym{mpc}{MPC}{multi path component}
\newacronym{fsd}{FSD}{fixed sphere decoding}
\newacronym{lll}{LLL}{
Lenstra–Lenstra–Lovász}
\newacronym{clll}{CLLL}{Complex Lenstra–Lenstra–Lovász}
\newacronym{qam}{QAM}{quadratic amplitude modulation}
\newacronym{aoa}{AoA}{angle of arrival}
\newacronym{aod}{AoD}{angle of departure}
\newacronym{toa}{ToA}{time of arrival}
\newacronym{hiho}{HIHO}{hard input hard output}
\newacronym{siso}{SISO}{single input single output}
\newacronym{ldpc}{LDPC}{low-density parity-check}
\newacronym{lte}{LTE}{long term evolution}

\newacronym{pn}{PN}{phase noise}

\usepackage[caption=false,font=footnotesize]{subfig}
\usepackage{cases}
\usepackage{units}
\usepackage{dsfont}
\usepackage{hyperref}
\usepackage{newtxtext,newtxmath}
\usepackage{mwe} 
\usepackage[final]{microtype}
\usepackage{balance}  

\mathchardef\mhyphen="2D

\newcommand{\Hpow}{{\sf H}}
\newcommand{\Tpow}{{\sf T}}

\newcommand{\Invpow}{{\sf -1}}
\newcommand{\Strpow}{{\sf *}}
\newcommand{\mbf}[1]{\mathbf{#1}}

\newcommand{\nth}[1]{{#1}{\text{th}}}
\newcommand{\abs}[1]{\left|{#1}\right|}
\newcommand{\norm}[1]{\left\|{#1}\right\|}

\newcommand{\om}{\omega}
\newcommand{\sig}{\varsigma}

\newtheorem{proposition}{\textbf{Proposition}}
\newtheorem{corollary}{\textbf{Corollary}}

\newtheorem{remark}{\textbf{Remark}}

\newtheorem{theorem}{Theorem}

\makeatletter
\def\BState{\State\hskip-\ALG@thistlm}
\makeatother

\DeclareFontFamily{U}{mathx}{\hyphenchar\font45}
\DeclareFontShape{U}{mathx}{m}{n}{
      <-> mathx10
      }{}
\DeclareSymbolFont{mathx}{U}{mathx}{m}{n}
\DeclareMathAccent{\widecheck}{0}{mathx}{"71}

\begin{document}

\title{Performance Analysis of MIMO Systems Under Generalized Terahertz Fading}

\author{Hakim~Jemaa,~\IEEEmembership{Graduate Student Member,~IEEE},
        Hadi~Sarieddeen,~\IEEEmembership{Senior Member,~IEEE},
        Jihad~Fahs,~\IEEEmembership{Senior Member,~IEEE},
        Almutasem~Bellah~Enad,~\IEEEmembership{Graduate Student Member,~IEEE},
        Mohamed-Slim~Alouini,~\IEEEmembership{Fellow,~IEEE},
        and~Tareq~Y.~Al-Naffouri,~\IEEEmembership{Fellow,~IEEE}
\thanks{This work was supported by King Abdullah University of Science and Technology (KAUST) (Awards ORFS-CRG12-2024-6478 and ORFS-KAUST-5847), and partially by the AUB University Research Board and the Center Incubator Program of the Maroun Semaan Faculty of Engineering and Architecture (MSFEA). H.~Jemaa, M.-S.~Alouini, and T.~Y.~Al-Naffouri are with the Computer, Electrical and Mathematical Sciences and Engineering Division, KAUST, Saudi Arabia, 23955-6900 (\{hakim.jemaa; slim.alouini; tareq.alnaffouri\}@kaust.edu.sa). H.~Sarieddeen and J.~Fahs are with the Electrical and Computer Engineering (ECE) Department, AUB, Lebanon (\{hadi.sarieddeen; jihad.fahs\}@aub.edu.lb).
A.~B.~Enad is with the Department of ECE, University of Alberta, Canada (almutasem.enad@ualberta.ca).}
}

\maketitle
\begin{abstract}

We develop an analytical framework for terahertz (THz)-band multiple-input multiple-output (MIMO) systems. We start by proposing a new approach to determine the distribution of the sum of squared mixture-based random variables. We then derive novel expressions for the distribution of the squared Frobenius norm of the channel matrix, incorporating mixture gamma, Gaussian mixture, and $\alpha$--$\mu$ fading models motivated by indoor and outdoor THz measurements. Building on these results, we provide lower bounds on the pairwise error probability and analyze bit error rate, outage probability, and ergodic spectral efficiency under various configurations. The analytical results are evaluated using experimentally verified THz channel models. The proposed approximations remain applicable across different correlation models, including Kronecker and Weichselberger structures, extending their applicability to diverse MIMO setups. The analytical evaluations closely agree with their empirical counterparts, while the high-\gls{snr} analysis characterizes the decay of the pairwise error probability lower bounds and the growth of ergodic spectral efficiency.
\end{abstract}


\section{Introduction}

The \gls{thz} band ($\unit[0.1\text{--}10]{\gls{thz}}$) is expected to play a key role in future wireless systems~\cite{akyildiz2022terahertz}. Its abundant spectrum enables \gls{tbps}-level rates and enhanced joint communication and sensing~\cite{sarieddeen2020overview}. However, deployment is challenged by severe propagation losses and hardware limitations that constrain spectral and energy efficiency~\cite{Jornet2024Evolution}. These issues can be alleviated with ultra-massive \gls{mimo} arrays, providing strong beamforming gains to extend range~\cite{akyildiz2022terahertz,Jornet2024Evolution}. Still, scaling bandwidth and antenna dimensions increases baseband processing demands, as achieving \gls{tbps} throughput requires highly parallelizable transceiver architectures to overcome hardware bottlenecks~\cite{sarieddeen2023bridging2}.

\gls{thz}-band channel modeling is essential for signal processing. Due to spreading and molecular absorption, \gls{thz} signals experience significant path loss~\cite{tarboush9591285,10806487}, which increases with distance and results in frequency selectivity even in \gls{los} conditions. Absorption-free spectral windows provide ultra-wide bandwidths, and communication over scarce \gls{nlos} paths remains possible~\cite{sheikh2022thz}, even with high-gain antennas or large arrays~\cite{tarboush9591285}. \gls{thz}-specific propagation effects become pronounced with higher spatial and spectral dimensions~\cite{tarboush9591285}. Recent measurements motivate flexible small-scale amplitude models for outdoor and indoor \gls{thz} links. The \gls{mg} and folded-\gls{gm} distributions capture outdoor amplitude fluctuations, including multi-peak behavior~\cite{Jemaa2024Performance,papasotiriou2023outdoor}, while the $\alpha$--$\mu$ distribution provides an experimentally supported indoor model~\cite{papasotiriou2021experimentally}.


\subsection{Relevant performance analysis frameworks}

Gamma-type distributions are widely used to model composite fading and analyze diversity combining. For example, sums of gamma--gamma \glspl{rv} are approximated by single or mixture gamma--gamma forms to analyze \gls{mrc} performance in turbulence and composite fading channels~\cite{chatzidiamantis2011distribution}. These approaches rely on the Bessel-$K$ function and lose accuracy as the number of branches or fading heterogeneity increases. Sums of independent generalized-gamma variables have also been modeled using Fox--H functions~\cite{chaayra2020new}, which offer generality at high computational cost, particularly with multivariate special functions. Series and finite-mixture representations of generalized-gamma variables~\cite{marques2019series} provide flexibility but introduce truncation errors and calibration overhead.

Table~\ref{tab:lit_comp} summarizes representative prior work and positions the proposed framework relative to existing statistical, \gls{thz}-specific, and physically grounded models. While various statistical representations for fading distributions exist~\cite{Jemaa2024Performance}, their direct use in \gls{mimo} performance analysis remains limited. This has motivated analytical frameworks that incorporate realistic fading into tractable expressions for key metrics such as \gls{pep}, \gls{ber}, and capacity. \gls{mimo} performance studies have long relied on \gls{pep}-based bounds~\cite{Jemaa2025MIMO,Sarieddeen8186206}. Tight \gls{pep}-based union bounds on \gls{ber} have been derived for multicarrier \gls{mimo} under correlated Rayleigh fading with imperfect channel estimation~\cite{wang2022union}, while related analyses addressed co-channel interference and correlated Gaussian noise and identified full-diversity conditions~\cite{kuchi2011performance}. Classical fading models have also been revisited for large-array \gls{mimo} systems, with capacity and error-rate bounds studied for massive \gls{mimo} under Nakagami--m fading and linear receivers such as \gls{mrc}, \gls{zf}, and \gls{mmse}~\cite{uddin2014performance}, and performance--complexity trade-offs analyzed for suboptimal detection under spatial correlation~\cite{kobayashi2014performance}. In~\cite{10649605}, the end-to-end channel of a distributed hybrid \gls{ris}-assisted \gls{thz} system under $\alpha\mhyphen\mu$ fading is approximated by a gamma distribution using the Lyapunov central limit theorem, yielding analytical expressions for \gls{op} and ergodic capacity. Similarly, \cite{payami2020accurate} derives compact outage and error-rate expressions by approximating sums of $\alpha\mhyphen\mu$ variates, although its performance analysis is restricted to \gls{ostbc}.

A probabilistic framework~\cite{garcia2024broad} showed that models whose instantaneous power is a sum of squared independent Gaussian components, including additive shifts, admit an exact infinite \gls{mg} representation. This gamma-mixture representation concerns power-domain variables, whereas our framework starts from finite amplitude mixtures. Moreover, \cite{garcia2024broad} restricts ``corrupted Gaussian'' models to additive perturbations and ignores branch correlation. Other \gls{thz}-oriented analyses consider architecture-specific settings, such as THz backhaul access networks~\cite{10945439}, but lack a unified framework for \gls{mimo} systems under experimentally motivated \gls{thz} \gls{mg}, \gls{gm}, and $\alpha$--$\mu$ fading. This motivates a tractable mixture-based formulation that captures \gls{thz} channel-related statistics and \gls{mimo} performance.

\begin{table*}[!t]
    \centering
    \footnotesize
    \caption{Representative related works and the scope of the present THz MIMO performance framework.}
    \resizebox{\textwidth}{!}{%
    \begin{tabular}{|p{1.2cm}|p{2.8cm}|p{4.6cm}|p{4.8cm}|p{7cm}|}
        \hline
        \textbf{Ref.} & \textbf{Scenario/level} & \textbf{Channel/statistical model} & \textbf{Analytical scope} & \textbf{Key distinctions} \\
        \hline

        \cite{chaayra2020new}
        & Generic diversity analysis
        & Sum of generalized-gamma RVs; Fox--H-based approximation
        & OP, capacity, and average symbol error probability for MRC-type settings
        & Fox–H function–based approximation of the generalized-gamma sum, with relatively restrictive convergence conditions; not THz-specific; not aimed at MIMO performance analysis \\
        \hline

        \cite{payami2020accurate}
        & OSTBC-MIMO
        & Sum of $\alpha$--$\mu$ variates 
        & Variable-order PDF/CDF approximations; OP, BER, capacity, and asymptotic analysis
        & Closest single-model MIMO analytical reference, but restricted to $\alpha$--$\mu$ fading and mainly to OSTBC-based analysis \\
        \hline

        \cite{papasotiriou2021experimentally,papasotiriou2023outdoor}
        & THz link-level fading measurements/fitting
        & Measurement-based THz small-scale fading fitting; indoor $\alpha$--$\mu$ and outdoor GM/MG models
        & Statistical fitting and validation of THz small-scale fading models
        & Provides measurement-grounded THz fading characterization, but does not develop a performance framework \\
        \hline

        \cite{10159392,10649605}
        & RIS-aided THz performance analysis
        & THz equivalent/cascaded channel models under $\alpha$--$\mu$ fading, including architecture-specific impairments/effects
        & Closed-form OP, ergodic capacity, and energy efficiency for RIS-assisted THz settings
        & THz-specific but architecture-specific; not a MIMO channel-matrix framework and not a unified MG/GM/$\alpha$--$\mu$ analysis \\
        \hline

        \cite{garcia2024broad}
        & Generic small-scale fading systems
        & Gaussian-based powers with countably infinite gamma-mixture representations
        & Exact power-sum statistics and MRC BER/OP analysis
        & Focused on structured gamma-mixture power sum representations rather than THz MIMO channel-matrix characterization \\
        \hline

        \cite{kuchi2011performance,kobayashi2014performance}
        & Classical MIMO detector analysis
        & Flat-fading MIMO with correlated Gaussian interference/noise and correlated channel models
        & BER-bound analysis, diversity insights, and detector performance/complexity trends
        & Establishes the generic MIMO detector-analysis lineage, but is not THz-specific and does not address channel statistics \\
        \hline

        \cite{10945439}
        & THz-band network-level performance analysis
        & Millimeter-wave access with THz backhaul; fluctuating two-ray fading
        & Outage probability and ergodic capacity analysis
        & Relevant for broader THz performance positioning \\
        \hline

        \textbf{Proposed work}
        & THz MIMO analytical performance framework 
        & Mixture-based PDFs (MG/GM) and $\alpha$--$\mu$ small-scale fading with deterministic THz large-scale fading; validation under correlated MIMO channel models
        & Novel approach for sum of squared mixture-based distributions; approximate distribution of $\|\mathbf{H}\|_{\mathrm F}^2$; ML-PEP bounds; BER/OP/capacity analysis; OSTBC special case
        & Unified THz MIMO performance analysis based on Frobenius norm characterization across multiple experimentally motivated fading families \\
        \hline
    \end{tabular}}%
    \label{tab:lit_comp}
\end{table*}

\subsection{Contributions}


We present an analytical framework for \gls{mimo} performance under generalized fading motivated by \gls{thz} measurements:
\begin{itemize}

\item We propose two methods to approximate the distribution of sums of squared independent, non-identically distributed \gls{mg} \glspl{rv}. The first uses direct convolution followed by a moment-matched exponential-sum approximation. For \gls{iid} cases, a multinomial reduction recasts the sum as a combinatorial problem. The second efficiently expresses the sum of squared mixture variables as a mixture of sums of squared components with updated weights. The approach yields the \gls{pdf} and \gls{cdf} of sums of squared \gls{mg} and \gls{gm} variables, using quadratic-form results for the latter.

\item We incorporate the $\alpha$--$\mu$ fading model, previously validated for indoor THz propagation. The resulting representations yield tractable expressions for the distribution of the squared Frobenius norm of the channel matrix~$\mathbf{H}$ under \gls{mg}, \gls{gm}, and $\alpha$--$\mu$ \gls{thz} fading.

\item We use the channel Frobenius norm to derive \gls{pep} lower bounds for THz-band \gls{ml} \gls{mimo} detection and upper and lower ergodic spectral-efficiency bounds for equal-power spatial multiplexing \gls{mimo} using the AM--GM inequality and the Frobenius--trace lower bound. The asymptotics identify the fading-dependent decay exponents of the \gls{pep} lower bounds and show that total channel energy governs first-order low-\gls{snr} spectral-efficiency behavior, whereas singular-value dispersion becomes essential at high \gls{snr}.

\item We establish convergence of the moment-matched \gls{mg} densities, derive a uniform error bound for the partition-based kernel approximation, and quantify the truncation error of the exact \gls{gm} series.

\item We derive \gls{ostbc}-\gls{mimo}-specific analytical expressions for \gls{ber}, \gls{op}, and achievable ergodic spectral efficiency under \gls{mg} and \gls{gm} fading.

\item We extend the framework to wideband multicarrier systems and corroborate the analytical results with numerical simulations, showcasing accuracy and applicability.

\end{itemize}

\subsection{Organization and notation}
The paper is organized as follows. Section~\ref{sec:system_model} introduces the system and channel models. 
Section~\ref{sec:dist_approx} develops the direct approximation for sums of squared \gls{mg} variables and presents the complementary $\alpha$--$\mu$ case. Section~\ref{sec:visualize_mixture} develops the mixture-selection formulation for \gls{mg} and \gls{gm} fading. Section~\ref{sec:perf_analysis_ML} derives fading-specific \gls{pep} lower bounds, and Section~\ref{sec:perf_analysis_capacity} provides upper and lower ergodic spectral-efficiency bounds for spatial-multiplexing \gls{mimo}. Section~\ref{sec:perf_analysis_OSTBC} analyzes the special case of \gls{ostbc} \gls{mimo} systems. Section~\ref{sec:sim_res_disc} presents simulation results, followed by conclusions in Section~\ref{sec:conclusion}. Proofs and detailed derivations are provided in the appendices. Throughout, non-bold ($a, A$), bold lowercase ($\mbf{a}$), and bold uppercase ($\mbf{A}$) letters denote scalars, vectors, and matrices, respectively. The superscripts ${(\cdot)}^\Tpow$, ${(\cdot)}^\Strpow$, ${(\cdot)}^\Hpow$, and ${(\cdot)}^\Invpow$ denote transpose, conjugate, Hermitian, and inverse operators, respectively. $\mathbf{A}^{1/2}$ denotes the principal square root of a Hermitian positive semidefinite matrix $\mathbf{A}$, satisfying $\mathbf{A}=\mathbf{A}^{1/2}(\mathbf{A}^{1/2})^{\Hpow}$. The Hadamard product between two matrices (or vectors) is denoted by $\mbf{A} \odot \mbf{B}$. $\abs{\cdot}$ denotes the absolute value of a scalar and the elementwise magnitude of $\mbf{a}$. $\norm{\mbf{a}}$ is the Euclidean norm of $\mbf{a}$. $\mbf{0}_{N,1}$ and $\mbf{I}_N$ denote the $N\times1$ zero vector and the $N\times N$ identity matrix, respectively. $\mathrm{Tr}(\cdot)$ denotes the trace. $\mathcal{CN}(\mbf{a},\mbf{A})$ denotes a proper complex Gaussian random vector of mean $\mbf{a}$ and covariance $\mbf{A}$. $\mathbb{E}[\cdot]$ is the expectation operator and $\mathrm{Pr}(\cdot)$ is the probability operator. $u(z)=\mathbf{1}_{\{z\ge 0\}}$ is the unit step function. $\ln(\cdot)$ represents the natural logarithm, $\Gamma(\cdot)$ is the gamma function. The incomplete Beta function is $B_{x}(p, q) = \int_{0}^{x} t^{p-1}(1 - t)^{q-1}\,dt$, where $B(p, q) = B_{1}(p, q) =\frac{\Gamma(p)\Gamma(q)}{\Gamma(p + q)}$ denotes the complete Beta function. $\gamma(\xi,u)=\int_{0}^{u} t^{\xi-1}e^{-t}\,dt$, $\Gamma(\xi,u)=\int_{u}^{\infty} t^{\xi-1}e^{-t}\,dt$, and $\Gamma_{\ln}(\xi,u)=\int_{u}^{\infty} t^{\xi-1}e^{-t}\ln t\,dt$ denote the lower incomplete, upper incomplete, and logarithmic moment of the upper incomplete gamma functions, respectively. $Q(x)\!=\!\frac{1}{\sqrt{2 \pi}} \int_x^{\infty} e^{-\frac{u^2}{2}} d u \!=\! \frac{1}{2} \operatorname{erfc}(\frac{x}{\sqrt{2}})$ is the $Q\mhyphen$function and $\operatorname{erfc}$ is the complementary error function. $G_{p, q}^{m, n}\left[z \left\lvert \begin{smallmatrix}a_1, \ldots, a_p \\ b_1, \ldots, b_q\end{smallmatrix} \right.\right]$ and $H_{p, q}^{m, n}\left[z \left\lvert \begin{smallmatrix}(a_1, b_1), \ldots, (a_p, b_p) \\ (c_1, d_1), \ldots, (c_q, d_q)\end{smallmatrix} \right.\right]$ represent the Meijer-$G$ function \cite[eq.~(16.17.1)]{nist2010handbook} and Fox--H function \cite[eq. (1.1.1)]{kilbas2004h}. 

\section{System and Channel Models}\label{sec:system_model}

We consider a \gls{sa}-level \gls{mimo} representation of a \gls{thz} \gls{aosas} architecture enabling spatial multiplexing and beamforming gains with a moderate number of \gls{rf} chains~\cite{tarboush9591285}. The transmitter and receiver comprise $Q_{\mathrm{t}} = M_{\mathrm{t}} N_{\mathrm{t}}$ and $Q_{\mathrm{r}} = M_{\mathrm{r}} N_{\mathrm{r}}$ \glspl{sa}, respectively, in two-dimensional grids indexed by $(M_{\mathrm{t}}, N_{\mathrm{t}})$ and $(M_{\mathrm{r}}, N_{\mathrm{r}})$. We assume fixed inter-\gls{ae} and inter-\gls{sa} spacings. The \gls{sa}-level baseband complex input–output relation is
\begin{align}
\label{eq:sys_model}
    \mathbf{y}
    \;=\;
    \sqrt{{P_{\mathrm{t}}}/{Q_{\mathrm{t}}}}\;\mathbf{H}\,\mathbf{x}
    \;+\;
    \mathbf{n},
\end{align}
where $\mathbf{y} \!\in \!\mathbb{C}^{Q_{\mathrm{r}}\times1}$ is the received symbol vector, $\mathbf{H}\! \in \!\mathbb{C}^{Q_{\mathrm{r}}\times Q_{\mathrm{t}}}$ is the \gls{mimo} channel matrix with columns $\mathbf{h}_q \!= \![h_{1,q},\ldots,h_{Q_{\mathrm{r}},q}]^{\top}$, $\mathbf{x} \!=\! [x_{1},\ldots,x_{Q_{\mathrm{t}}}]^{\top} \!\in\! \mathcal{X}^{Q_{\mathrm{t}}} \!\subset\! \mathbb{C}^{Q_{\mathrm{t}}\times1}$ is the transmit symbol vector over a normalized modulation alphabet $\mathcal{X}$, with $\mathbb{E}[\mathbf{x}\mathbf{x}^{H}]=\mathbf{I}_{Q_{\mathrm{t}}}$, and $\mathbf{n} \!\sim\! \mathcal{CN}(\mathbf{0}_{Q_{\mathrm{r}},1}, \sigma^2 \mathbf{I}_{Q_{\mathrm{r}}})$ is a circularly symmetric Gaussian noise vector. The total transmit power $P_{\mathrm{t}}$ is uniformly distributed across the $Q_{\mathrm{t}}$ \gls{sa} streams, and perfect instantaneous \gls{csi} is assumed at the receiver throughout the performance analysis. The \gls{aosas} architecture is modeled at the effective \gls{sa}-to-\gls{sa} channel level. Accordingly, deterministic per-link attenuation and steering terms are represented by $h_{\mathrm{p}}(q_{\mathrm{r}},q_{\mathrm{t}})$, whereas small-scale amplitude statistics are represented through the fading laws specified next.

\subsection{Effective THz channel structure}

\gls{thz} channel coefficients include deterministic large-scale and stochastic small-scale components~\cite{8610080}. We first consider a canonical channel whose small-scale fading amplitudes are mutually independent but not necessarily identically distributed, and subsequently introduce spatial correlation. The channel between the $\nth{q_{\mathrm{t}}}$ transmit and $\nth{q_{\mathrm{r}}}$ receive \glspl{sa} is~\cite{8610080,Jemaa2024Performance}
\begin{align}
\label{eq:H_factor}
    h_{q_{\mathrm{r}},q_{\mathrm{t}}}
    \;=\;
    h_{\mathrm{p}}(q_{\mathrm{r}},q_{\mathrm{t}})\;
    h_{\mathrm{f}}(q_{\mathrm{r}},q_{\mathrm{t}}),
\end{align}
where $h_{\mathrm{p}}(q_{\mathrm{r}},q_{\mathrm{t}})$ represents the deterministic large-scale component, including free-space spreading, molecular absorption, and \gls{sa}-level sector or steering gains. The small-scale term can be written as
$h_{\mathrm{f}}(q_{\mathrm{r}},q_{\mathrm{t}}) = |h_{\mathrm{f}}(q_{\mathrm{r}},q_{\mathrm{t}})|
e^{j\phi_{q_{\mathrm{r}},q_{\mathrm{t}}}}$,
where $|h_{\mathrm{f}}(q_{\mathrm{r}},q_{\mathrm{t}})|$
denotes the fading amplitude and
$\phi_{q_{\mathrm{r}},q_{\mathrm{t}}}$ denotes its phase. At carrier frequency $f_{\mathrm{c}}$ and \gls{sa}-to-\gls{sa} distance $d_{q_{\mathrm{r}},q_{\mathrm{t}}}$, the narrowband deterministic amplitude is~\cite{tarboush9591285}
\begin{align}
\label{eq:amp_scale}
\!\!\big|h_{\mathrm{p}}(q_{\mathrm{r}},q_{\mathrm{t}})\big|
\!=\! G_{\mathrm{t}}(q_{\mathrm{r}},q_{\mathrm{t}})\,
   \!G_{\mathrm{r}}(q_{\mathrm{r}},q_{\mathrm{t}})
   \left(\!\tfrac{c}{4\pi f_{\mathrm{c}}\,d_{q_{\mathrm{r}},q_{\mathrm{t}}}}\!\right)^{\!\!\tfrac{\beta_{\mathrm{p}}}{2}}
   \!e^{\!-\tfrac{K_{\mathrm{abs}}\,d_{q_{\mathrm{r}},q_{\mathrm{t}}}}{2}}\!\!,
\end{align}
where $c$ is the speed of light, $\beta_{\mathrm{p}}$ is the path-loss exponent ($\beta_{\mathrm{p}}=2$ in \gls{los}~\cite{tarboush9591285}), $K_{\mathrm{abs}}$ is the molecular absorption coefficient, and $G_{\mathrm{t}}(\cdot)$ and $G_{\mathrm{r}}(\cdot)$ are the effective \gls{sa}-level amplitude gains determined by the array geometry and steering mechanism. The amplitude $|h_{\mathrm{f}}(q_{\mathrm{r}},q_{\mathrm{t}})|$ is modeled using measurement-motivated $\alpha$--$\mu$~\cite{papasotiriou2021experimentally}, \gls{mg}~\cite{Jemaa2024Performance,papasotiriou2023outdoor}, or folded-\gls{gm}~\cite{papasotiriou2023outdoor} statistics.

The key aggregate \gls{rv} for the performance analysis in Sections~\ref{sec:perf_analysis_ML}--\ref{sec:perf_analysis_capacity} is the squared Frobenius norm
\begin{align}
\label{eq:Frob_norm}
    \!\!\!\norm{\mathbf{H}}_{\mathrm{F}}^2
    \!=\!
    \sum_{q_{\mathrm{t}}=1}^{Q_{\mathrm{t}}}\!
    \sum_{q_{\mathrm{r}}=1}^{Q_{\mathrm{r}}}
    \big|h_{q_{\mathrm{r}},q_{\mathrm{t}}}\big|^2
    \!\!=\!\!
    \sum_{q_{\mathrm{t}}=1}^{Q_{\mathrm{t}}}\!
    \sum_{q_{\mathrm{r}}=1}^{Q_{\mathrm{r}}}
    \big|h_{\mathrm{p}}(q_{\mathrm{r}},q_{\mathrm{t}})\big|^2
    \big|h_{\mathrm{f}}(q_{\mathrm{r}},q_{\mathrm{t}})\big|^2 .
\end{align}
The deterministic amplitudes $\big|h_{\mathrm{p}}(q_{\mathrm{r}},q_{\mathrm{t}})\big|$ are retained as entry-dependent in the general formulation, with a common \gls{sa}-to-\gls{sa} gain recovered as a special case. Under the canonical independent-entry model, $\norm{\mathbf{H}}_{\mathrm{F}}^2$ is therefore a sum of $L=Q_{\mathrm{t}}Q_{\mathrm{r}}$ independent, generally non-identically distributed scaled fading powers, whose distribution is characterized in Sections~\ref{sec:dist_approx}--\ref{sec:visualize_mixture}.

\subsection{MIMO correlation models}

To complement the measurement-motivated \gls{thz} fading laws with tractable spatial dependence, we adopt a Kronecker-type construction with exponential correlation-shaping matrices~\cite{ozcelik2005makes},
\begin{align}
\label{eq:kronecker}
    \mathbf{H}_{\mathrm{corE}}
    \;=\;
    \mathbf{R}_{\mathrm{r}}^{\frac{1}{2}}\,
    \mathbf{H}\,
    \mathbf{R}_{\mathrm{t}}^{\frac{1}{2}},
\end{align}
where $\mathbf{R}_{\mathrm{r}} \in \mathbb{C}^{Q_{\mathrm{r}}\times Q_{\mathrm{r}}}$ and $\mathbf{R}_{\mathrm{t}} \in \mathbb{C}^{Q_{\mathrm{t}}\times Q_{\mathrm{t}}}$ are the receive and transmit correlation-shaping matrices with elements $r^{(\mathrm{r})}_{i,j} = \rho_{\mathrm{r}}^{|i-j|}$ and $r^{(\mathrm{t})}_{i,j} = \rho_{\mathrm{t}}^{|i-j|}$, and correlation coefficients $\rho_{\mathrm{r}}, \rho_{\mathrm{t}} \in [0,1]$.
The corresponding squared Frobenius norm satisfies $(\kappa_{-})\norm{\mathbf{H}}_{\mathrm{F}}^2 \;\!\le\!\; \|\mathbf{H}_{\mathrm{corE}}\|_{\mathrm{F}}^2 \;\!\le\!\;(\kappa_{+})\norm{\mathbf{H}}_{\mathrm{F}}^2$ where $\kappa_{-}=\lambda_{\min}(\mathbf{R}_{\mathrm{r}})\lambda_{\min}(\mathbf{R}_{\mathrm{t}})$ and $\kappa_{+}=
\lambda_{\max}(\mathbf{R}_{\mathrm{r}})
\lambda_{\max}(\mathbf{R}_{\mathrm{t}})$. This permits the analysis of the \gls{inid} law of $\norm{\mathbf H}_{\mathrm F}^2$ under \gls{mg}, \gls{gm}, and $\alpha$--$\mu$ fading as a baseline. The Kronecker structure serves as a tractable separable correlation model at the effective \gls{sa} level, without aiming to reproduce the complete \gls{ae}-level spatial propagation structure of a \gls{thz} array.

Beyond the independent-entry and Kronecker-correlated cases, our analysis further extends to channels following a Weichselberger-type model, where the correlated channel is~\cite{ozcelik2005makes}
\begin{align}
\label{eq:weich}
    \mathbf{H}_{\mathrm{corW}}
    \;=\;
    \mathbf{U}_{\mathrm{r}}\,
    \big(\boldsymbol{\Omega}^{\frac{1}{2}} \odot \mathbf{H}\big)\,
    \mathbf{U}_{\mathrm{t}}^{\!H}, 
\end{align}
with $\mathbf{U}_{\mathrm{r}} \in \mathbb{C}^{Q_{\mathrm{r}}\times Q_{\mathrm{r}}}$ and $\mathbf{U}_{\mathrm{t}} \in \mathbb{C}^{Q_{\mathrm{t}}\times Q_{\mathrm{t}}}$ denoting the unitary receive and transmit eigen-bases obtained from the eigen-decompositions of $\mathbb{E}[\mathbf{H}_{\mathrm{corW}}\mathbf{H}_{\mathrm{corW}}^{\!H}]$ and $\mathbb{E}[\mathbf{H}_{\mathrm{corW}}^{\!H}\mathbf{H}_{\mathrm{corW}}]$. The matrix $\mathbf H$ represents the canonical channel with statistically independent entries of zero complex mean, and $\boldsymbol{\Omega}\in\mathbb R_+^{Q_{\mathrm r}\times Q_{\mathrm t}}$ is a nonnegative deterministic coupling matrix that weighs the canonical entry powers. The matrix $\boldsymbol{\Omega}^{1/2}$ is its entrywise square root. This model is typically deterministic for a given channel ensemble or scenario but may vary with propagation conditions. Because the Frobenius norm is unitarily invariant,
\begin{align}
\label{eq:Frob_weich_terms}
    \|\mathbf{H}_{\mathrm{corW}}\|_{\mathrm{F}}^2
    =\big\|\boldsymbol{\Omega}^{\frac{1}{2}}\odot\mathbf{H}\big\|_{\mathrm{F}}^2 = \sum_{i=1}^{Q_{\mathrm{r}}}\sum_{j=1}^{Q_{\mathrm{t}}}
      \Omega_{i,j}\,|h_{i,j}|^{2}.
\end{align}
The eigen-bases $\mathbf{U}_{\mathrm{r}}$ and $\mathbf{U}_{\mathrm{t}}$ do not affect the value or distribution of $\|\mathbf{H}_{\mathrm{corW}}\|_{\mathrm{F}}^2$, and the singular values of $\mathbf{H}_{\mathrm{corW}}$ are likewise invariant to these unitary factors. Hence, performance quantities depending solely on the total channel energy or singular values are unaffected by the eigen-bases. Furthermore, if the entries $h_{i,j}$ are \gls{inid}, the terms $\Omega_{i,j}|h_{i,j}|^{2}$ remain independent and are deterministically scaled versions of the original squared amplitudes. Therefore, all sum-of-squares characterizations developed in this work for the \gls{mg}, \gls{gm}, and $\alpha$--$\mu$ cases apply directly to~\eqref{eq:Frob_weich_terms}. For notational simplicity, the channel-energy formulas are stated assuming that all the $L=Q_{\mathrm t}Q_{\mathrm r}$  weights are strictly positive. Zero-weight terms are omitted when applying the sum-distribution formulas while keeping the physical antenna dimensions unchanged.

\subsection{OSTBC–MIMO: A special case}

As an analytically tractable special case of the general \gls{mimo} model, we also consider \gls{ostbc}, which enables linear decoding and provides a standard diversity-oriented benchmark for \gls{ber}, \gls{op}, and ergodic spectral efficiency analysis. For an \gls{ostbc}-\gls{mimo} system with coding rate $r_\mathrm{c} \in (0,1]$ ($r_\mathrm{c}=1$ for Alamouti with $Q_{\mathrm{t}}=2$, or $r_\mathrm{c}=3/4$ for certain $Q_{\mathrm{t}}=4$ designs), the standard \gls{ostbc} power normalization yields the post-combining instantaneous \gls{snr} per symbol~\cite{sandhu2002space},
\begin{align}
\label{eq:ostbc_snr}
    \gamma
    \;=\;
    \frac{\bar{\gamma}}{Q_{\mathrm{t}}\,r_\mathrm{c}}\;
    \big\|\mathbf{H}\big\|_{\mathrm{F}}^{2}
    \;\triangleq\;
    \Upsilon\,\big\|\mathbf{H}\big\|_{\mathrm{F}}^{2},
\end{align}
where $\Upsilon = \frac{\bar{\gamma}}{Q_{\mathrm{t}} r_\mathrm{c}}$ and $\bar{\gamma} = \frac{P_{\mathrm{t}}}{\sigma^2}$ is the transmit \gls{snr}. The channel matrix $\mathbf{H}$ incorporates both large- and small-scale effects as in~\eqref{eq:H_factor}--\eqref{eq:amp_scale}. The effect of correlation and small-scale statistics on performance is captured through the distribution of $\|\mathbf{H}\|_{\mathrm{F}}^{2}$.

\subsection{Measurement-motivated THz small-scale fading}

We consider three scenarios motivated by \gls{thz} measurements. The first represents indoor channels with $\alpha\mhyphen\mu$ small-scale fading, validated in~\cite{papasotiriou2021experimentally}. The \gls{pdf} of an $\alpha\mhyphen\mu$-distributed \gls{rv} $X$ is~\cite{simon2001digital}
\begin{align}
\label{eq:alphamu_dist}
    f_{X}(x)
    =
    \frac{\alpha \beta^{\alpha \mu} x^{\alpha \mu-1}}
    {\bar{X}^{\alpha \mu} \Gamma(\mu)}
    e^{-\left(\frac{\beta x}{\bar{X}}\right)^\alpha},
    \quad x\geq0,
\end{align}
where $\alpha>0$ is the nonlinearity parameter, $\mu>0$ is the clustering-related fading parameter, $\bar{X}=\mathbb{E}[X]$, and $\beta = \frac{\Gamma\left(\mu+\frac{1}{\alpha}\right)}{\Gamma(\mu)}$. The second and third scenarios are mixture models of outdoor channels with \gls{pdf}s of the form $f_X(x)=\sum_{i=1}^{K} w_i f_i(x)$, where $\sum_{i=1}^{K}w_i=1$, $K$ denotes the number of components, and $w_i\ge0$ are their weights. The first mixture case corresponds to a \gls{mg} distribution of \gls{pdf}~\cite{papasotiriou2023outdoor}
\begin{align}
\label{eq:MGdist}
    f_{X}(x) = \sum_{i=1}^{K} w_{i} \frac{x^{a_i - 1} e^{-\frac{x}{b_i}}}{b_i^{a_i} \Gamma(a_i)}, \quad x \geq 0,
\end{align}
where $a_i$ and $b_i$ are the shape and scale parameters of the $\nth{i}$ component. For the \gls{gm} case, we introduce a latent real-valued
\gls{gm} \gls{rv} $G$ with density
\begin{align}
f_G(g) = \sum_{i=1}^{K}
\frac{w_i e^{-\frac{(g-\mu_i)^2}{2\sigma_i^2}}}{\sqrt{2\pi}\sigma_i},
\quad g\in\mathbb{R},
\end{align}
where $\mu_i$ and $\sigma_i>0$ denote the mean and standard deviation of the $i$th Gaussian component, respectively. Motivated by the \gls{gm} representation in~\cite{papasotiriou2023outdoor}, we model the nonnegative fading amplitude as $X=|G|$. Its \gls{pdf} is therefore the folded-\gls{gm}
density,
\begin{align}
\label{eq:GMdist}
f_X(x)
&=\sum_{i=1}^{K}
\frac{w_i \left(
e^{-\frac{(x-\mu_i)^2}{2\sigma_i^2}}
+ e^{-\frac{(x+\mu_i)^2}{2\sigma_i^2}}
\right)}{\sqrt{2\pi}\sigma_i}, \quad x \geq 0.
\end{align}
This construction enforces the nonnegative support of the amplitude while retaining the fitted \gls{gm} parameters.

\section{The Direct Approach for Deriving Approximate Sum-of-Squares Distributions}
\label{sec:dist_approx}
We first approximate the distribution of the sum of squared \gls{mg} \glspl{rv} through convolution and a finite exponential-sum representation, with its parameters subsequently obtained through moment matching.

\subsection{MG-based THz channels}
The \gls{pdf} of $Y = X^2$, where $X$ follows a \gls{mg} distribution with \gls{pdf} given by~\eqref{eq:MGdist}, is 
\begin{align}
f_Y(y) = \sum_{i=1}^{K} w_{i} \frac{y^{\frac{a_i}{2} - 1} e^{-\frac{\sqrt{y}}{b_i}}}{2 b_i^{a_i} \Gamma(a_i)},  \quad y>0. 
\end{align}
When applied to~\eqref{eq:Frob_norm}, the deterministic amplitude is absorbed into the corresponding gamma scale parameter, $b_{j,\ell}\leftarrow |h_{\mathrm p,\ell}|b_{j,\ell}$, while $a_{j,\ell}$ remains unchanged. To characterize the distribution of the sum of squared \gls{mg} variables, we first derive the \gls{pdf} for two terms via convolution, then extend to $L$ terms. Let $Y_1$ and $Y_2$ be \gls{inid} squared \gls{mg} variables with parameters $\{a_{j,1}, b_{j,1}, w_{j,1}\}_{j=1}^K$ and $\{a_{j,2}, b_{j,2}, w_{j,2}\}_{j=1}^K$. The \gls{pdf} of nonnegative $Z \!=\! Y_1 \!+\! Y_2$ is
\begin{align}
& f_Z(z)
= \!\int_0^z\! f_{Y_1}(u)\,f_{Y_2}(z\!-\!u)\,du 
\\ &\!\! = \!\!\!\int_0^z
\!\left(\!\sum_{j_1=1}^{K}\! \!w_{j_1,1}\!
\frac{u^{\frac{a_{j_1,1}}{2}\!-\!1} e^{-\frac{\sqrt{u}}{b_{j_1,1}}}}
{2\, b_{j_1,1}^{a_{j_1,1}}\! \Gamma(a_{j_1,1})}\!\right)\left(\!\sum_{j_2=1}^{K}\!\! w_{j_2,2}\!
\frac{(z\!-\!u)^{\frac{a_{j_2,2}}{2}\!-\!1} e^{-\frac{\sqrt{z-u}}{b_{j_2,2}}}}
{2\, b_{j_2,2}^{a_{j_2,2}}\! \Gamma(a_{j_2,2})}\!\right) du
\nonumber\\
&= \!\sum_{j_1=1}^{K}\!\sum_{j_2=1}^{K}
\frac{w_{j_1,1}\, w_{j_2,2}}{4\, b_{j_1,1}^{a_{j_1,1}}\, b_{j_2,2}^{a_{j_2,2}} 
\Gamma(a_{j_1,1}) \Gamma(a_{j_2,2})}
\nonumber\\[-1ex]
&\quad\times\!
\int_0^z\! u^{\frac{a_{j_1,1}}{2}\!-\!1}(z\!-\!u)^{\frac{a_{j_2,2}}{2}\!-\!1}
e^{-\frac{\sqrt{u}}{b_{j_1,1}}\!-\!\frac{\sqrt{z-u}}{b_{j_2,2}}}\,du.
\end{align}
With the change of variables $u=xz$ (so $du=z\,dx$), we obtain
\begin{align}
& f_Z(z) 
 = \sum_{j_1=1}^{K} \sum_{j_2=1}^{K} 
\frac{w_{j_1,1} w_{j_2,2}}{4\, b_{j_1,1}^{a_{j_1,1}} b_{j_2,2}^{a_{j_2,2}} 
\Gamma(a_{j_1,1}) \Gamma(a_{j_2,2})} 
z^{\frac{a_{j_1,1} + a_{j_2,2}}{2} - 1} \nonumber \\
&\times \int_0^1 x^{\frac{a_{j_1,1}}{2} - 1} (1 - x)^{\frac{a_{j_2,2}}{2} - 1}
e^{-\sqrt{z} \left( \frac{\sqrt{x}}{b_{j_1,1}} + \frac{\sqrt{1 - x}}{b_{j_2,2}} \right)} dx  \\
& \!\!=\!\!\sum_{j_1=1}^{K} \sum_{j_2=1}^{K}\! 
\frac{w_{j_1,1} w_{j_2,2} \, z^{\frac{a_{j_1,1} + a_{j_2,2}}{2} - 1} \Gamma\!\left(\frac{a_{j_1,1}}{2}\right) 
\Gamma\!\left(\frac{a_{j_2,2}}{2}\right)}
{4\, b_{j_1,1}^{a_{j_1,1}} b_{j_2,2}^{a_{j_2,2}} 
\Gamma(a_{j_1,1}) \Gamma(a_{j_2,2}) \Gamma\!\left(\!\frac{1}{2} \sum_{k=1}^2 \!a_{j_k,k}\!\right)} 
\mathcal{T}_{j_1,j_2}(z), \nonumber 
\end{align}
where $\psi(x) = \frac{\sqrt{x}}{b_{j_1,1}} + \frac{\sqrt{1-x}}{b_{j_2,2}}$ and $\mathcal{T}_{j_1,j_2}(z) 
= \int_0^1  \frac{x^{\frac{a_{j_1,1}}{2} - 1} (1 - x)^{\frac{a_{j_2,2}}{2} - 1}}
{B\!\left( \frac{a_{j_1,1}}{2}, \frac{a_{j_2,2}}{2} \right)} 
\, e^{-\sqrt{z}\, \psi(x)} \, dx$. Generalizing to an $L$-term convolution for $Z = \sum_{\ell=1}^L Y_\ell$, where each $Y_\ell \!\sim\! \text{MG}^2$ with parameters $\{a_{j,\ell}, b_{j,\ell}, w_{j,\ell}\}_{j=1}^K$, yields 
\begin{align}
&f_Z(z) 
= \sum_{j_1=1}^{K} \cdots \sum_{j_L=1}^{K} 
\left( \prod_{\ell=1}^{L} 
\frac{w_{j_\ell,\ell}\, \Gamma\!\left(\frac{a_{j_\ell,\ell}}{2}\right)}
{2\, b_{j_\ell,\ell}^{a_{j_\ell,\ell}} \Gamma(a_{j_\ell,\ell})} \right)
\frac{1}
{\Gamma\!\left(\frac{1}{2} \sum_{k=1}^L a_{j_k,k}\right)} \nonumber \\
& \quad \times z^{\left(\sum_{\ell=1}^{L} \frac{a_{j_\ell,\ell}}{2}\right) - 1}
\, \mathcal{T}_{\mathbf{j}}(z),
\end{align}
where, for a multi-index vector over all possible component combinations, $\mathbf{j} = [j_1, j_2, \ldots, j_L] \in \{1, \ldots, K\}^L$,
\begin{align}
&\mathcal{T}_{\mathbf{j}}(z) 
= \int_0^1 \!\cdots\! \int_0^1 
\prod_{\ell=1}^{L-1} 
\frac{x_\ell^{\sum_{k=1}^{\ell} \frac{a_{j_k,k}}{2} - 1} 
(1 - x_\ell)^{\frac{a_{j_{\ell+1},\,\ell+1}}{2} - 1}}
{B\!\left(\sum_{k=1}^{\ell} \frac{a_{j_k,k}}{2}, 
\frac{a_{j_{\ell+1},\,\ell+1}}{2}\right)}
\nonumber\\
&\quad\times 
e^{-\sqrt{z}\, \psi(x_1, x_2, \ldots, x_{L-1})} 
\, dx_1 dx_2 \cdots dx_{L-1},\\
& \text{with}\, \psi(x_1,\ldots,x_{L-1})\!= \!\frac{1}{b_{j_1,1}} \prod_{\ell=1}^{L-1} \sqrt{x_\ell}
  + \sum_{s=2}^{L} \frac{\sqrt{1-x_{s-1}}}{b_{j_s,s}} 
    \prod_{\ell=s}^{L-1} \sqrt{x_\ell},\nonumber
\end{align} 
where $\psi(\cdot)$ denotes the cumulative scaling factor in the multidimensional convolution. Let $q_1\!\! =\!\!\prod_{\ell=1}^{L-1}\sqrt{x_\ell}$ and $q_s=\sqrt{1-x_{s-1}}\prod_{\ell=s}^{L-1}\sqrt{x_\ell}$, for $s=2,\ldots,L$, where an empty product is equal to one. Let $R_s=\prod_{\ell=s}^{L-1}x_\ell$, with $R_L=1$. Then $q_1^2=R_1$ and $q_s^2=R_s-R_{s-1}$ for $s\geq2$, so $\sum_{s=1}^{L}q_s^2 =R_1+\sum_{s=2}^{L}(R_s-R_{s-1})=1$. Since $q_s\geq0$ and $\sum_s q_s^2=1$, we have $\sum_s q_s\geq1$. Using $\psi=\sum_s \frac{q_s}{b_{j_s,s}}$ and Cauchy--Schwarz,
\begin{align}
\!\!0<\min_{1\leq\ell\leq L}b_{j_\ell,\ell}^{-1}
\leq\psi(x_1,\ldots,x_{L-1})
\leq\left(\sum_{\ell=1}^{L}b_{j_\ell,\ell}^{-2}\right)^{1/2}\!\!\!<\infty.
\label{eq:bdV}
\end{align}

For a fixed multi-index vector $\mathbf j$, let
\begin{align}
g_{\mathbf j}(x_1,\ldots,x_{L-1})
=
\prod_{\ell=1}^{L-1}
\frac{
x_\ell^{\sum_{k=1}^{\ell}\frac{a_{j_k,k}}{2}-1}
(1-x_\ell)^{\frac{a_{j_{\ell+1},\ell+1}}{2}-1}}
{
B\!\left(
\sum_{k=1}^{\ell}\frac{a_{j_k,k}}{2},
\frac{a_{j_{\ell+1},\ell+1}}{2}
\right)
}
\end{align}
denote the normalized product-Beta density in $\mathcal T_{\mathbf j}(z)$. For $(\widetilde X_1,\ldots,\widetilde X_{L-1})\sim g_{\mathbf j}$, let $V_{\mathbf j}=\psi(\widetilde X_1,\ldots,\widetilde X_{L-1})$. Since $V_{\mathbf j}$ is strictly positive and bounded by virtue of equation~\eqref{eq:bdV}, $0<\underline{\psi}_{\mathbf j}\leq V_{\mathbf j}\leq \overline{\psi}_{\mathbf j}<\infty$, and the convolution kernel admits the exact Laplace-transform representation,
\begin{align}
\mathcal T_{\mathbf j}(z) =
\mathbb E\!\left[e^{-\sqrt z\,V_{\mathbf j}}\right]
=
\int_{\underline{\psi}_{\mathbf j}}^{\overline{\psi}_{\mathbf j}}
e^{-s\sqrt z}\,d\nu_{\mathbf j}(s),
\quad z\geq0,
\label{eq:Tj_laplace_compact}
\end{align}
where $\nu_{\mathbf j}$ is the probability distribution of
$V_{\mathbf j}$. Thus, $\mathcal T_{\mathbf j}(0)=1$,
$0<\mathcal T_{\mathbf j}(z)\leq1$, and
$\mathcal T_{\mathbf j}(z)$ is decreasing in $z$. Since
$V_{\mathbf j}$ is bounded,
\begin{align}
\mathcal T_{\mathbf j}(z)
=
\sum_{n=0}^{\infty}
\frac{(-1)^n}{n!}
\mathbb E[V_{\mathbf j}^{n}]z^{n/2},
\quad z\geq0.
\label{eq:Tj_halfpower_compact}
\end{align}

\begin{proposition}
\label{prop:Tj_compact}
Consider a partition
$\underline{\psi}_{\mathbf j}\!=\!\xi_0\!<\!\xi_1\!<\!\cdots\!<\!\xi_\Psi
\!=\!\overline{\psi}_{\mathbf j}$, with
$h_\Psi\!=\!\max_{1\leq m\leq\Psi}(\xi_m\!-\!\xi_{m-1})$. Let $\pi_{\mathbf j,m}\!=\!\nu_{\mathbf j}([\xi_{m-1},\xi_m))$ for
$m\!=\!1,\ldots,\Psi\!-\!1$, and
$\pi_{\mathbf j,\Psi}\!=\!\nu_{\mathbf j}([\xi_{\Psi-1},\xi_\Psi])$. Let $\varrho_{\mathbf j,m}\!\in\![\xi_{m-1},\xi_m]$. Then, the finite exponential-sum approximation 
\begin{align}
\widehat{\mathcal T}_{\mathbf j}^{(\Psi)}(z)
=
\sum_{m=1}^{\Psi}
\pi_{\mathbf j,m}
e^{-\varrho_{\mathbf j,m}\sqrt z}
\label{eq:Tj_exp_compact}
\end{align}
satisfies the uniform bound $\sup_{z\geq0}
\left|
\mathcal T_{\mathbf j}(z)
\!-\!
\widehat{\mathcal T}_{\mathbf j}^{(\Psi)}(z)
\right|
\!\leq\!
\frac{h_\Psi}
{e\,\underline{\psi}_{\mathbf j}}$. Thus, a sequence of finite exponential-sum approximants of the form~\eqref{eq:Tj_exp_compact} converges uniformly to
$\mathcal T_{\mathbf j}(z)$ on $[0,\infty)$ as
$h_\Psi\!\rightarrow\!0$.
\end{proposition}
\begin{IEEEproof}
 Consider any $s$ and $\varrho_{\mathbf j,m}$ within the same partition interval. By the mean value theorem, 
\begin{align}
\!\!\!\!\left| e^{-s\sqrt z}
- e^{-\varrho_{\mathbf j,m}\sqrt z}
\right| \!\leq \!
|s-\varrho_{\mathbf j,m}|
\sqrt z\,e^{-\underline{\psi}_{\mathbf j}\sqrt z} \! \leq \!
h_\Psi\sqrt z\,
e^{-\underline{\psi}_{\mathbf j}\sqrt z}.
\end{align}
Averaging over the partition intervals and using
$\sum_{m=1}^{\Psi}\pi_{\mathbf j,m}=1$ gives $\left|
\mathcal T_{\mathbf j}(z)
-
\widehat{\mathcal T}_{\mathbf j}^{(\Psi)}(z)
\right|
\leq
h_\Psi\sqrt z\,
e^{-\underline{\psi}_{\mathbf j}\sqrt z}$. Finally, $\sup_{z\geq0}
\sqrt z\,e^{-\underline{\psi}_{\mathbf j}\sqrt z} = \frac{1}{e\,\underline{\psi}_{\mathbf j}}$, which yields the uniform bound. Uniform convergence follows whenever $h_\Psi\to0$.
\end{IEEEproof}
Proposition~\ref{prop:Tj_compact} gives a uniform kernel bound for the partition-based coefficients. The finite densities below use coefficients obtained from the conditional moment system.

\begin{theorem}
\label{thm:th1}
The \gls{pdf} of the sum of $L$ squared \gls{mg} \gls{rv}s can be approximated as
\begin{align}
& f_Z(z)
\approx
\sum_{j_1=1}^{K}\cdots\sum_{j_L=1}^{K}
\left(
\prod_{\ell=1}^{L}
\frac{
w_{j_\ell,\ell}
\Gamma\!\left(\frac{a_{j_\ell,\ell}}{2}\right)}
{
2b_{j_\ell,\ell}^{a_{j_\ell,\ell}}
\Gamma(a_{j_\ell,\ell})}
\right)
\frac{
z^{\frac{1}{2}\sum_{\ell=1}^{L}a_{j_\ell,\ell}-1}}
{
\Gamma\!\left(\frac{1}{2}\sum_{\ell=1}^{L}a_{j_\ell,\ell}\right)}
\nonumber\\
&\times
\sum_{m=1}^{\Psi}
c_{\mathbf j,m}
e^{-\rho_{\mathbf j,m}\sqrt z}  = \!\!\!\!\! \sum_{\mathbf j\in\{1,\ldots,K\}^{L}}
\!\!\!\!w_{\mathbf j}A_{\mathbf j}
z^{k_{\mathbf j}-1}
\sum_{m=1}^{\Psi}
c_{\mathbf j,m}e^{-\rho_{\mathbf j,m}\sqrt z},
\label{eq:merged1}
\end{align}
where $w_{\mathbf j}=\prod_{\ell=1}^{L}w_{j_\ell,\ell}$, $k_{\mathbf j}=\frac{1}{2}\sum_{\ell=1}^{L}a_{j_\ell,\ell}$, and $A_{\mathbf j}=
\frac{1}{\Gamma(k_{\mathbf j})}
\prod_{\ell=1}^{L}
\frac{
\Gamma\!\left(\frac{a_{j_\ell,\ell}}{2}\right)}
{
2b_{j_\ell,\ell}^{a_{j_\ell,\ell}}
\Gamma(a_{j_\ell,\ell})}$.
\end{theorem}
For each multi-index $\mathbf j$, $S_{\mathbf j}=\sum_{\ell=1}^{L}Y_{j_\ell,\ell}$ denotes the conditional sum associated with the selected mixture components. The parameters $\{c_{\mathbf j,m},\rho_{\mathbf j,m}\}_{m=1}^{\Psi}$ are obtained by matching its moments of orders $0,\ldots,2\Psi-1$. Since
\begin{align}
\int_0^\infty
z^{n+k_{\mathbf j}-1}
e^{-\rho_{\mathbf j,m}\sqrt z}\,dz
=
2\frac{\Gamma(2n+2k_{\mathbf j})}
{\rho_{\mathbf j,m}^{\,2n+2k_{\mathbf j}}},
\end{align}
the corresponding system is
\begin{align}
\!\!A_{\mathbf j}
\sum_{m=1}^{\Psi}
2c_{\mathbf j,m}
\frac{\Gamma(2n+2k_{\mathbf j})}
{\rho_{\mathbf j,m}^{\,2n+2k_{\mathbf j}}}
=
\mathbb E[S_{\mathbf j}^{n}],
\,\,
n=0,\ldots,2\Psi-1.
\label{eq:mg_moment_matching}
\end{align}
The exact conditional moments are
\begin{align}
\mathbb E[S_{\mathbf j}^{n}]
&=
\sum_{\substack{n_1+\cdots+n_L=n\\n_\ell\geq0}}
\frac{n!}{n_1!\cdots n_L!}
\prod_{\ell=1}^{L}
b_{j_\ell,\ell}^{\,2n_\ell}
\frac{\Gamma(a_{j_\ell,\ell}+2n_\ell)}
{\Gamma(a_{j_\ell,\ell})}.
\label{eq:moment_n_power}
\end{align}
In particular, the equation for $n=0$ enforces exact normalization of the finite conditional density. The corresponding unconditional moments satisfy $\mathbb E[Z^n]=\sum_{\mathbf j\in\{1,\ldots,K\}^{L}}w_{\mathbf j}\mathbb E[S_{\mathbf j}^{n}]$. We use exact solutions of~\eqref{eq:mg_moment_matching} with $c_{\mathbf j,m}\geq0$ and $\underline\psi_{\mathbf j}\leq\rho_{\mathbf j,m}\leq\overline\psi_{\mathbf j}$. Appendix~\ref{sec:prop1_proof} establishes coefficient admissibility, $L^1$ convergence of the densities, and uniform convergence of the \gls{cdf}s as $\Psi\to\infty$, for fixed fading parameters and finite $K,L$.

\begin{remark}
A simplified expression follows when $X_1,\dots,X_L$ are \gls{iid} \gls{mg} \gls{rv}s, so that in \eqref{eq:merged1} the parameters depend only on the selected component and not on the index $\ell$, meaning $w_{j_\ell,\ell}=w_{j_\ell}$, $a_{j_\ell,\ell}=a_{j_\ell}$, and $b_{j_\ell,\ell}=b_{j_\ell}$. In this case, instead of summing over all ordered tuples $(j_1,\dots,j_L)\in\{1,\dots,K\}^L$, one may group together all tuples having the same number of occurrences of each gamma component. Let $\mathbf n=(n_1,\dots,n_K)$ denote the count vector, with support $\mathcal N_L=\{(n_1,\dots,n_K)\in\{0,1,\dots,L\}^K:\sum_{k=1}^K n_k=L\}$. All tuples corresponding to the same $\mathbf n$ contribute identically, and their multiplicity is $\binom{L}{n_1,\dots,n_K}$. Hence, the approximation can be regrouped as
\begin{align}
f_Z(z)
&\approx
\sum_{\mathbf n\in\mathcal N_L}
w_{\mathbf n}A_{\mathbf n}\,z^{k_{\mathbf n}-1}
\sum_{m=1}^{\Psi}c_{\mathbf n,m}e^{-\rho_{\mathbf n,m}\sqrt z},
\label{eq:iid_grouped_pdf}
\end{align}
where
$k_{\mathbf n}=\frac12\sum_{k=1}^{K}n_k a_k$,
$w_{\mathbf n}=\binom{L}{n_1,\dots,n_K}\prod_{k=1}^{K}w_k^{n_k}$, and
$A_{\mathbf n}=
\frac{1}{\Gamma(k_{\mathbf n})}
\prod_{k=1}^{K}
\left(\frac{\Gamma(a_k/2)}
{2b_k^{a_k}\Gamma(a_k)}\right)^{n_k}$. For each $\mathbf n\in\mathcal N_L$, the parameters $\{c_{\mathbf n,m},\rho_{\mathbf n,m}\}_{m=1}^{\Psi}$ follow from \eqref{eq:mg_moment_matching} applied to the conditional sum of $n_k$ squared gamma components of the $k$th type. Thus, the number of terms decreases from $K^L$ to $|\mathcal N_L|=\binom{L+K-1}{K-1}$, polynomial in $L$ for fixed $K$ rather than exponential.
\end{remark}

\subsection{\texorpdfstring{$\alpha\mhyphen\mu$}{alpha-mu}-based THz channels}
\label{subsec:alpha_mu_sec_III}

In~\cite{Jemaa2025MIMO}, we approximated the distribution of
$Z=\|\mathbf H\|_{\mathrm F}^{2}$ for \gls{thz} \gls{mimo}
systems under $\alpha\mhyphen\mu$ fading. Since~\eqref{eq:alphamu_dist} models the small-scale amplitude, the terms entering~\eqref{eq:Frob_norm} are $Y_\ell=|h_{\mathrm p,\ell}|^2X_\ell^2$, $1 \leq \ell \leq L$, which remain $\alpha\mhyphen\mu$ distributed with nonlinearity parameter $\frac{\alpha}{2}$. Accordingly, for the common-$\alpha$ case considered here, $\alpha_z=\frac{\alpha}{2}$, $\mu_z=\sum_{\ell=1}^{L}\mu_\ell$, $\bar z=\sum_{\ell=1}^{L}\mathbb E[Y_\ell]$, and $\beta_z=\frac{\Gamma(\mu_z+\frac{1}{\alpha_z})}{\Gamma(\mu_z)}$, where $\mathbb E[Y_\ell]=|h_{\mathrm p,\ell}|^2 \left(\frac{\bar X_\ell}{\beta_\ell}\right)^2 \frac{\Gamma(\mu_\ell+\frac{2}{\alpha})}{\Gamma(\mu_\ell)}$ and $\beta_\ell=\frac{\Gamma(\mu_\ell+\frac{1}{\alpha})}{\Gamma(\mu_\ell)}$. The resulting \gls{pdf} approximation is
\begin{align}
\label{eq:frob_2_alpha_mu}
f_Z(z)
\approx
\sum_{m=1}^{\Psi}
\frac{c_m\alpha_z\beta_z^{\alpha_z\mu_z}
z^{\alpha_z\mu_z-1}}
{(\omega_m\bar z)^{\alpha_z\mu_z}\Gamma(\mu_z)}
e^{-\left(\frac{\beta_z z}{\omega_m\bar z}\right)^{\alpha_z}}, \quad z \geq 0.
\end{align}
For $\Psi\geq2$, we apply the matching procedure in~\cite[eq.~(7)]{payami2020accurate} to the independent powers $Y_\ell$ with parameters $(\alpha_z,\mu_\ell,\mathbb E[Y_\ell])$. The coefficients $c_m\geq0$ and $\omega_m>0$ are chosen to match the moments of $Z$ of orders $0,\ldots,2\Psi-2$ and the leading coefficient of $z^{\alpha_z\mu_z-1}$ in its density as $z\downarrow0$.

\section{The Alternative Proposed Approach for Deriving Sum-of-Squares Distributions}
\label{sec:visualize_mixture}
Let $X_1,\ldots,X_L$ be $L$ independent mixture \glspl{rv}. For each $\ell$, the squared \gls{rv} has the finite-mixture representation
\begin{align}
f_{X_\ell^{2}}(x)=\sum_{k=1}^{K}w_{k,\ell}g_{k,\ell}(x),\quad x>0,
\end{align}
where $\{g_{k,\ell}(x)\}$, $1 \leq k \leq K$, represent the densities of the squared components and $\mathbf{w}_{\ell}=(w_{1,\ell},\ldots,w_{K,\ell})^{\mathrm T}$ is the corresponding  probability vector, with $w_{k,\ell}\geq0$ and $\sum_{k=1}^{K}w_{k,\ell}=1$. All $L$ weight vectors are then arranged into a $K \times L$ matrix,
\begin{align}
    \mathbf{W} =
    \begin{pmatrix}
        w_{1,1} & w_{1,2} & \cdots & w_{1,L} \\
        w_{2,1} & w_{2,2} & \cdots & w_{2,L} \\
        \vdots & \vdots & \ddots & \vdots \\
        w_{K,1} & w_{K,2} & \cdots & w_{K,L}
    \end{pmatrix}.
\end{align}
Each column of $\mathbf{W}$ contains the mixture weights of one \gls{rv}, while each row corresponds to a specific mixture component across all variables. A particular combination of one component from each $X_\ell^2$ is identified by an index vector, $\mathbf{i} = [i_1, \dots, i_L] \in \{1, \dots, K\}^{L}$, where $i_\ell$ selects the $i_\ell$-th component of the $\ell$-th \gls{rv}. The combined weight and the associated \gls{rv} are
\begin{align}
w_{\mathbf{i}}=\prod_{\ell=1}^{L}w_{i_\ell,\ell},
\quad
S_{\mathbf{i}}=\sum_{\ell=1}^{L}Y_{i_\ell,\ell},
\end{align}
where $Y_{i_\ell,\ell}$ has density $g_{i_\ell,\ell}$. Hence, the general \gls{inid} case contains $K^L$ possible component configurations.
\subsection{The sum of squared mixtures}
Without loss of generality, we can view the \gls{mg} \gls{rv} as one of the gamma components, with its associated weight representing its selection probability. The same reasoning extends to the square of the \gls{mg}, where the underlying variable is the square of a gamma, chosen with its corresponding weight. Accordingly, for the sum of squared \gls{mg} \glspl{rv}, we have
$Z=\sum_{\ell=1}^{L}X_\ell^2$. Since component selections across variables are independent,
\begin{align}
f_{Z}(z) = \sum_{\mathbf{i} \in \{1, \dots, K\}^{L}}
w_{\mathbf{i}}\, f_{S_{\mathbf{i}}}(z), \quad z > 0,
\label{eq:mixture_pdf}
\end{align}
where $f_{S_{\mathbf i}}(z)$ denotes the density of the sum $S_{\mathbf i}$ of the $L$ selected squared components. By isolating the tensor-product structure of the weights, the continuous \gls{pdf} derivation is separated from the discrete mixture combinations. When analytical expressions are available for the sum of the squared base components, this representation avoids repeated mixture operations throughout the convolution procedure. The remaining combinatorial stage involves the $K^L$ component combinations introduced above, while in the \gls{iid} case configurations with identical component counts can be grouped as discussed for \gls{mg} after Theorem~\ref{thm:th1}.

\subsection{MG-based THz channels}

As demonstrated above, the \gls{pdf} (and thus the \gls{cdf}) of the sum of squared \gls{mg} variables reduces to that of a sum of squared gamma \glspl{rv}. Works addressing the sum of generalized gammas~\cite{sagias2005distribution,chaayra2020new} are typically restricted, offering either upper or lower bounds or Fox--H based approximations with relatively tight convergence conditions. We therefore adopt the approximation-based approach introduced in Section~\ref{sec:dist_approx}, consistent with this work's methodology. 
\begin{theorem}[Proof in Appendix~\ref{sec:appendix_MG_pdf_mixture}]\label{thm:theo2}
    The \gls{pdf} and \gls{cdf} of the sum of $L$ squared \gls{mg} \glspl{rv} can be approximated as
    \begin{align}
    \!\!\!f_{Z}(z)&\approx\!\!\!\sum_{\mathbf{i}\in\{1,\dots,K\}^{L}}\!\!\!\!w_{\mathbf{i}}\,A_{\mathbf{i}}\,z^{k_{\mathbf{i}}-1}
    \sum_{m=1}^{\Psi}c_{\mathbf{i},m}e^{-\rho_{\mathbf{i},m}\sqrt{z}}, \, z \geq 0,
    \label{eq:mg_frobenius_pdf}\\[-3pt]
    \!\!\!\!F_{Z}(z)&\approx \!\!\!\!\sum_{\mathbf{i}\in\{1,\dots,K\}^{L}}\!\!\!w_{\mathbf{i}}\,A_{\mathbf{i}}
    \sum_{m=1}^{\Psi}\frac{2 \,c_{\mathbf{i},m}}{\rho_{\mathbf{i},m}^{\,2k_{\mathbf{i}}}}
    \gamma\!\left(2k_{\mathbf{i}},\, \rho_{\mathbf{i},m}\sqrt{z}\right), \, z \geq 0.
    \label{eq:mg_frobenius_cdf}
    \end{align}
\end{theorem}

\subsection{GM-based THz channels}
We find the distribution of the sum of squared \gls{gm} variables by directly connecting it to the theory of quadratic forms~\cite{kotz1967series}.
\begin{theorem}[Proof in Appendix~\ref{sec:appendix_GM_pdf_mixture}]\label{thm:theo3}
The \gls{pdf} and \gls{cdf} of the sum of $L$ squared \gls{gm}
\glspl{rv} admit the exact central-$\chi^2$ series representation
\begin{align}
f_{Z}(z)&= \!\!\!\sum_{\mathbf{i}\in\{1,\dots,K\}^{L}}
w_{\mathbf{i}}\sum_{k=0}^{\infty}c_{\mathbf{i},k}\,
\frac{z^{\tfrac{L}{2}+k-1}e^{-\,\tfrac{z}{2\epsilon_{\mathbf{i}}}}}
{(2\epsilon_{\mathbf{i}})^{\tfrac{L}{2}+k}\Gamma\!\left(\tfrac{L}{2}+k\right)}, \, z \geq 0,
\label{eq:gm_frobenius_series_pdf}\\[-2pt]
F_{Z}(z)&=\!\!\!\sum_{\mathbf{i}\in\{1,\dots,K\}^{L}}
w_{\mathbf{i}}\sum_{k=0}^{\infty}c_{\mathbf{i},k}\,
\frac{\gamma\!\left(\tfrac{L}{2}+k,\,\tfrac{z}{2\epsilon_{\mathbf{i}}}\right)}
{\Gamma\!\left(\tfrac{L}{2}+k\right)}, \, z \geq 0.
\label{eq:gm_frobenius_series_cdf}
\end{align}
The coefficients $c_{\mathbf i,k}$ and the admissible range of
$\epsilon_{\mathbf i}$ are given in Appendix~\ref{sec:appendix_GM_pdf_mixture}.
\end{theorem}

\begin{remark}[Truncation of the \gls{gm} chi-square series]
\label{rem:gm_truncation}
For each mixture index $\mathbf{i}\in\{1,\dots,K\}^L$, the inner
series in \eqref{eq:gm_frobenius_series_pdf}--\eqref{eq:gm_frobenius_series_cdf}
is a classical central chi-square expansion of a positive-definite
noncentral  Gaussian quadratic form~\cite{kotz1967series}. Under
$0<\epsilon_{\mathbf i}\leq \min_{1 \leq \ell \leq L}\lambda_{\mathbf i,\ell}$, where $\lambda_{\mathbf i,\ell} =|h_{\mathrm p,\ell}|^2\sigma_{i_\ell,\ell}^2$, the coefficients satisfy $c_{\mathbf i,k}\geq0$ and $\sum_{k=0}^{\infty}c_{\mathbf i,k}=1$. Hence, for a truncation at order $N_{\mathrm{GM}}$, let
\begin{align}
\!\!\!f_Z^{(N_{\mathrm{GM}})}(z)
&=\!\!\!\!\!\!\sum_{\mathbf{i}\in\{1,\ldots,K\}^L} \! \!\!w_{\mathbf{i}}
\!\sum_{k=0}^{N_{\mathrm{GM}}}c_{\mathbf{i},k}
\frac{z^{\frac{L}{2}+k-1}e^{-\frac{z}{2\epsilon_{\mathbf{i}}}}}
{(2\epsilon_{\mathbf{i}})^{\frac{L}{2}+k}
\Gamma\left(\frac{L}{2}+k\right)},\,z\ge 0
\end{align}
denote the corresponding truncated \gls{pdf}, and let
$F_Z^{(N_{\mathrm{GM}})}$ denote the associated truncated \gls{cdf}. The coefficient-tail mass $T_{\mathbf i,N_{\mathrm{GM}}} =1-\sum_{k=0}^{N_{\mathrm{GM}}}c_{\mathbf i,k}$
directly controls the omitted probability mass. In particular,
\begin{align}
\int_0^\infty
\left[f_Z(z)-f_Z^{(N_{\mathrm{GM}})}(z)\right]dz
&=\!\!
\sum_{\mathbf i\in\{1,\ldots,K\}^{L}}\!
w_{\mathbf i}\,T_{\mathbf i,N_{\mathrm{GM}}}.
\label{eq:gm_tail_mass}\\
0\leq F_Z(z)-F_Z^{(N_{\mathrm{GM}})}(z)
&\leq
\!\!\sum_{\mathbf i\in\{1,\ldots,K\}^{L}}
\!w_{\mathbf i}\,T_{\mathbf i,N_{\mathrm{GM}}},
\quad z\geq0.
\nonumber
\end{align}
Hence, the truncation order can be selected as the smallest $N_{\mathrm{GM}}$ for which $\sum_{\mathbf i}w_{\mathbf i}T_{\mathbf i,N_{\mathrm{GM}}}$ satisfies the prescribed numerical tolerance. Let $e_{\mathbf i}=\max_{\ell}\left|1-\frac{\epsilon_{\mathbf i}} {\lambda_{\mathbf i,\ell}}\right|$ and
$M_{\mathbf i}(\theta)=\sum_{k=0}^{\infty}c_{\mathbf i,k}\theta^k$.
Since $e_{\mathbf i}<1$, the Cauchy coefficient estimate~\cite{kotz1967series} gives $c_{\mathbf i,k}\leq m_{\mathbf i}(p)p^{-k}$ for any $p>1$ satisfying $p e_{\mathbf i}<1$, where $m_{\mathbf i}(p)=\max_{|\theta|=p}|M_{\mathbf i}(\theta)|$.
\end{remark}

\section{Error-Probability Bounds}
\label{sec:perf_analysis_ML}

Analyzing \gls{thz} \gls{mimo} performance is challenging because the channel is complex and highly correlated, alongside \gls{thz}-specific impairments. These factors complicate the statistical modeling of channel entries and limit analytical tractability without assumptions or simplifications. The difficulty of obtaining accurate analytical expressions increases with system dimensions. To keep the analysis tractable yet rigorous, we begin with the optimal \gls{ml} detector and its associated \gls{pep}, a fundamental performance benchmark. Under equiprobable priors and Gaussian noise, the optimal \gls{ml} detector solves for
\begin{align}
\label{ML_equation_power}
\hat{\mathbf{x}}^{\mathrm{ML}}
=\underset{\mathbf{x}\in \bar{\mathcal{X}}}{\arg\min}
\Bigg\|\mathbf{y}
-\sqrt{\frac{P_{\mathrm{t}}}{Q_{\mathrm{t}}}}\,\mathbf{H}\,\mathbf{x}\Bigg\|_{2}^{2},
\end{align}
where $\bar{\mathcal{X}}=\mathcal{X}^{Q_{\mathrm{t}}}$ is the finite set of candidate transmitted symbol vectors. For distinct candidate vectors $\mathbf x,\mathbf x'\in\bar{\mathcal{X}}$, let $\mathbf d=\mathbf x-\mathbf x'$. The corresponding \gls{pep} $\mathrm{Pr}_{\mathrm{P}}^{\mathrm{ML}}$ can be derived as in \cite{Jemaa2025MIMO}
\begin{align}
\mathrm{Pr}_{\mathrm{P}}^{\mathrm{ML}}
    =\mathbb{E}\left[
Q\left(\frac{\sqrt{\tfrac{P_{\mathrm{t}}}{Q_{\mathrm{t}}}}
    \;\norm{\mathbf{H}\mathbf{d}}_{2}}{\sqrt{2}\sigma}\right)
    \right].
\label{eq:Prp_ML_power}
\end{align}
Since $\norm{\mathbf{H}\mathbf{d}}_{2}
\le \norm{\mathbf{H}}_{\mathrm F}\,\norm{\mathbf{d}}_{2}$
and $Q(\cdot)$ is monotonically decreasing, a lower bound on $\mathrm{Pr}_{\mathrm{P}}^{\mathrm{ML}}$ is
\begin{align}
\mathrm{Pr}_{\mathrm{P}}^{\mathrm{ML}} \geq \!\mathbb{E}\left[Q\left(\sqrt{\tfrac{P_{\mathrm{t}}\norm{\mathbf{H}}_{\mathrm{F}}^{2} \norm{\mathbf{d}}_{2}^{2}}{2\sigma^{2}Q_{\mathrm{t}}}}\right)\right]\! \triangleq \mathrm{LB}_{\mathrm P}.
    \label{eq:lower_bound_ML_1}
\end{align}
We analytically evaluate these lower bounds whenever the small-scale fading component follows a generalized distribution, such as $\alpha\mhyphen\mu$~\cite{papasotiriou2021experimentally}, \gls{mg}~\cite{Jemaa2024Performance}, or \gls{gm}~\cite{papasotiriou2023outdoor}, all of which have been shown to fit THz channel measurements in various environments. For the Kronecker-correlated channel in~\eqref{eq:kronecker}, the same construction remains applicable. Since $Q(\cdot)$ is monotonically decreasing and $\|\mathbf{H}_{\mathrm{corE}}\|_{\mathrm F}^{2}\leq\kappa_{+}\|\mathbf H\|_{\mathrm F}^{2}$, a correlation-aware lower bound follows from~\eqref{eq:lower_bound_ML_1} by replacing $\|\mathbf H\|_{\mathrm F}^2$ with $\kappa_{+}\|\mathbf H\|_{\mathrm F}^2$.

\subsection{\texorpdfstring{$\mathrm{Pr}^{\mathrm{ML}}_{\mathrm{P}}$}{Pr_p^ML} lower bound evaluations}

We state our first result for \gls{mg}-based THz channels. 
\begin{theorem}[Proof in Appendix~\ref{sec:appendix_MG_PrP}]
\label{thm:prp_mg}
For \gls{mg}-based \gls{thz} \gls{mimo} channels, the lower bound in~\eqref{eq:lower_bound_ML_1} is evaluated using the finite approximation in~\eqref{eq:mg_frobenius_pdf} with $L=Q_{\mathrm t}Q_{\mathrm r}$:
\begin{align}
\mathrm{LB}_{\mathrm P}^{\mathrm{MG}}
&\approx
\sum_{\mathbf i\in\{1,\ldots,K\}^{L}}
\frac{w_{\mathbf i}A_{\mathbf i}}{2\sqrt{\pi}}
\left(
\frac{4\sigma^2Q_{\mathrm t}}
{P_{\mathrm t}\norm{\mathbf d}_{2}^{2}}
\right)^{k_{\mathbf i}}
\sum_{m=1}^{\Psi}c_{\mathbf i,m}
\nonumber\\
&\times
H_{2,2}^{1,2}\left(
\frac{2\sigma\sqrt{Q_{\mathrm t}}\rho_{\mathbf i,m}}
{\norm{\mathbf d}_{2}\sqrt{P_{\mathrm t}}}
\middle|
\begin{matrix}
(1-k_{\mathbf i},\frac{1}{2}),
(\frac{1}{2}-k_{\mathbf i},\frac{1}{2})\\
(0,1),(-k_{\mathbf i},\frac{1}{2})
\end{matrix}
\right).
\label{eq:prp_mg}
\end{align}
With $k_\star=\min_{\mathbf i:w_{\mathbf i}>0}k_{\mathbf i}$, the exact lower bound satisfies
\begin{align}
\mathrm{LB}_{\mathrm P}^{\mathrm{MG}}
&\sim
\frac{\Gamma(k_\star+\frac{1}{2})}
{2\sqrt{\pi}k_\star}
\left(
\frac{4\sigma^2Q_{\mathrm t}}
{P_{\mathrm t}\norm{\mathbf d}_{2}^{2}}
\right)^{k_\star}
\sum_{\substack{\mathbf i:k_{\mathbf i}=k_\star}}
w_{\mathbf i}A_{\mathbf i},
\,\, P_{\mathrm t}\rightarrow\infty.
\label{eq:MG_PrP_high_snr}
\end{align}
\end{theorem}

\begin{theorem}[Proof in Appendix~\ref{sec:appendix_GM_PrP}]
For \gls{gm}-based \gls{thz} \gls{mimo} channels, the lower bound in \eqref{eq:lower_bound_ML_1}, using~\eqref{eq:gm_frobenius_series_pdf} with $L\!=\!Q_{\mathrm t}Q_{\mathrm r}$, is
\begin{align}
& \mathrm{LB}_{\mathrm P}^{\mathrm{GM}}
=
\sum_{\mathbf i\in\{1,\ldots,K\}^{L}}
\sum_{k=0}^{\infty}
\frac{w_{\mathbf i}c_{\mathbf i,k}}
{2\sqrt{\pi}\Gamma\left(\frac{L}{2}+k\right)}
\left(\frac{2\sigma^2Q_{\mathrm t}}
{\epsilon_{\mathbf i}P_{\mathrm t}\norm{\mathbf d}_{2}^{2}}\right)^{\frac{L}{2}+k}
\nonumber\\
&\times
H_{2,2}^{1,2}\left(
\frac{2\sigma^2Q_{\mathrm t}}
{\epsilon_{\mathbf i}P_{\mathrm t}\norm{\mathbf d}_{2}^{2}}
\middle|
\begin{matrix}
(1-\frac{L}{2}-k,1),(\frac{1}{2}-\frac{L}{2}-k,1)\\
(0,1),(-\frac{L}{2}-k,1)
\end{matrix}
\right).
\label{eq:prp_gm_series}
\end{align}
At high \gls{snr},
\begin{align}
\mathrm{LB}_{\mathrm P}^{\mathrm{GM}}
&\sim
\frac{\Gamma(\frac{L+1}{2})}
{2\sqrt{\pi}\Gamma(\frac{L}{2}+1)}
\left(
\frac{2\sigma^2Q_{\mathrm t}}
{P_{\mathrm t}\norm{\mathbf d}_{2}^{2}}
\right)^{\frac{L}{2}}
\nonumber\\
&\times
\sum_{\mathbf i\in\{1,\ldots,K\}^{L}}
w_{\mathbf i}
e^{-\frac{1}{2}\sum_{\ell=1}^{L}\delta_{\mathbf i,\ell}^{2}}
\prod_{\ell=1}^{L}\lambda_{\mathbf i,\ell}^{-\frac{1}{2}},
\quad P_{\mathrm t}\rightarrow\infty.
\label{eq:GM_PrP_high_snr}
\end{align}
\end{theorem}

\begin{remark}
To ensure versatility across diverse parameter ranges and measurement conditions, we show in Appendix~\ref{sec:appendix_GM_PrP} an equivalent expression for the \gls{pep} lower bound under the \gls{gm} model in terms of the hypergeometric function 
\begin{align}
& \mathrm{LB}_{\mathrm P}^{\mathrm{GM}}
=
\sum_{\mathbf i\in\{1,\dots,K\}^{L}}
\sum_{k=0}^{\infty}
\frac{w_{\mathbf i}c_{\mathbf i,k} \Gamma(\frac{L}{2}+k+\tfrac12)}
{2\sqrt{\pi}\,\Gamma(\frac{L}{2}+k+1)}
\left(\frac{2\sigma^2 Q_{\mathrm{t}}}{\epsilon_{\mathbf{i}}P_{\mathrm{t}}\norm{\mathbf{d}}_{2}^{2}}\right)^{\frac{L}{2}+k} \nonumber \\
    & \times _2F_1\!\left(\frac{L}{2}+k,\ \frac{L}{2}+k+\tfrac{1}{2};\ \frac{L}{2}+k+1;\ 
      -\,\frac{2\sigma^2 Q_{\mathrm{t}}}{\epsilon_{\mathbf{i}}P_{\mathrm{t}}\norm{\mathbf{d}}_{2}^{2}}\right).
    \label{eq:prp_gm_hyper}
\end{align}
The hypergeometric representation provides an alternative evaluation of the same lower bound without direct Mellin--Barnes integration.
\end{remark}

\begin{remark}[Truncation of the \gls{gm}-based PEP series]
\label{rem:gm_pep_truncation}
Let $\mathrm{LB}_{\mathrm P}^{\mathrm{GM}}$ denote the right-hand side of \eqref{eq:prp_gm_hyper}, and let $\mathrm{LB}_{\mathrm P,N_{\mathrm{GM}}}^{\mathrm{GM}}$ denote its truncation to $k=0,\ldots,N_{\mathrm{GM}}$. The truncation can be analyzed through the underlying integral representation $\mathrm{LB}_{\mathrm P}^{\mathrm{GM}}=\sum_{\mathbf i}w_{\mathbf i}\sum_{k=0}^{\infty} c_{\mathbf i,k}\mathcal I_{\mathbf i,k}(\eta)$, where $\eta=\frac{P_{\mathrm t}\|\mathbf d\|_2^2}{2\sigma^2Q_{\mathrm t}}$ and
\begin{equation*}
\mathcal I_{\mathbf i,k}(\eta)
=
\int_0^\infty
Q(\sqrt{\eta z})
\frac{z^{\frac{L}{2}+k-1}e^{-\frac{z}{2\epsilon_{\mathbf i}}}}
{(2\epsilon_{\mathbf i})^{\frac{L}{2}+k}
\Gamma\left(\frac{L}{2}+k\right)}\,dz.
\end{equation*}
We note that under $0<\epsilon_{\mathbf i}\leq\min_{\ell}\lambda_{\mathbf i,\ell}$, we have $c_{\mathbf i,k}\geq0$ and $\sum_{k=0}^{\infty}c_{\mathbf i,k}=1$~\cite{kotz1967series}. Since $\mathcal I_{\mathbf i,k}(\eta)\geq0$, $\mathrm{LB}_{\mathrm P}^{\mathrm{GM}}\geq\mathrm{LB}_{\mathrm P,N_{\mathrm{GM}}+1}^{\mathrm{GM}}\geq\mathrm{LB}_{\mathrm P,N_{\mathrm{GM}}}^{\mathrm{GM}}$. Thus, every truncated expression remains a valid lower bound on $\mathrm{Pr}_{\mathrm P}^{\mathrm{ML}}$ and converges monotonically to $\mathrm{LB}_{\mathrm P}^{\mathrm{GM}}$. Let $\mathcal E_{\mathrm P,N_{\mathrm{GM}}}^{\mathrm{GM}}=\mathrm{LB}_{\mathrm P}^{\mathrm{GM}}-\mathrm{LB}_{\mathrm P,N_{\mathrm{GM}}}^{\mathrm{GM}}$. Since $0\leq Q(x)\leq\frac{1}{2}$ and $T_{\mathbf i,N_{\mathrm{GM}}}=1-\sum_{k=0}^{N_{\mathrm{GM}}}c_{\mathbf i,k}$,
\begin{align}
0\leq
\mathcal E_{\mathrm P,N_{\mathrm{GM}}}^{\mathrm{GM}}
\leq
\frac{1}{2}
\sum_{\mathbf i}w_{\mathbf i}T_{\mathbf i,N_{\mathrm{GM}}}.
\label{eq:gm_pep_tail_mass}
\end{align}
A tighter \gls{snr}-dependent estimate follows from $Q(x)\leq\frac{1}{2}e^{-\frac{x^2}{2}}$
\begin{align}
\mathcal E_{\mathrm P,N_{\mathrm{GM}}}^{\mathrm{GM}}
\leq
\frac{1}{2}
\sum_{\mathbf i}w_{\mathbf i}
\sum_{k=N_{\mathrm{GM}}+1}^{\infty}
c_{\mathbf i,k}
(1+\epsilon_{\mathbf i}\eta)^{-\left(\frac{L}{2}+k\right)}.
\label{eq:gm_pep_chernoff_tail}
\end{align}
Using the Cauchy coefficient estimate from Remark~\ref{rem:gm_truncation}, 
for $p>1$ satisfying $p e_{\mathbf i}<1$ for every $\mathbf i$ with $w_{\mathbf i}>0$, this further gives
\begin{align}
\!\!\!\mathcal E_{\mathrm P,N_{\mathrm{GM}}}^{\mathrm{GM}}
&\leq
\sum_{\mathbf i}
\frac{w_{\mathbf i}m_{\mathbf i}(p)}{2}
(1+\epsilon_{\mathbf i}\eta)^{-\frac{L}{2}}
\frac{
[p(1+\epsilon_{\mathbf i}\eta)]^{-(N_{\mathrm{GM}}+1)}
}{
1-[p(1+\epsilon_{\mathbf i}\eta)]^{-1}
}.
\label{eq:gm_pep_geometric_tail}
\end{align}
Hence, $N_{\mathrm{GM}}$ can be selected from either the coefficient-tail mass in~\eqref{eq:gm_pep_tail_mass} or the estimate in~\eqref{eq:gm_pep_geometric_tail} for a prescribed tolerance.
\end{remark}

For $\alpha\mhyphen\mu$ fading, substituting \eqref{eq:frob_2_alpha_mu} into \eqref{eq:lower_bound_ML_1} yields the finite-order evaluation~\cite{Jemaa2025MIMO}
\begin{align}
\label{eq:prp_alpha_mu}
&\mathrm{LB}_{\mathrm P}^{\alpha\mu}
\approx
\sum_{m=1}^{\Psi}
\frac{c_m\alpha_z\beta_z^{\alpha_z\mu_z}}
{2\sqrt{\pi}(\omega_m\bar z)^{\alpha_z\mu_z}\Gamma(\mu_z)}
\left(
\frac{4\sigma^2Q_{\mathrm t}}
{P_{\mathrm t}\norm{\mathbf d}_{2}^{2}}
\right)^{\alpha_z\mu_z}
\\
&\times
H_{2,2}^{1,2}\left(
\left(\frac{4\beta_z\sigma^2Q_{\mathrm t}}
{P_{\mathrm t}\omega_m\bar z\norm{\mathbf d}_{2}^{2}}\right)^{\alpha_z}
\middle|
\begin{matrix}
(1-\alpha_z\mu_z,\alpha_z),(\frac{1}{2}-\alpha_z\mu_z,\alpha_z)\\
(0,1),(-\alpha_z\mu_z,\alpha_z)
\end{matrix}
\right) \nonumber.
\end{align}
By near-origin matching, the exact lower bound satisfies
\begin{align}
\mathrm{LB}_{\mathrm P}^{\alpha\mu}
&\sim
\frac{\alpha_z\beta_z^{\alpha_z\mu_z}
\Gamma(\alpha_z\mu_z+\frac{1}{2})}
{2\sqrt{\pi}\alpha_z\mu_z\Gamma(\mu_z)}
\left(
\frac{4\sigma^2Q_{\mathrm t}}
{P_{\mathrm t}\norm{\mathbf d}_{2}^{2}}
\right)^{\alpha_z\mu_z}
\sum_{m=1}^{\Psi}
\frac{c_m}{(\omega_m\bar z)^{\alpha_z\mu_z}}.
\label{eq:alpha_PrP_high_snr}
\end{align}
Thus, the high-\gls{snr} decay exponent of the lower bound is
$\alpha_z\mu_z$, which reduces to $\frac{\alpha\mu L}{2}$ for \gls{iid} amplitude fading.

\section{Ergodic Spectral Efficiency Bounds}
\label{sec:perf_analysis_capacity}
We consider Gaussian signaling with $\mathbb{E}[\mathbf{x}\mathbf{x}^{\mathrm H}]=\mathbf{I}_{Q_{\mathrm t}}$ and equal power allocation across the $Q_{\mathrm t}$ transmit streams. The corresponding ergodic spectral efficiency is~\cite{simon2001digital}
\begin{align}
C_{\mathrm{erg}}
=
\mathbb{E}_{\mathbf{H}}
\!\left[
\log_2\det\!\left(
\mathbf{I}_{Q_{\mathrm r}}
+\frac{P_{\mathrm t}}{Q_{\mathrm t}\sigma^2}
\mathbf{H}\mathbf{H}^{\Hpow}
\right)
\right]
\quad [\text{bit/s/Hz}].
\label{eq:Cerg}
\end{align}
In general, \eqref{eq:Cerg} does not admit a closed-form expression. Alternatively, lower and upper bounds provide useful insights. 

\textbf{Frobenius--trace lower bound}: By $\det(\mathbf I+\mathbf A)\geq1+\mathrm{Tr}(\mathbf A)$ for positive semidefinite $\mathbf A$, and with $Z=\lVert\mathbf H\rVert_{\mathrm F}^2=\mathrm{Tr}(\mathbf H\mathbf H^{\Hpow})$, we obtain
\begin{align}
C_{\mathrm{erg}}
\geq
\int_{0}^{\infty}
\log_2\!\left(
1+\frac{P_{\mathrm t}}{Q_{\mathrm t}\sigma^2}z
\right)
f_Z(z)\,dz = C_{\mathrm{erg}}^{(\mathrm L)}.
\label{eq:Cerg_lower}
\end{align}

\textbf{Trace/AM--GM upper bound}: Since $\mathbf H\mathbf H^{\Hpow}$ has at most $s$ nonzero eigenvalues, the AM-GM inequality gives \cite{simon2001digital}
\begin{align}
C_{\mathrm{erg}}
\leq
s\int_{0}^{\infty}
\log_2\!\left(
1+\frac{P_{\mathrm t}}{Q_{\mathrm t}s\sigma^2}z
\right)
f_Z(z)\,dz = C_{\mathrm{erg}}^{(\mathrm U)},
\label{eq:Cerg_upper}
\end{align}
where $s\triangleq\min(Q_{\mathrm t},Q_{\mathrm r})$. We further show in Subsection~\ref{subsec:wideband_applicability} that these bounds can be aggregated across multiple subcarriers to obtain multicarrier ergodic spectral efficiency bounds. Both bounds are first-order tight at low \gls{snr}, where the leading-order spectral efficiency depends only on the total channel energy $Z$. At high \gls{snr}, assuming $\mathbf{H}$ has rank $s$ almost surely, $C_{\mathrm{erg}}$ and the upper bound have a multiplexing prelog factor $s$, whereas the lower bound has a prelog factor of $1$ for $s>1$. For the positive eigenvalues $\lambda_1,\ldots,\lambda_s$ of $\mathbf H\mathbf H^{\Hpow}$ with $\mathbb E[|\ln\lambda_j|]<\infty$,
the upper bound gap satisfies $C_{\mathrm{erg}}^{(\mathrm U)}-C_{\mathrm{erg}} \to\mathbb E[\log_2(\frac{(\frac{Z}{s})^s}{\prod_{j=1}^s\lambda_j})]$ as $P_{\mathrm t}\to\infty$, quantifying the eigenvalue imbalance. Thus, the Frobenius norm characterization is most informative in the power-limited regime, while the spatial eigenvalue structure becomes increasingly important at high \gls{snr}.

\subsection{Fading-specific evaluations of the spectral efficiency bounds}
We start by considering an MG-based THz channel. 
\begin{corollary}[Proof in Appendix~\ref{sec:appendix_MG_Cerg_upper}]\label{thm:theo6}
For outdoor \gls{thz} \gls{mimo} \gls{mg} fading, substituting the finite approximation in~\eqref{eq:mg_frobenius_pdf} into the upper bound~\eqref{eq:Cerg_upper} leads to
\begin{align}
& C_{\mathrm{erg}}^{(\mathrm U),\mathrm{MG}}
\approx
\frac{s}{\ln 2} \sum_{\mathbf i} w_{\mathbf i}A_{\mathbf i}\,\left(\frac{P_{\mathrm t}}{Q_{\mathrm t}s\sigma^2}\right)^{-k_{\mathbf i}}
\sum_{m=1}^{\Psi} c_{\mathbf i,m} \Bigg\{
2\sum_{n=1}^{\infty}\frac{(-1)^{n+1}}{n} \nonumber \\ & \times
\frac{\gamma\!\left(2k_{\mathbf i}+2n,\ \rho_{\mathbf i,m}\sqrt{\tfrac{Q_{\mathrm t}s\sigma^2}{P_{\mathrm t}}}\right)}
     {\left(\rho_{\mathbf i,m}\sqrt{\tfrac{Q_{\mathrm t}s\sigma^2}{P_{\mathrm t}}}\right)^{2k_{\mathbf i}+2n}}
\nonumber \\ & + 4\left[\frac{\partial}{\partial \nu}\Biggl(\left(\rho_{\mathbf i,m}\sqrt{\tfrac{Q_{\mathrm t}s\sigma^2}{P_{\mathrm t}}}\right)^{-\nu}\,
\Gamma\!\Bigl(\nu,\ \rho_{\mathbf i,m}\sqrt{\tfrac{Q_{\mathrm t}s\sigma^2}{P_{\mathrm t}}}\Bigr)\Biggr)\right]_{\nu=2k_{\mathbf i}} \nonumber \\ & + 2\sum_{n=1}^{\infty}\frac{(-1)^{n+1}}{n}\,
\frac{\Gamma\!\left(2k_{\mathbf i}-2n,\ \rho_{\mathbf i,m}\sqrt{\tfrac{Q_{\mathrm t}s\sigma^2}{P_{\mathrm t}}}\right)}
     {\left(\rho_{\mathbf i,m}\sqrt{\tfrac{Q_{\mathrm t}s\sigma^2}{P_{\mathrm t}}}\right)^{2k_{\mathbf i}-2n}}
\Bigg\}.
\label{eq:Trace_capacity_upper_series}
\end{align}
\end{corollary}

\begin{corollary}
For outdoor \gls{thz} \gls{mimo} \gls{gm} fading, the ergodic spectral-efficiency upper bound follows from~\eqref{eq:gm_frobenius_series_pdf} using the Meijer-$G$ representation of $\ln(1+x)$ and the product-integration identity~\cite{website_wolfram}:
\begin{align}
\!\!C_{\mathrm{erg}}^{(\mathrm U),\mathrm{GM}}
\!=\!\!\!\!\!\!
\sum_{\mathbf{i}\in\{1,\ldots,K\}^{L}} \!\! \frac{s \,w_{\mathbf i}}{\ln 2}
\sum_{k=0}^{\infty}
\frac{c_{\mathbf i,k}}
{\Gamma\!\left(\frac{L}{2}+k\right)}
G_{2,3}^{3,1}\!\left(
\frac{Q_{\mathrm t}s\sigma^2}
{2\epsilon_{\mathbf i}P_{\mathrm t}}
\middle|
\begin{matrix}
0,1\\
0,0,\frac{L}{2}+k
\end{matrix}
\right).
\label{eq:ergcapGM}
\end{align}
\end{corollary}

\begin{corollary}
For $\alpha\mhyphen\mu$ fading, substituting the finite approximation in~\eqref{eq:frob_2_alpha_mu} into~\eqref{eq:Cerg_upper} and applying the decomposition in Appendix~\ref{sec:appendix_MG_Cerg_upper} gives
\begin{align}
\label{eq:upperbound_capacity_alpha_mu}
& C_{\mathrm{erg}}^{(\mathrm U),\alpha\!-\!\mu}
\approx
\frac{s}{\ln 2\,\Gamma(\mu_z)}
\sum_{m=1}^{\Psi} c_m \Bigg[
\sum_{n=1}^{\infty}\frac{(-1)^{n+1}}{n}
\!\left(\!\tfrac{P_{\mathrm t}\,\omega_m \bar z}{Q_{\mathrm t}s\sigma^2\,\beta_z}\!\right)^{\!n} \nonumber \\ & \times
\!\gamma\!\!\left(\mu_z\!+\!\tfrac{n}{\alpha_z},
\!\left(\!\tfrac{\beta_z Q_{\mathrm t}s\sigma^2}{\omega_m \bar z\,P_{\mathrm t}}\!\right)^{\!\alpha_z}\!\right)
+\Gamma\!\!\left(\mu_z,
\!\left(\!\tfrac{\beta_z Q_{\mathrm t}s\sigma^2}{\omega_m \bar z\,P_{\mathrm t}}\!\right)^{\!\alpha_z}\!\right)
\ln\!\left(\tfrac{P_{\mathrm t}}{Q_{\mathrm t}s\sigma^2}\right)
\nonumber \\ &+\frac{1}{\alpha_z} \Bigg(
\Gamma_{\ln}\!\!\left(\mu_z,
\!\left(\!\tfrac{\beta_z Q_{\mathrm t}s\sigma^2}{\omega_m \bar z\,P_{\mathrm t}}\!\right)^{\!\alpha_z}\!\right)
-\alpha_z\!\ln\!\!\left(\!\tfrac{\beta_z}{\omega_m \bar z}\!\right)
\Gamma\!\!\left(\mu_z,
\!\left(\!\tfrac{\beta_z Q_{\mathrm t}s\sigma^2}{\omega_m \bar z\,P_{\mathrm t}}\!\right)^{\!\alpha_z}\!\right)
\!\Bigg)
\nonumber\\
&+\sum_{n=1}^{\infty}\frac{(-1)^{n+1}}{n}
\!\left(\!\tfrac{P_{\mathrm t}\,\omega_m \bar z}{Q_{\mathrm t}s\sigma^2\,\beta_z}\!\right)^{-n}
\Gamma\!\!\left(\mu_z\!-\!\tfrac{n}{\alpha_z},
\!\left(\!\tfrac{\beta_z Q_{\mathrm t}s\sigma^2}{\omega_m \bar z\,P_{\mathrm t}}\!\right)^{\!\alpha_z}\!\right)
\Bigg].
\end{align}
\end{corollary}
We note that the corresponding lower-bound expressions follow from~\eqref{eq:Cerg_lower} by removing the leading factor $s$ and replacing $Q_{\mathrm t}s\sigma^2$ by $Q_{\mathrm t}\sigma^2$ throughout the respective upper bound expressions. Since the \gls{mg} and $\alpha\mhyphen\mu$ distributions used above are finite approximations, the corresponding expressions provide approximate evaluations of the exact trace bounds, whereas the \gls{gm} infinite series evaluates them exactly under the adopted \gls{gm} model.

\subsection{Extension to wideband multicarrier systems}
\label{subsec:wideband_applicability}

Although the analytical development in Sections~\ref{sec:perf_analysis_ML}--\ref{sec:perf_analysis_capacity}
is carried out for one effective channel matrix, the same framework can be used on a per-subcarrier basis in frequency-selective THz links using multicarrier and per-subcarrier equalization~\cite{tarboush2022single,tarboush9591285}. Let $\mathcal{K}$ denote the set of occupied subcarriers, with subcarrier spacing $\Delta f$ and subcarrier frequencies $f_k$, $k\in\mathcal{K}$. On subcarrier $k$, we consider the effective \gls{mimo} relation $\mathbf{y}[k]=\sqrt{\frac{P_{\mathrm t,k}}{Q_{\mathrm t}}}\,\mathbf{H}[k]\mathbf{x}[k]+\mathbf{n}[k],\, k\in\mathcal{K}$, where $\mathbf n[k]\sim\mathcal{CN} (\mathbf 0,\sigma_k^2\mathbf I_{Q_{\mathrm r}})$ and the allocated powers satisfy $\sum_{k\in\mathcal K}P_{\mathrm t,k}=P_{\mathrm{tot}}$. Hence, the per-subcarrier squared Frobenius norm is $Z_k \triangleq \|\mathbf{H}[k]\|_{\mathrm F}^2 =
\sum_{q_{\mathrm t}=1}^{Q_{\mathrm t}}\sum_{q_{\mathrm r}=1}^{Q_{\mathrm r}} \big|h_{\mathrm p}(q_{\mathrm r},q_{\mathrm t};k)\big|^2\,\big|h_{\mathrm f}(q_{\mathrm r},q_{\mathrm t};k)\big|^2$. Therefore, the proposed distributions apply directly to $Z_k$ after replacing the deterministic weights and fading parameters by their subcarrier-dependent counterparts.

It is worth emphasizing that the present extension is formulated at the level of the marginal distribution of $Z_k$ on each subcarrier. For a fixed per-subcarrier power allocation, these marginal distributions are sufficient to evaluate the mean aggregate spectral-efficiency bounds, and statistical independence across subcarriers is therefore not required. Explicitly accounting for frequency correlation would instead require a joint characterization of $\{\mathbf{H}[k]\}_{k\in\mathcal{K}}$ for metrics that depend on the joint behavior across subcarriers, such as wideband outage or the distribution of the aggregate rate. Such a joint characterization is generally difficult to obtain and falls outside the scope of the present work, whose objective is to provide a tractable and physically meaningful analysis for wideband THz systems.

\textit{Bounds and averaging in multicarrier systems:}
The ergodic spectral efficiency on subcarrier $k$ can be expressed as $C_{\mathrm{erg},k} = \mathbb{E}_{\mathbf{H}[k]}\!\left[
\log_2\det\!\left(\mathbf{I}_{Q_{\mathrm r}}+\frac{P_{\mathrm t,k}}{Q_{\mathrm t}\sigma_k^2}\mathbf{H}[k]\mathbf{H}[k]^{\Hpow}\right)\right]
\, [\text{bit/s/Hz}]$. With equally spaced occupied subcarriers, the average wideband ergodic spectral efficiency is
\begin{align}
C_{\mathrm{erg}}^{\mathrm{WB}}=
\frac{1}{|\mathcal{K}|}\sum_{k\in\mathcal{K}} C_{\mathrm{erg},k}
\quad [\text{bit/s/Hz}].
\label{eq:wb_Cerg_avg}
\end{align}
Applying the lower and upper bounds of \eqref{eq:Cerg_lower}--\eqref{eq:Cerg_upper} on each subcarrier yields
\begin{align}
\frac{1}{|\mathcal{K}|}\sum_{k\in\mathcal{K}} C_{\mathrm{erg},k}^{\mathrm{(L)}}
\le
C_{\mathrm{erg}}^{\mathrm{WB}}
\le
\frac{1}{|\mathcal{K}|}\sum_{k\in\mathcal{K}} C_{\mathrm{erg},k}^{\mathrm{(U)}} ,
\label{eq:wb_Cerg_bounds}
\end{align}
where $C_{\mathrm{erg},k}^{\mathrm{(L)}}$ and $C_{\mathrm{erg},k}^{\mathrm{(U)}}$ denote the lower and upper bounds on the ergodic spectral efficiency of subcarrier $k$, respectively. Since \eqref{eq:wb_Cerg_bounds} is obtained by per-subcarrier aggregation of the point-to-point ergodic spectral efficiency, it remains valid regardless of whether the subcarrier responses are statistically independent or not. A similar metric can be investigated for the \gls{pep}. For the pairwise event $\mathbf{x}[k]\to\hat{\mathbf{x}}[k]$ on subcarrier $k$, let $\mathbf{d}[k]\triangleq \mathbf{x}[k]-\hat{\mathbf{x}}[k]$. Then, by direct analogy with~\eqref{eq:lower_bound_ML_1},
$\mathrm{Pr}_{\mathrm{P},k}^{\mathrm{ML}}\geq \int_{0}^{\infty} Q\!\left( \frac{\sqrt{P_{\mathrm t,k}}\|\mathbf{d}[k]\|_2}
{\sqrt{2}\sigma_k\sqrt{Q_{\mathrm t}}}\sqrt{z} \right)f_{Z_k}(z)\,dz$. For uncoded multicarrier transmission with tone-wise detection, the average tone-wise \gls{pep}
\begin{align}\bar{\mathrm{Pr}}_{\mathrm{P}}^{\mathrm{ML,WB}}
\triangleq \frac{1}{|\mathcal{K}|}\sum_{k\in\mathcal{K}} \mathrm{Pr}_{\mathrm{P},k}^{\mathrm{ML}},
\label{eq:wb_avg_pep}
\end{align}
represents a useful summary metric. Nonetheless, it should be emphasized that \eqref{eq:wb_avg_pep} is not a codeword-level \gls{pep} across jointly detected subcarriers.

\section{On the OSTBC-MIMO Special Case}
\label{sec:perf_analysis_OSTBC}

Considering the independent-entry \gls{ostbc}-\gls{mimo} system, the instantaneous \gls{snr} at the receiver is given by \eqref{eq:ostbc_snr} \cite{sandhu2002space}. We use~\eqref{eq:mg_frobenius_pdf} and \eqref{eq:gm_frobenius_series_pdf} to characterize the distribution of the squared Frobenius norm under \gls{mg} and \gls{gm} fading, respectively.

\subsection{Bit error rate analysis}
The average \gls{ber} for binary modulations in \gls{awgn} with fading is \cite{sandhu2002space}
\begin{align}
\bar{P}_E=\int_0^{\infty}p_\gamma(z)
\frac{\Gamma(\eta,a_{\mathrm b}z)}{2\Gamma(\eta)}\,dz,
\end{align}
where $p_\gamma(z)=\Upsilon^{-1}f_Z(z/\Upsilon)$ and $a_{\mathrm b},\eta>0$ are modulation-dependent parameters. Coherent \gls{bpsk} corresponds to $a_{\mathrm b}=1$ and $\eta=\tfrac12$.

\begin{corollary}
[Proof in Appendix~\ref{sec:appendix_MG_GM_Pe_OSTBC}]\label{thm:theo7}
    For an outdoor \gls{thz} \gls{mimo} channel with \gls{mg} small-scale fading and a \gls{pdf} expressed in \eqref{eq:mg_frobenius_pdf}, the average \gls{ber} becomes
\begin{align}
\bar{P}_E^{\mathrm{MG}}
&\approx
\sum_{\mathbf{i}\in\{1,\ldots,K\}^{L}}
\frac{w_{\mathbf{i}}A_{\mathbf{i}}}{2\Gamma(\eta)}
\sum_{m=1}^{\Psi}c_{\mathbf{i},m}
(a_{\mathrm b}\Upsilon)^{-k_{\mathbf{i}}}
\nonumber\\
&\times
H_{2,2}^{1,2}\!\left(
\frac{\rho_{\mathbf{i},m}}{\sqrt{a_{\mathrm b}\Upsilon}}
\middle|
\begin{matrix}
(1-k_{\mathbf{i}},\frac{1}{2}),
(1-k_{\mathbf{i}}-\eta,\frac{1}{2})\\
(0,1),(-k_{\mathbf{i}},\frac{1}{2})
\end{matrix}
\right).
\label{eq:BER_MG_OSTBC}
\end{align}
For \gls{gm} small-scale fading with \gls{pdf} expressed in \eqref{eq:gm_frobenius_series_pdf}, the average \gls{ber} becomes
\begin{align}
& \!\!\bar{P}_E^{\mathrm{GM}} =  \sum_{\mathbf{i} \in \{1, \dots, K \}^{L}} 
    \frac{w_{\mathbf{i}}}{2\Gamma(\eta)} \sum_{k=0}^{\infty} 
    \frac{c_{\mathbf{i},k}}{\Gamma\!\left(\tfrac L2+k\right)\left( 2\epsilon_{\mathbf i}\,a_{\mathrm b} \Upsilon \right)^{\left(\tfrac L2+k\right)}}
    \nonumber \\ & \!\!\times H^{\,1,2}_{\,2,2}\!\left(\frac{1}{2\epsilon_{\mathbf i}\,a_{\mathrm b} \Upsilon} \,\middle|
        \begin{matrix}
        \left(1-\tfrac L2-k-\eta,\,1\right),\ \left(1-\tfrac L2-k,\,1\right) \\[2pt]
        (0,\,1),\ \left(-\tfrac L2-k,\,1\right)
        \end{matrix}
    \right).
\end{align}
Setting $x_{\mathbf i}=
\frac{2\epsilon_{\mathbf i}a_{\mathrm b}\Upsilon}
{1+2\epsilon_{\mathbf i}a_{\mathrm b}\Upsilon}$, an equivalent expression is 
\begin{align}
\bar{P}_E^{\mathrm{GM}}
&=
\sum_{\mathbf{i}\in\{1,\ldots,K\}^{L}}w_{\mathbf i}
\sum_{k=0}^{\infty}
\frac{c_{\mathbf i,k}}{2\Gamma(\eta)}
\left[
\Gamma(\eta)
-
\frac{\Gamma(\frac{L}{2}+k+\eta)}
{\eta\,\Gamma(\frac{L}{2}+k)}
x_{\mathbf i}^{\eta}
\right.
\nonumber\\
&\left.
\quad\times
{}_2F_1\!\left(
\eta,1-\frac{L}{2}-k;
\eta+1;x_{\mathbf i}
\right)
\right].
\label{eq:Pe_GM_otsbc}
\end{align}
\end{corollary}

\subsection{Outage probability analysis}
The \gls{op} is the probability that the instantaneous \gls{ostbc} spectral efficiency falls below a threshold $R_s$ \cite{sandhu2002space}, and is expressed in terms of $\gamma_{\mathrm{th}}=2^{R_s/r_{\mathrm c}}-1$ as
\begin{align}
P_{\mathrm{out}}(R_s,\bar{\gamma})=
\mathbb{P}\left(
r_{\mathrm c}\log_2(1+\gamma)<R_s
\right)
=
\int_0^{\gamma_{\mathrm{th}}}p_\gamma(z)\,dz.
\end{align}

\begin{corollary}
    The \gls{op} for a THz outdoor MIMO channel with \gls{mg} small-scale fading, using \eqref{eq:mg_frobenius_pdf}, is 
\begin{align}
& P_{\mathrm{out}}^{\mathrm{MG}}(R_s,\bar{\gamma})\approx\!\!\!\!\!\!\! \sum_{\mathbf{i}\in \{1,\dots,K\}^{L}} \!\!\!\!\!\!w_{\mathbf{i}}\,A_{\mathbf{i}}
    \sum_{m=1}^{\Psi} \frac{2\,c_{\mathbf{i},m}}{\rho_{\mathbf{i},m}^{2k_{\mathbf{i}}}}\,
    \gamma\!\left(2k_{\mathbf{i}},\, \tfrac{\rho_{\mathbf{i},m}}{\sqrt{\Upsilon}}\sqrt{\gamma_{\mathrm{th}}}\right).
\label{eq:outage_MG_OSTBC}
\end{align}
Under \gls{gm} small-scale fading with \gls{pdf} in \eqref{eq:gm_frobenius_series_pdf}, the \gls{op} is
\begin{align}
& P_{\mathrm{out}}^{\mathrm{GM}}(R_s,\bar{\gamma})
= \sum_{\mathbf{i}\in\{1,\dots,K\}^{L}} w_{\mathbf i}
\sum_{k=0}^{\infty} c_{\mathbf i,k}\,
\frac{\gamma\!\left(\frac{L}{2}+k,\ \frac{\gamma_{\mathrm{th}}}{2\epsilon_{\mathbf i}\Upsilon}\right)}
{\Gamma(\frac{L}{2}+k)}.
\label{eq:outage_GM_OSTBC}
\end{align}
\end{corollary}

For fixed $R_s>0$ and modulation parameters, both the \gls{ber} and \gls{op} have high-\gls{snr} decay exponents equal to $\min_{\mathbf i:w_{\mathbf i}>0}k_{\mathbf i}$ under \gls{mg} fading and $L/2$ under \gls{gm} fading.

\subsection{Ergodic spectral efficiency analysis}
The achievable \gls{ostbc} ergodic spectral efficiency is \cite{sandhu2002space}
\begin{align}
\bar{C} = r_\mathrm{c} \int_0^\infty \log_2(1 + z) p_\gamma(z) \, dz.
\end{align}
\begin{corollary}
For \gls{mg} fading, the \gls{ostbc} ergodic spectral efficiency derived using the \gls{pdf} of $\norm{\mathbf{H}}_{\mathrm{F}}^2$ given by~\eqref{eq:mg_frobenius_pdf} is approximated as
\begin{align}
\bar{C}^{\mathrm{MG}}
&\approx
\frac{r_{\mathrm c}}{\ln2}
\sum_{\mathbf{i}\in\{1,\ldots,K\}^{L}}
w_{\mathbf{i}}A_{\mathbf{i}}\Upsilon^{-k_{\mathbf{i}}}
\sum_{m=1}^{\Psi}c_{\mathbf{i},m}
\mathcal J\!\left(
k_{\mathbf{i}},
\frac{\rho_{\mathbf{i},m}}{\sqrt{\Upsilon}}
\right),
\label{eq:capacity_MG_OSTBC}
\end{align}
where $\mathcal J(k,r)$ is given in~\eqref{eq:J_capacity}.
\end{corollary}
\begin{IEEEproof}
The proof follows similar steps to Appendix~\ref{sec:appendix_MG_Cerg_upper}. 
\end{IEEEproof}

\begin{corollary}
    Under \gls{gm} fading, the \gls{ostbc} ergodic spectral efficiency of a \gls{thz} outdoor \gls{mimo} channel derived using the \gls{pdf} of $\norm{\mathbf{H}}_{\mathrm{F}}^2$ given by~\eqref{eq:gm_frobenius_series_pdf} is
    \begin{align}
    \!\!\bar{C}^{\mathrm{GM}}
    \!=\!
    \frac{r_{\mathrm c}}{\ln2}
    \sum_{\mathbf{i}\in\{1,\ldots,K\}^{L}}
    \!\!\!\!\!w_{\mathbf{i}}
    \sum_{k=0}^{\infty}
    \frac{c_{\mathbf{i},k}}
    {\Gamma\left(\frac{L}{2}+k\right)}
    G_{2,3}^{3,1}\left(
    \frac{1}{2\epsilon_{\mathbf i}\Upsilon}
    \middle|
    \begin{matrix}
    0,1\\
    0,0,\frac{L}{2}+k
    \end{matrix}
    \right).
    \label{eq:capacity_GM_OSTBC}
    \end{align}

\begin{IEEEproof}
We follow a procedure analogous to that in Appendix~\ref{sec:appendix_GM_PrP} using the Meijer-$G$ function representation and expressing the resulting integral in terms of a Fox–H function~\cite{website_wolfram}. Then, the intermediate Fox-$H$ representation reduces to a Meijer-$G$ because all its scale parameters are equal to one, $H_{p,q}^{m,n}(z|(a_j,1);(b_j,1))=G_{p,q}^{m,n}(z|a_j;b_j)$. 
Thus, the standard Meijer-$G$ parameter-shift identity yields the form in~\eqref{eq:capacity_GM_OSTBC}.
\end{IEEEproof}
\end{corollary}
Since $\Upsilon\!=\!\frac{\bar{\gamma}}{Q_{\mathrm t}r_{\mathrm c}}$,
for $\mathbb E[|\log Z|]\!<\!\infty$ the high-\gls{snr} expansion of $\bar C=r_{\mathrm c}\mathbb E[\log_2(1+\Upsilon Z)]$ is $\bar C=r_{\mathrm c}\log_2\bar{\gamma} +r_{\mathrm c}\mathbb E[\log_2 Z] -r_{\mathrm c}\log_2(Q_{\mathrm t}r_{\mathrm c})+o(1)$. Hence, its high-\gls{snr} prelog is $r_{\mathrm c}$. The diversity improvement obtained by increasing the array dimension is accompanied by the \gls{ostbc} rate loss when $r_{\mathrm c}<1$.

\section{Simulation Results}
\label{sec:sim_res_disc}
We simulate the approximate and exact distributions from Sections~\ref{sec:dist_approx} and~\ref{sec:visualize_mixture}, and evaluate the performance metrics from Sections~\ref{sec:perf_analysis_ML}, ~\ref{sec:perf_analysis_capacity}, and~\ref{sec:perf_analysis_OSTBC}. The \gls{thz} channel parameters follow the measurement-based models in~\cite{papasotiriou2021experimentally,papasotiriou2023outdoor}, while the TeraMIMO simulator~\cite{tarboush9591285} provides the wideband reference.

\begin{figure}[!htb]
  \centering    \includegraphics[width=0.48\textwidth]{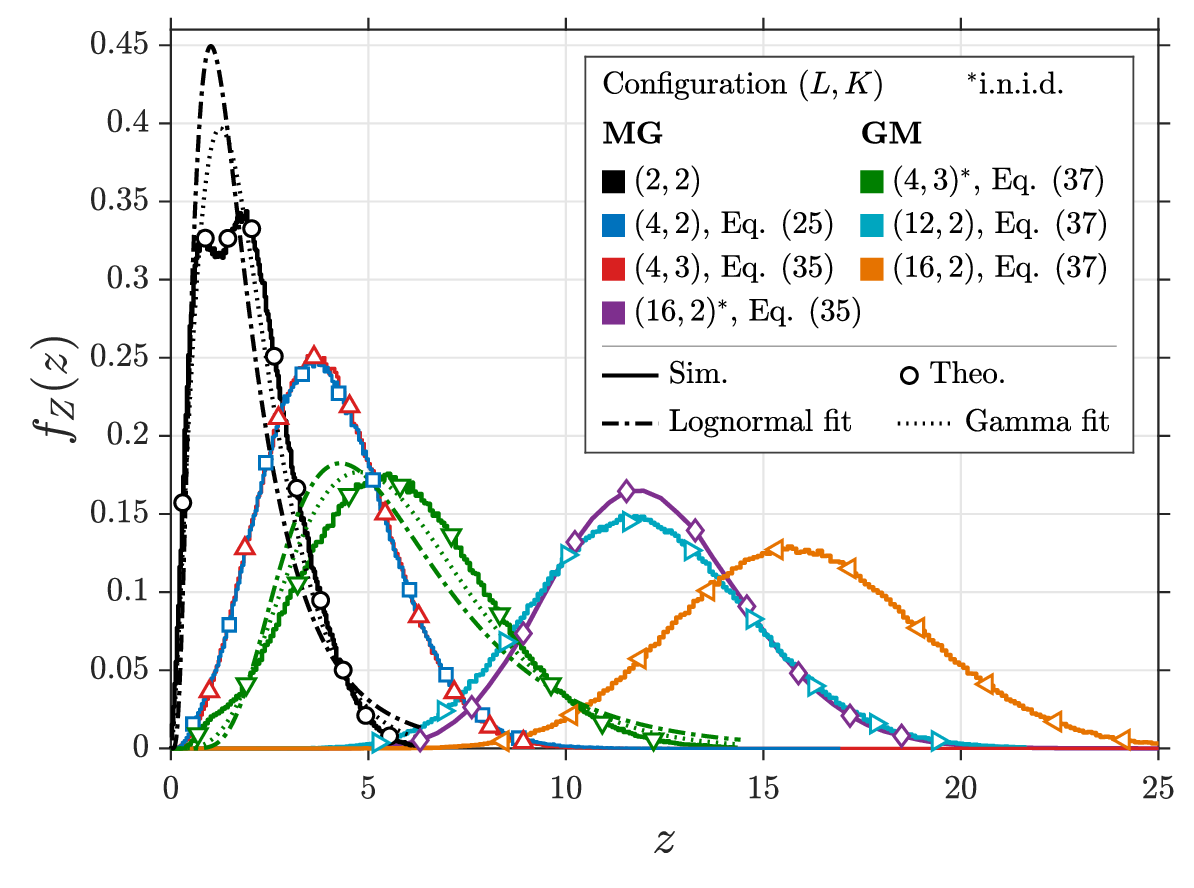}
 \caption{Empirical and analytical PDFs of sums of squared MG and GM variables.}
\label{fig:pdf_sum_squared_MG_GM}
\end{figure}

Fig.~\ref{fig:pdf_sum_squared_MG_GM} illustrates the \gls{pdf} of the sum of squared \gls{mg} and \gls{gm} \glspl{rv}, obtained via Monte Carlo simulations and analytically using the proposed framework. Parameters are derived from measurement-based \gls{thz} small-scale fading distributions~\cite{papasotiriou2023outdoor}. Both \gls{iid} and \gls{inid} \glspl{rv} are considered, with the latter incorporating heterogeneity. The \gls{mg} examples use parameter sets from TX17--RX1 and TX4--RX1 links, while the \gls{gm} cases include the TX25--RX2 link \cite{papasotiriou2023outdoor}. Additional controlled variability is introduced in the \gls{inid} cases to capture non-identical behavior. We examine different numbers of mixture components ($K\!=\!2,3$). The analytical curves match the empirical densities. A larger $L$ is associated with a shift toward larger $z$. For a benchmark against commonly used approximations, we evaluate the fitting performance of single gamma and lognormal \gls{rv}s across multiple cases ($L\!=\!2$ and $L\!=\!4$). The single gamma and lognormal fits deviate in both cases and fail to capture the multi-peak behavior exhibited by the \gls{mg}. The comparison supports retaining the component structure rather than replacing all configurations with a single fading law. 

The computational cost depends on $K$, $L$, the \gls{mg} approximation order $\Psi$, and the \gls{gm} truncation order $N_{\mathrm{GM}}$. Separating the conditional sum distributions from their mixture weights leaves $K^L$ configurations in the general \gls{inid} case. For \gls{iid} mixtures, grouping identical component counts reduces this number to $\binom{L+K-1}{K-1}$. For $K=2$ and $L=16$, only $17$ configurations replace $65{,}536$ ordered selections. The conditional parameters can be computed once and reused across power levels, although the general \gls{inid} configuration count remains exponential.

\begin{figure}[!htb]
  \centering    \includegraphics[width=0.48\textwidth]{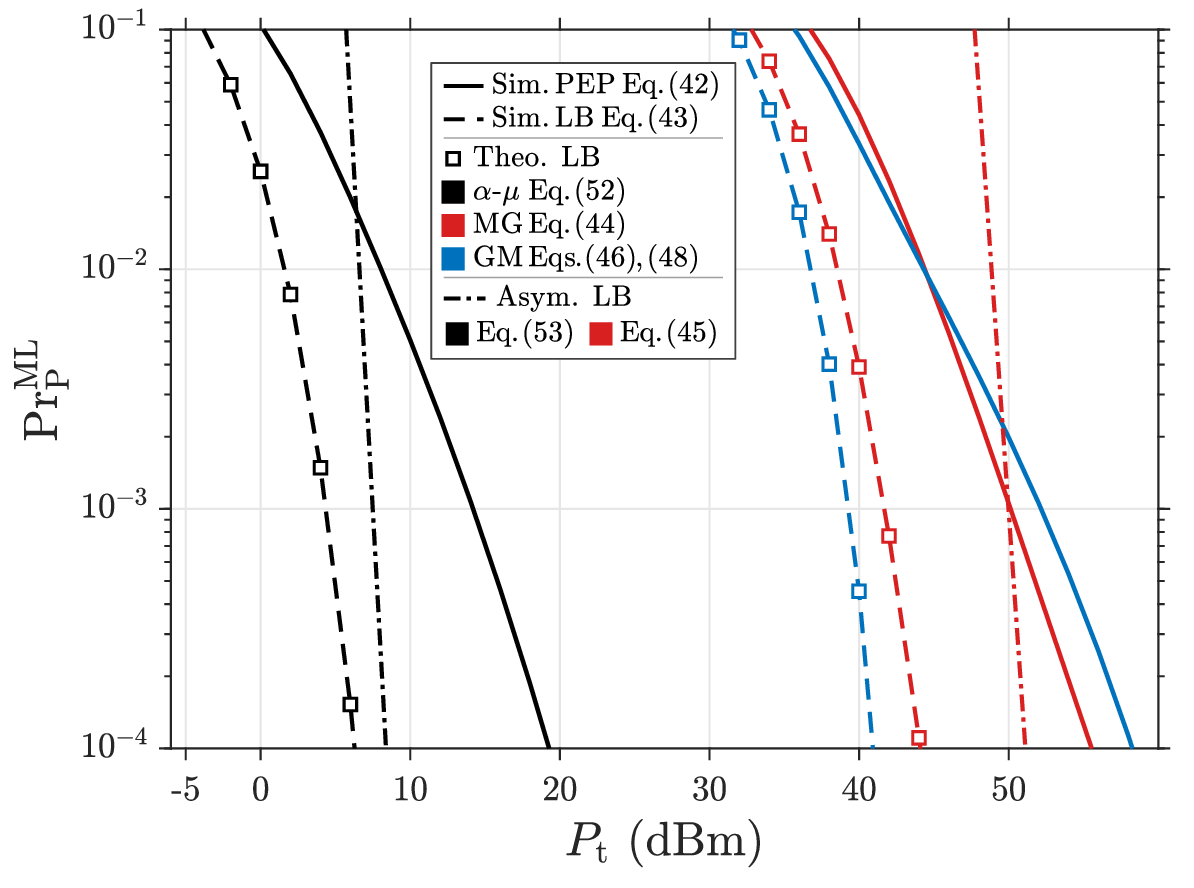}\caption{$\mathrm{Pr}_{\mathrm P}^{\mathrm{ML}}$, empirical and analytical evaluations of its lower bounds, and high-SNR approximations: \(2\!\times\!2\) MIMO, QPSK, THz $\alpha\!-\!\mu$ indoor and MG/GM outdoor.}
\label{fig:Prp_all}
\end{figure}

Figure~\ref{fig:Prp_all} compares the simulated $\mathrm{Pr}_{\mathrm P}^{\mathrm{ML}}$ with empirical and analytical evaluations of its lower bound for $2\times2$ \gls{mimo} with \gls{qpsk}. For the mixture-based cases, $K=2$ is used. The outdoor \gls{mg} and \gls{gm} cases employ the TX4--RX1 and TX25--RX2 \gls{thz} measurement-based parameter sets, respectively \cite{papasotiriou2023outdoor}. As for the indoor $\alpha$--$\mu$ case, we used the
$10.04$~m parameter set \cite{papasotiriou2021experimentally}. The analytical evaluations closely follow their corresponding empirical lower bound curves. 

The high-\gls{snr} expressions in \eqref{eq:MG_PrP_high_snr}, \eqref{eq:GM_PrP_high_snr},
and \eqref{eq:alpha_PrP_high_snr} give the lower-bound decay exponents $k_\star$, $L/2$, and $\alpha_z\mu_z$, respectively. For \gls{iid} $\alpha$--$\mu$ amplitude fading, $\alpha_z\mu_z = \frac{\alpha\mu L}{2}$.

\begin{figure}[!t]
  \centering    \includegraphics[width=0.48\textwidth]{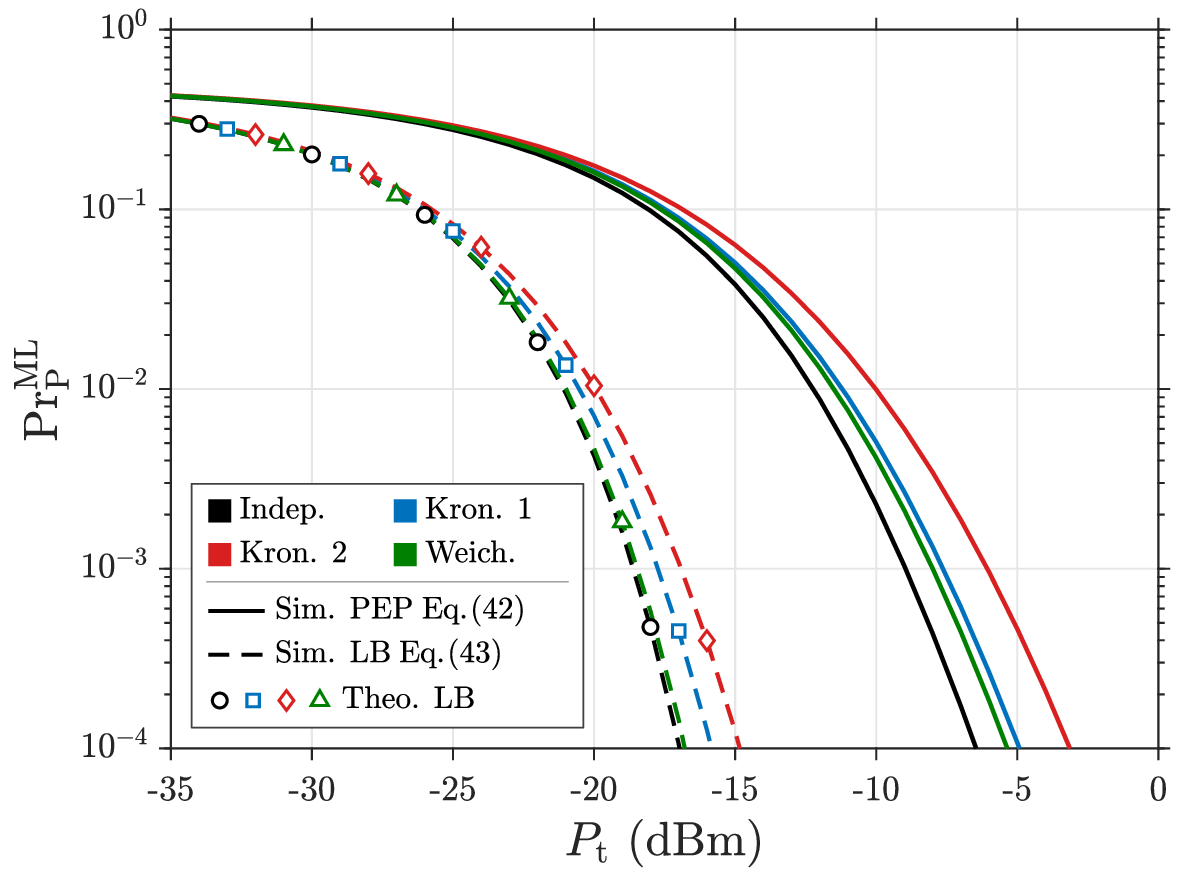}\caption{Correlation effect on $\mathrm{Pr}_{\mathrm{P}}^{\mathrm{ML}}$: $6\!\times\!6$ MIMO, $\alpha\!-\!\mu$ THz indoor, QPSK.}
\label{fig:Correlation}
\end{figure}

To assess the effect of correlation, we plot in Fig.~\ref{fig:Correlation} $\mathrm{Pr}_{\mathrm{P}}^{\mathrm{ML}}$ for $6\times6$ THz MIMO under $\alpha$--$\mu$ small-scale fading at a \unit[3.15]{m} distance \cite{papasotiriou2021experimentally}. Four spatial channel models are compared. The first is the independent \gls{mimo} baseline, followed by two Kronecker-exponential models with $(\rho_r,\rho_t)=(0.62,0.70)$ and $(0.82,0.75)$ and, finally, the Weichselberger correlation model. The Weichselberger coupling matches the marginal covariances of the first Kronecker case. For the selected symbol pair ($\|\mathbf d\|_2^2=22$), the two Kronecker cases and the Weichselberger case require $1.3$, $2.9$, and $1.0$~dB more transmit power, respectively, than the independent case at $\mathrm{Pr}_{\mathrm P}^{\mathrm{ML}}=10^{-3}$. The dashed curves use the Frobenius norm of each channel realization in~\eqref{eq:lower_bound_ML_1}.


\begin{figure}[!htb]
  \centering    \includegraphics[width=0.48\textwidth]{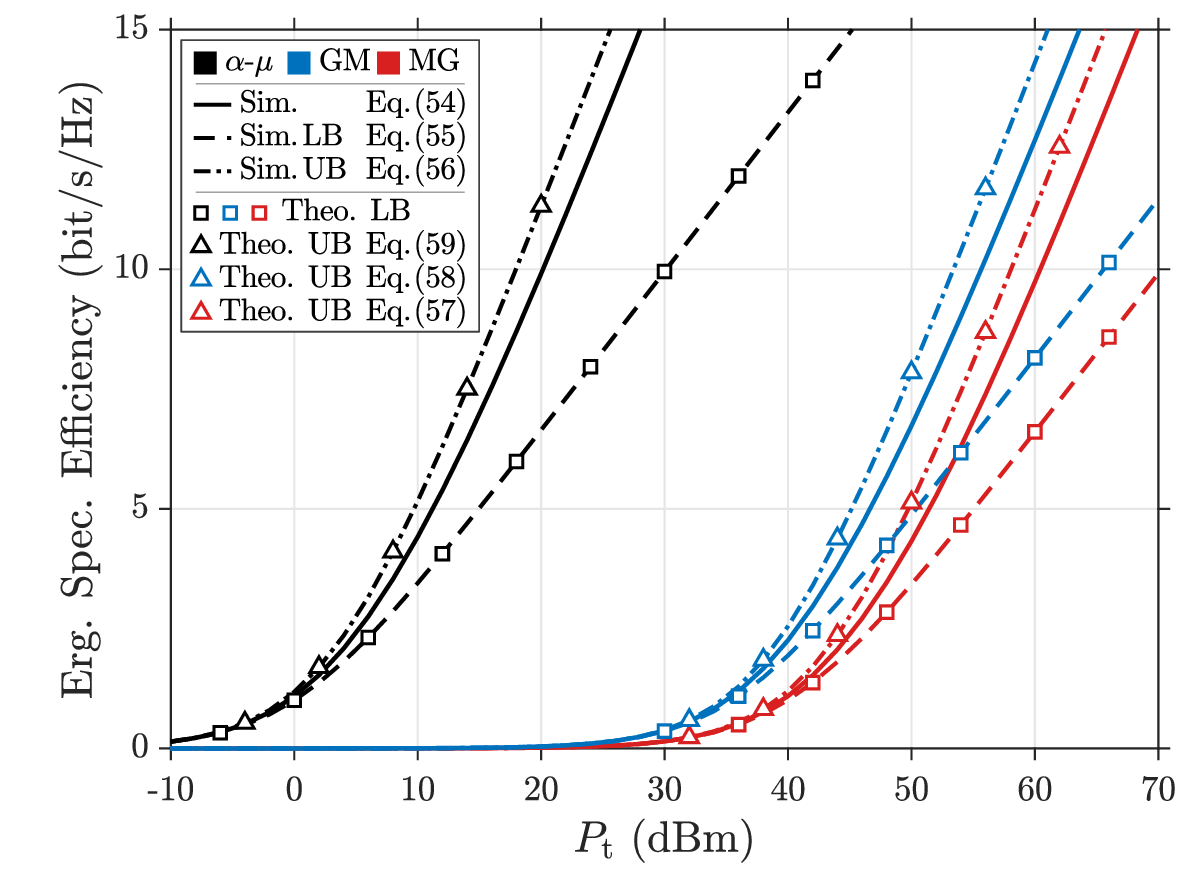}\caption{Ergodic spectral efficiency and bounds for $2\!\times\!2$ MIMO, indoor $\alpha$--$\mu$, outdoor MG/GM fading with $K=2$, Gaussian signaling, and $f_{\mathrm c}\!=\!0.142$ THz.}
\label{fig:capacity_all}
\end{figure}

Fig.~\ref{fig:capacity_all} shows the empirical ergodic spectral efficiency together with empirical and analytical trace bounds for $2\times2$ \gls{mimo}. The indoor $\alpha$--$\mu$ case uses the \unit[10.04]{m}
measurement-based parameter set \cite{papasotiriou2021experimentally}, while the outdoor MG and GM use the TX17--RX1 and TX25--RX2 parameters \cite{papasotiriou2023outdoor}. The analytical evaluations track their empirical
counterparts. The full rate lies between the empirical trace bounds, but their separation increases with transmit power. This agrees with Section~\ref{sec:perf_analysis_capacity}: both bounds are first-order tight at low \gls{snr}, whereas, for full-rank channels with $s>1$, the upper bound retains prelog $s$ and the lower bound has a prelog factor of one. The upper bound follows the high-power trend more closely, while the lower bound becomes increasingly conservative. These benchmarks indicate when total channel energy suffices for rate estimation and when the distribution of energy across spatial modes must be retained.

\begin{figure}[!t]
  \centering    \includegraphics[width=0.48\textwidth]{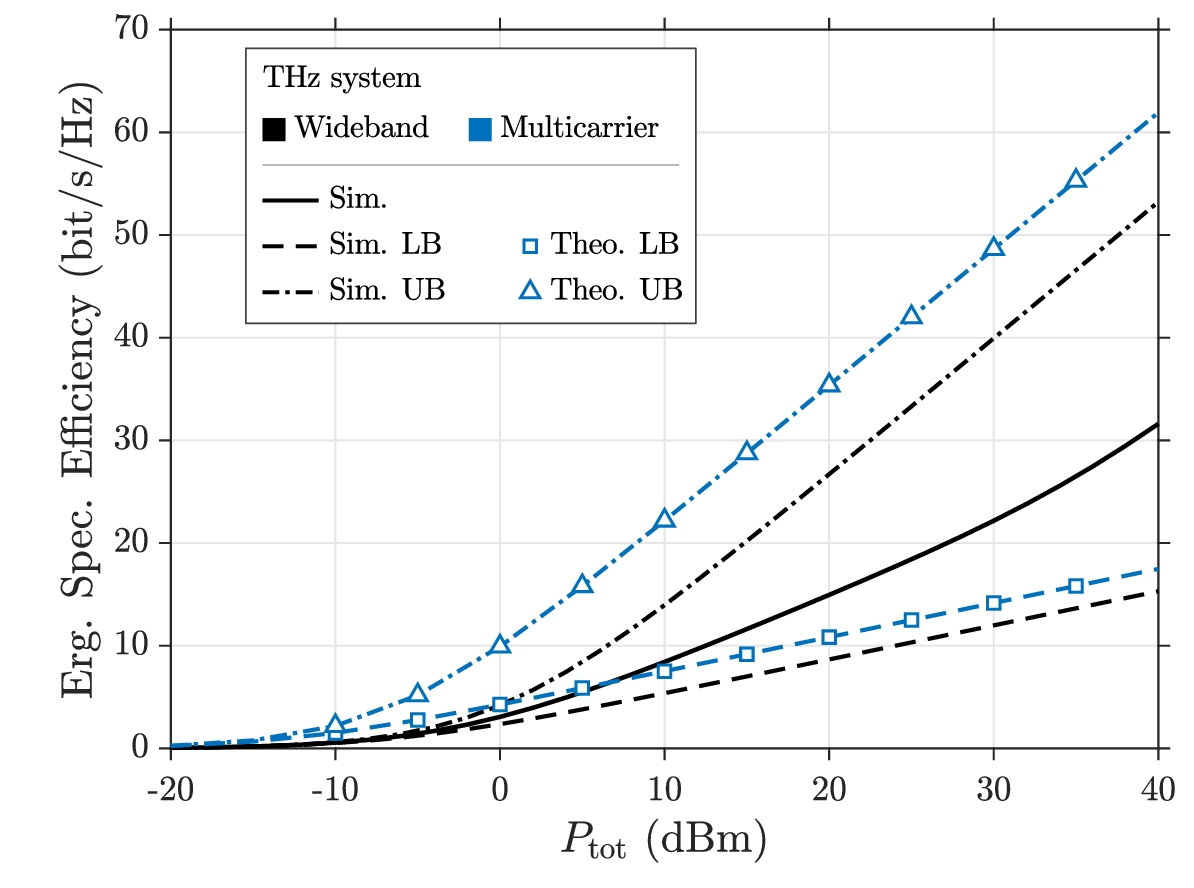}\caption{Ergodic spectral efficiency bounds for $4\!\times\!4$ MIMO, THz Wideband and aggregate multicarrier comparison $f_{\mathrm{c}}=0.142$ THz.}
\label{fig:capacity_all_wideband}
\end{figure}

Fig.~\ref{fig:capacity_all_wideband} illustrates the empirical ergodic spectral efficiency under two \gls{thz} indoor scenarios. The first is a realistic \gls{thz} wideband \gls{mimo} channel generated using the TeraMIMO framework~\cite{tarboush9591285}, along with its corresponding empirical lower and upper bounds. The second constitutes the empirical and theoretical bounds obtained from a multicarrier \gls{mimo}, where the entries of each subcarrier channel matrix $\mathbf{H}[k]$ are assumed to be independent and to follow~\eqref{eq:H_factor} with $\alpha\mhyphen\mu$ small-scale fading. To have the closest comparative models, both setups are configured with matching system parameters, including carrier frequency $f_{\mathrm c} = \unit[142]{GHz}$, a bandwidth of $\unit[14.2]{GHz}$, $N_{\mathrm{sc}} = 64$, communication distance, transmit power, and measurement conditions. The analytical multicarrier bounds follow their empirical counterparts, validating the per-subcarrier evaluation for the adopted model. Their offset from TeraMIMO reflects the different channel ensembles. In particular, the lower bound exceeds the TeraMIMO rate at lower powers. Even under the assumption of independent subcarrier entries, multicarrier-based models can offer meaningful insights for practical \gls{thz} wideband systems.


\begin{figure*}[t]
    \centering
    \subfloat[Bit error rate]{
        \includegraphics[width=0.319\textwidth]{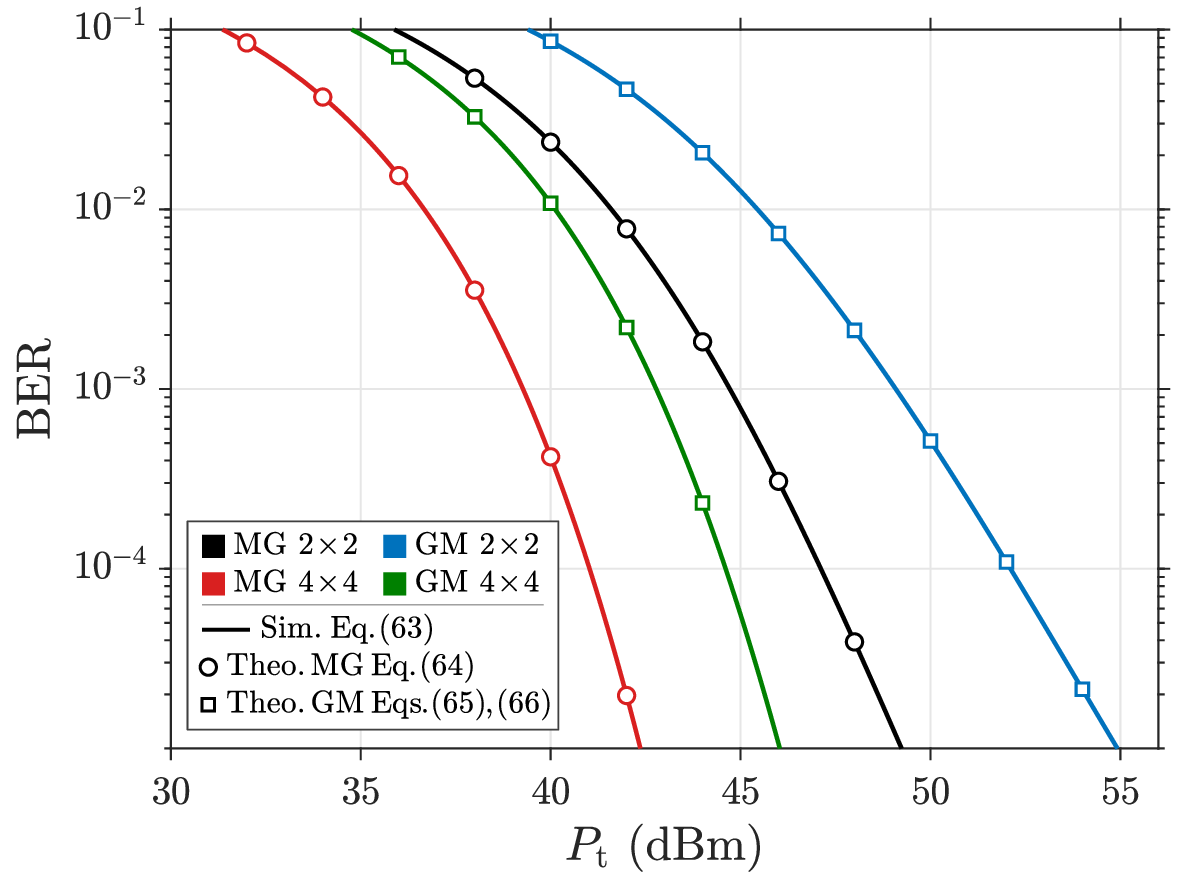}
        \label{fig:BER_OSTBC_MG_GM}
    }
    \hfill
    \subfloat[Outage probability]{
        \includegraphics[width=0.319\textwidth]{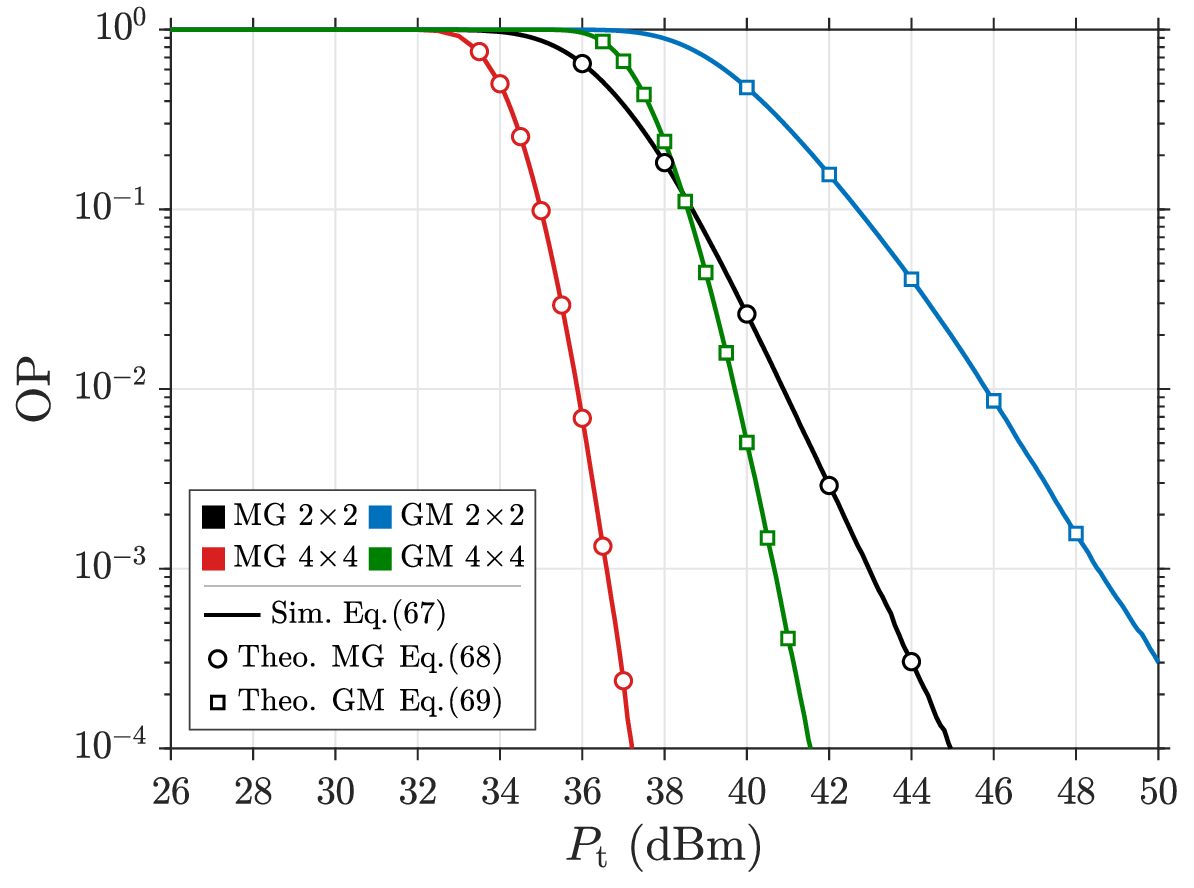}
        \label{fig:OP_OSTBC_MG_GM}
    }
    \hfill
    \subfloat[Ergodic spectral efficiency]{
        \includegraphics[width=0.319\textwidth]{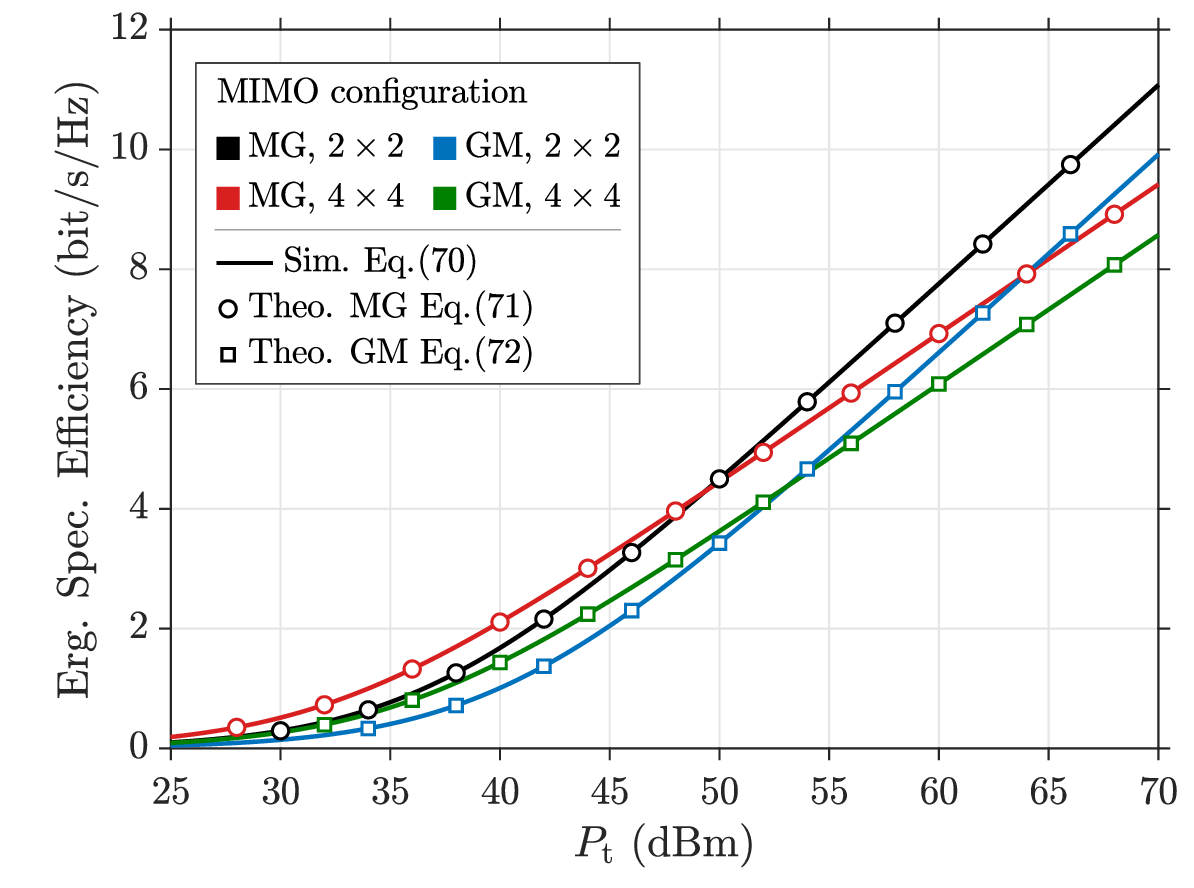}
        \label{fig:CC_OSTBC_MG_GM}
    }
    \caption{OSTBC-MIMO performance under outdoor MG and GM fading with $K=2$: (a) BPSK BER, (b) outage probability, and (c) ergodic spectral efficiency.}
    \label{fig:OSTBC_MG_GM_all}
\end{figure*}

Fig.~\ref{fig:BER_OSTBC_MG_GM}--\ref{fig:CC_OSTBC_MG_GM} show empirical and analytical results for \gls{ostbc} \gls{mimo} over outdoor mixture-based \gls{mg} and \gls{gm} channels ($2\times2$ and $4\times4$). The $2\times2$ and $4\times4$ systems use code rates $r_{\mathrm c}=1$ and $3/4$, respectively, with an outage target of $R_s=1$~bit/s/Hz. The results agree closely for all three metrics. At $\bar P_E=10^{-3}$, the $4\times4$ system requires $5.45$~dB less transmit power for \gls{mg} and $6.31$~dB less for \gls{gm}. The larger array also improves outage performance.
The $2\times2$ rate overtakes the $4\times4$ rate near $49.3$~dBm for \gls{mg} and $53.1$~dBm for \gls{gm}, consistent with $\bar C=r_{\mathrm c}\log_2\bar\gamma+\mathcal O(1)$. Thus, the additional diversity improves reliability, while the code rate determines the eventual spectral-efficiency growth.

\section{Conclusions}
\label{sec:conclusion}
In this work, we developed a unified analytical framework to evaluate the performance of \gls{mimo} systems in the \gls{thz} band. Two approximation methods were proposed to characterize the distribution of the sum of squared \gls{mg} \glspl{rv}, with the second approach enabling a tractable extension to \gls{gm} and other mixture-based models. Together with the previously established $\alpha$--$\mu$ model, these formulations provide tractable distributional
representations for the squared Frobenius norm of \gls{thz} \gls{mimo} channels. Using these statistics, we derived analytical expressions for key performance metrics. For generic \gls{mimo} systems, we obtained \gls{pep} lower bounds for \gls{ml} detection and established upper and lower ergodic spectral efficiency bounds. Furthermore, analytical expressions for \gls{ber}, \gls{op}, and ergodic spectral efficiency under \gls{mg} and \gls{gm} \gls{thz} fading were presented for the \gls{ostbc} \gls{mimo} case. Simulations corroborate the analytical evaluations and
illustrate the effects of spatial correlation and
\gls{snr} on bound tightness.

\appendices
\counterwithin*{equation}{section}
\renewcommand\theequation{\thesection.\arabic{equation}}

\section{}
\label{sec:prop1_proof}

For a given component combination $\mathbf j$, let $S=S_{\mathbf j}$, $V=V_{\mathbf j}$, $A=A_{\mathbf j}$, and $k=k_{\mathbf j}$. We define $\nu$ as the distribution of $V$ on $[\psi_-,\psi_+]$, where $\psi_-=\underline\psi_{\mathbf j}$ and $\psi_+=\overline\psi_{\mathbf j}$ satisfy $0<\psi_-\leq\psi_+<\infty$. The exact density is $f_S(z)=Az^{k-1}\mathbb E[e^{-V\sqrt z}]$. Tonelli's theorem~\cite[Thm.~2.37]{folland1999real} and the substitution $u=\sqrt z$ give
\begin{align}
    \mathbb E[S^n]=2A\Gamma(2k+2n)\mathbb E[V^{-2k-2n}] \nonumber
\end{align}
for $n\geq0$. In particular, $2A\Gamma(2k)\mathbb E[V^{-2k}]=1$. Thus, we define a probability distribution $\widetilde\nu$ on $I=[\psi_+^{-2},\psi_-^{-2}]$ by
\[
\int_I h\,d\widetilde\nu
=
2A\Gamma(2k)\mathbb E[V^{-2k}h(V^{-2})].
\]
With $t_m=\rho_m^{-2}$ and $p_m=2A\Gamma(2k)c_m\rho_m^{-2k}$, \eqref{eq:mg_moment_matching} becomes
\[
\sum_{m=1}^{\Psi}p_mt_m^n
=
\int_I t^n\,d\widetilde\nu(t),
\qquad
n=0,\ldots,2\Psi-1.
\]
Thus, the weighted sum integrates every polynomial of degree at most $2\Psi-1$ exactly. For $L\geq2$, the mapping $V=\psi(\widetilde X_1,\ldots,\widetilde X_{L-1})$ is continuous and non-constant in $\widetilde X_1$. Since the joint Beta density is strictly positive on $(0,1)^{L-1}$, the distribution of $V$ has an interval in its support. The positive reweighting and transformation $t=V^{-2}$ preserve this property. Gauss quadrature~\cite[Secs.~2.1 and 3.1]{gautschi1999quadrature} therefore provides $\Psi$ distinct nodes $t_m\in I$ and positive weights $p_m$ satisfying the moment equations. Consequently, $\rho_m=t_m^{-1/2}$ and $c_m=\frac{p_m}{2A\Gamma(2k)t_m^k}$ satisfy the positivity and support constraints, and $\sum_m p_m=1$ normalizes the density.
Two exact rules with at most $\Psi$ nodes agree on polynomials through degree $2\Psi-1$. Interpolation on their combined nodes therefore identifies each weight. For $L=1$, the exact density is recovered with $c_1=1$ and $\rho_1=b_{j_1,1}^{-1}$.

To establish convergence, we define
\[
\varphi_k(z,t)
= \frac{z^{k-1}e^{-\sqrt{\frac{z}{t}}}}{2\Gamma(2k)t^k}.
\]
\begin{align}
    f_S(z) = \int_I\varphi_k(z,t)\,d\widetilde\nu(t) \quad \text{and} \quad \widetilde f_{S,\Psi}(z) = \sum_m p_m\varphi_k(z,t_m). \nonumber
\end{align}
By polynomial exactness, and since $p_m\!>\!0$ and $\sum_m p_m\!=\!1$, the quadrature error for any continuous function $h$ on $I$ is bounded by $2\|h\!-\!P\|_{\infty,I}$ for every polynomial $P$ of degree at most $2\Psi\!-\!1$. Since $\varphi_k(z,\cdot)$ is continuous on $I$ for each $z\!>\!0$, the Weierstrass approximation theorem~\cite[Thm.~4.45]{folland1999real} gives
\(
\widetilde f_{S,\Psi}(z)\!\to\! f_S(z).
\)
Both densities are bounded by the integrable function
\[ \frac{\psi_+^{2k}z^{k-1}e^{-\psi_-\sqrt z}}{2\Gamma(2k)}.
\]
Dominated convergence~\cite[Thm.~2.24]{folland1999real} thus yields
$\|\widetilde f_{S,\Psi}-f_S\|_1\to0$.
For fixed parameters and finite $K,L$, averaging over component combinations preserves this limit. Finally,
\[
\sup_{z\geq0}
|\widetilde F_{Z,\Psi}(z)-F_Z(z)|
\leq
\|\widetilde f_{Z,\Psi}-f_Z\|_1
\]
establishes uniform \gls{cdf} convergence.

\section{}
\label{sec:appendix_MG_pdf_mixture}

For a fixed mixture combination $\mathbf i=[i_1,\ldots,i_L]$, the selected amplitudes are independent gamma \glspl{rv}, $X_{i_\ell,\ell}\sim\mathrm{Gamma}(a_{i_\ell,\ell},b_{i_\ell,\ell})$. With $Y_{i_\ell,\ell}=X_{i_\ell,\ell}^{2}$, the change of variables $y=x^2$ gives $f_{Y_{i_\ell,\ell}}(y)=
\frac{y^{\frac{a_{i_\ell,\ell}}{2}-1}e^{-\frac{\sqrt y}{b_{i_\ell,\ell}}}}
{2b_{i_\ell,\ell}^{a_{i_\ell,\ell}}\Gamma(a_{i_\ell,\ell})}$, $y>0$, with $\mathbb E[Y_{i_\ell,\ell}^{n}]=b_{i_\ell,\ell}^{2n}\frac{\Gamma(a_{i_\ell,\ell}+2n)}{\Gamma(a_{i_\ell,\ell})}$. For the conditional sum $S_{\mathbf i}=\sum_{\ell=1}^{L}Y_{i_\ell,\ell}$, the $L$-fold convolution derived in Section~\ref{sec:dist_approx} yields
\begin{align}
f_{S_{\mathbf i}}(z)
=
A_{\mathbf i}z^{k_{\mathbf i}-1}\mathcal T_{\mathbf i}(z),
\end{align}
where $k_{\mathbf i}=\frac{1}{2}\sum_{\ell=1}^{L}a_{i_\ell,\ell}$ and $A_{\mathbf i}=\frac{1}{\Gamma(k_{\mathbf i})}\prod_{\ell=1}^{L}\frac{\Gamma\left(\frac{a_{i_\ell,\ell}}{2}\right)}{2b_{i_\ell,\ell}^{a_{i_\ell,\ell}}\Gamma(a_{i_\ell,\ell})}$. Using the finite exponential-sum approximation introduced in Section~\ref{sec:dist_approx}, $\mathcal T_{\mathbf i}(z)\approx\sum_{m=1}^{\Psi}c_{\mathbf i,m}e^{-\rho_{\mathbf i,m}\sqrt z}$, where the parameters follow from~\eqref{eq:mg_moment_matching}. Hence,
\begin{equation}
f_{S_{\mathbf i}}(z)
\approx
A_{\mathbf i}z^{k_{\mathbf i}-1}
\sum_{m=1}^{\Psi}c_{\mathbf i,m}e^{-\rho_{\mathbf i,m}\sqrt z}.
\label{eq:b2}
\end{equation}
The conditional moments used in the matching procedure follow from the multinomial expansion in~\eqref{eq:moment_n_power}. In particular, the $n=0$ equation ensures normalization of the finite conditional density. Integrating equation~\eqref{eq:b2} and using $\int_0^z x^{k-1}e^{-\rho\sqrt x}dx=\frac{2}{\rho^{2k}}\gamma(2k,\rho\sqrt z)$ gives
\begin{align}
F_{S_{\mathbf i}}(z)
\approx
A_{\mathbf i}\sum_{m=1}^{\Psi}
c_{\mathbf i,m}\frac{2}{\rho_{\mathbf i,m}^{2k_{\mathbf i}}}
\gamma\left(2k_{\mathbf i},\rho_{\mathbf i,m}\sqrt z\right).
\end{align}
Finally, the component combination $\mathbf i$ occurs with probability $w_{\mathbf i}=\prod_{\ell=1}^{L}w_{i_\ell,\ell}$. Averaging the conditional \gls{pdf} and \gls{cdf} over all $\mathbf i\in\{1,\ldots,K\}^{L}$ according to~\eqref{eq:mixture_pdf} yields \eqref{eq:mg_frobenius_pdf} and~\eqref{eq:mg_frobenius_cdf}.

\section{}
\label{sec:appendix_GM_pdf_mixture}
For a given mixture combination $\mathbf{i}=[i_1,\ldots,i_L]$, the latent Gaussian components are independent with $G_{i_\ell,\ell}\sim \mathcal{N}(\mu_{i_\ell,\ell},\sigma_{i_\ell,\ell}^2)$. Since the physical amplitude satisfies $X_{i_\ell,\ell}^2=|G_{i_\ell,\ell}|^2=G_{i_\ell,\ell}^2$, the corresponding sum remains a positive-definite noncentral  Gaussian quadratic form. After incorporating the deterministic large-scale amplitude $|h_{\mathrm p,\ell}|$,
\begin{align}
\!\!\!\!S_{\mathbf i}
&= \!\sum_{\ell=1}^{L}
\lambda_{\mathbf i,\ell}
\left(U_\ell+\delta_{\mathbf i,\ell}\right)^2,\,
\lambda_{\mathbf i,\ell}
= \!|h_{\mathrm p,\ell}|^2\sigma_{i_\ell,\ell}^2,\,
\delta_{\mathbf i,\ell}
\!=\!\frac{\mu_{i_\ell,\ell}}{\sigma_{i_\ell,\ell}},
\end{align}
where $U_\ell\sim\mathcal N(0,1)$. Following the central chi-square series representations in~\cite{kotz1967series}, its conditional \gls{pdf} is
\begin{align}
f_{S_{\mathbf i}}(z)
&=u(z)\sum_{k=0}^{\infty}c_{\mathbf i,k}
\frac{z^{\frac{L}{2}+k-1}e^{-\frac{z}{2\epsilon_{\mathbf i}}}}
{(2\epsilon_{\mathbf i})^{\frac{L}{2}+k}
\Gamma\!\left(\frac{L}{2}+k\right)},
\label{eq:quadratic_form_chi}
\end{align}
where $0<\epsilon_{\mathbf i}\leq \min_{\ell}\lambda_{\mathbf i,\ell}$, and $\gamma_{\mathbf i,\ell}=1-\frac{\epsilon_{\mathbf i}}{\lambda_{\mathbf i,\ell}}$. The coefficients are obtained recursively as
\begin{align}
c_{\mathbf i,0}
&=
e^{-\frac12\sum_{\ell=1}^{L}\delta_{\mathbf i,\ell}^{2}}
\prod_{\ell=1}^{L}
\left(\frac{\epsilon_{\mathbf i}}
{\lambda_{\mathbf i,\ell}}\right)^{\frac12},
\,
c_{\mathbf i,k}
=\frac{1}{2k}\sum_{r=0}^{k-1}
d_{\mathbf i,k-r}c_{\mathbf i,r},
\nonumber\\
d_{\mathbf i,k}
&=
\sum_{\ell=1}^{L}\gamma_{\mathbf i,\ell}^{\,k}
+k\epsilon_{\mathbf i}
\sum_{\ell=1}^{L}
\frac{\delta_{\mathbf i,\ell}^{2}}
{\lambda_{\mathbf i,\ell}}
\gamma_{\mathbf i,\ell}^{\,k-1}, \,\, k\geq1 .
\end{align}
Under the stated range of $\epsilon_{\mathbf i}$, $c_{\mathbf i,k}\!\geq\!0$ and $\sum_{k=0}^{\infty}c_{\mathbf i,k}\!=\!1$ \cite{kotz1967series}. Termwise integration of \eqref{eq:quadratic_form_chi} gives the conditional \gls{cdf}, and averaging both expressions using \eqref{eq:mixture_pdf} yields Theorem~\ref{thm:theo3}.

\section{}
\label{sec:appendix_MG_PrP}

The distribution of $|h_{q_{\mathrm{r}},q_{\mathrm{t}}}|$, when modeled as a MG, remains MG, but its component scale parameter is scaled by $|{h_{\mathrm{p}}}_{q_{\mathrm r},q_{\mathrm t}}|$. We evaluate the lower bound in~\eqref{eq:lower_bound_ML_1} using~\eqref{eq:mg_frobenius_pdf}, with $L=Q_{\mathrm t}Q_{\mathrm r}$:
\begin{align}
    & \mathrm{Pr}_{\mathrm{P}}^{\mathrm{ML}}  \stackrel{(\mathrm{a})}{\geq} \int_0^{\infty} Q\left(\frac{\sqrt{P_{\mathrm{t}}}\norm{\mathbf{d}}_{2}}{\sqrt{2}\sigma\sqrt{Q_{\mathrm{t}}}} \sqrt{z}\right) f_{\norm{\mathbf{H}}_{\mathrm{F}}^{2}}(z) \, dz \nonumber \\
    & \stackrel{(\mathrm{b})}{\approx} \int_0^{\infty} \frac{1}{2} \operatorname{erfc} \left( \sqrt{\frac{P_{\mathrm{t}}\norm{\mathbf{d}}_{2}^{2} z}{4\sigma^2Q_{\mathrm{t}}}} \right) \sum_{\mathbf{i} \in \{1, \dots, K\}^{L}} \sum_{m=1}^{\Psi} w_{\mathbf{i}}\, c_{\mathbf{i},m} \nonumber \\
    & \quad \times A_{\mathbf{i}}\, z^{k_{\mathbf{i}} - 1} e^{-\rho_{\mathbf{i},m} \sqrt{z}} \, dz = \sum_{\mathbf{i} \in \{1, \dots, K\}^{L}} w_{\mathbf{i}}\, A_{\mathbf{i}}\sum_{m=1}^{\Psi} c_{\mathbf{i},m}\int_0^{\infty} z^{k_{\mathbf{i}} - 1} \nonumber \\
    & \quad \times \frac{1}{2} \operatorname{erfc} \left( \sqrt{\frac{P_{\mathrm{t}}\norm{\mathbf{d}}_{2}^{2} z}{4\sigma^2Q_{\mathrm{t}}}} \right) e^{-\rho_{\mathbf{i},m} \sqrt{z}} \, dz \nonumber \\
    & \stackrel{(\mathrm{c})}{=} \sum_{\mathbf{i} \in \{1, \dots, K\}^{L}} \frac{w_{\mathbf{i}}\, A_{\mathbf{i}}}{2\sqrt{\pi}}\sum_{m=1}^{\Psi} c_{\mathbf{i},m} \int_0^{\infty} z^{k_{\mathbf{i}} - 1} 
        {G}^{2,0}_{1,2} \left( \frac{P_{\mathrm{t}}\norm{\mathbf{d}}_{2}^{2} z}{4\sigma^2Q_{\mathrm{t}}} \middle|
        \begin{matrix} 1 \\ 0, \frac{1}{2} \end{matrix} \right) \nonumber \\
    & \quad \times G_{0,1}^{1,0} \left[ \rho_{\mathbf{i},m} \sqrt{z} \Bigg| \begin{array}{c} \sim \\ 0 \end{array} \right] dz, \nonumber
\end{align}
where in $\stackrel{(\mathrm{a})}{\geq}$ we use \eqref{eq:lower_bound_ML_1}, in $\stackrel{(\mathrm{b})}{\approx}$ we use the \gls{pdf} of $\norm{\mathbf{H}}_{\mathrm{F}}^{2}$ from \eqref{eq:mg_frobenius_pdf} and \({Q}(a\sqrt{x}) \!=\! \frac{1}{2} \operatorname{erfc} \left( \sqrt{\frac{a^2 x}{2}} \right)\), and in $\stackrel{(\mathrm{c})}{=}$, we express the erfc function in its Meijer-$G$ function \cite{prudnikov1986integrals}, \(\operatorname{erfc}(\sqrt{x}) \!=\! \frac{1}{\sqrt{\pi}} {G}^{2,0}_{1,2} \left( x \middle|\begin{matrix}1 \\0, \frac{1}{2}\end{matrix}\right)\), and use $e^{-\rho_{\mathbf{i},m} \sqrt{z}} \!=\! G_{0,1}^{1,0} \left[ \rho_{\mathbf{i},m} \sqrt{z} \Bigg| \begin{array}{c} \sim \\ 0 \end{array} \right]$. The result in~\eqref{eq:prp_mg} uses the Meijer-$G$ function integration property \cite{website_wolfram}.

At high-\gls{snr}, we directly use the exact conditional representation $f_{S_{\mathbf i}}(z)\!=\!A_{\mathbf i} z^{k_{\mathbf i}-1}\mathcal T_{\mathbf i}(z)$. With $\eta_{\mathrm P}\!=\! \frac{P_{\mathrm t}\norm{\mathbf d}_{2}^{2}}{4\sigma^2Q_{\mathrm t}}$, the contribution of configuration $\mathbf i$ to \eqref{eq:lower_bound_ML_1} is
\begin{equation}
\mathrm{LB}_{\mathrm P,\mathbf i}^{\mathrm{MG}}
=
\frac{w_{\mathbf i}A_{\mathbf i}}{2}
\eta_{\mathrm P}^{-k_{\mathbf i}}
\int_{0}^{\infty}
u^{k_{\mathbf i}-1}\operatorname{erfc}(\sqrt u)\,
\mathcal T_{\mathbf i}(\frac{u}{\eta_{\mathrm P}})\,du.
\end{equation}
Since $0\!<\mathcal T_{\mathbf i}(z)\!\leq\!1$ and $\mathcal T_{\mathbf i}(z)\!\rightarrow\!1$ as $z\!\rightarrow\!0$, dominated convergence gives
\begin{equation}
\mathrm{LB}_{\mathrm P,\mathbf i}^{\mathrm{MG}}
\sim
\frac{w_{\mathbf i}A_{\mathbf i}
\Gamma(k_{\mathbf i}+\tfrac12)}
{2\sqrt{\pi}\,k_{\mathbf i}}
\eta_{\mathrm P}^{-k_{\mathbf i}}, \quad \eta_{\mathrm P} \rightarrow +\infty,
\end{equation}
where $\int_0^\infty u^{k-1}\operatorname{erfc}(\sqrt u)\,du=\frac{\Gamma(k+\tfrac12)}{k\sqrt{\pi}}$. The dominant configurations are those satisfying $k_{\mathbf i}=k_\star$, yielding \eqref{eq:MG_PrP_high_snr}.

\section{}
\label{sec:appendix_GM_PrP}
To show \eqref{eq:prp_gm_series}, we start with
\begin{align}
    & \mathrm{Pr}_{\mathrm{P}}^{\mathrm{ML}} 
     \stackrel{(\mathrm{a})}{\geq} \int_0^{\infty} 
     \frac{1}{2}\,\operatorname{erfc}\!\left( \sqrt{\frac{P_{\mathrm{t}}\norm{\mathbf{d}}_{2}^{2} }{4\sigma^2Q_{\mathrm{t}}}\,z} \right)
     \sum_{\mathbf{i} \in \{1, \dots, K\}^{L}} \sum_{k=0}^{\infty} w_{\mathbf{i}}\nonumber \\
     & \times u(z)\,c_{\mathbf{i},k}\,
        \frac{z^{\tfrac{L}{2}+k-1} e^{-\,\tfrac{z}{2\epsilon_{\mathbf{i}}}}}
             {(2 \epsilon_{\mathbf{i}})^{\tfrac{L}{2}+k}\, \Gamma\!\left(\tfrac{L}{2}+k\right)} \, dz \nonumber  \\
    & = \sum_{\mathbf{i} \in \{1, \dots, K\}^{L}} w_{\mathbf{i}}\sum_{k=0}^{\infty} 
    \frac{c_{\mathbf{i},k}}{(2 \epsilon_{\mathbf{i}})^{\tfrac{L}{2}+k}\, \Gamma\!\left(\tfrac{L}{2}+k\right)}
    \int_0^{\infty} \frac{1}{2}\nonumber \\
     & \times \operatorname{erfc}\!\left( \sqrt{\frac{P_{\mathrm{t}}\norm{\mathbf{d}}_{2}^{2} }{4\sigma^2Q_{\mathrm{t}}}\,z} \right)  
     z^{\tfrac{L}{2}+k-1} e^{-\,\tfrac{z}{2\epsilon_{\mathbf{i}}}}\, dz \nonumber \\
    & \stackrel{(\mathrm{b})}{=}  \sum_{\mathbf{i} \in \{1, \dots, K\}^{L}} w_{\mathbf{i}}\sum_{k=0}^{\infty} 
    \frac{c_{\mathbf{i},k}}{(2 \epsilon_{\mathbf{i}})^{\tfrac{L}{2}+k}\, \Gamma\!\left(\tfrac{L}{2}+k\right)}\,
    \frac{1}{2\sqrt{\pi}}
    \int_0^{\infty} \nonumber \\
    & \times z^{\tfrac{L}{2}+k-1}\,
     {G}^{2,0}_{1,2} \!\left( \frac{P_{\mathrm{t}}\norm{\mathbf{d}}_{2}^{2} }{4\sigma^2Q_{\mathrm{t}}}\, z \,\middle|
        \begin{matrix} 1 \\[1pt] 0, \tfrac{1}{2} \end{matrix} \right)
     {G}^{1,0}_{0,1} \!\left( \frac{z}{2\epsilon_{\mathbf{i}}} \,\middle|
        \begin{matrix} - \\[1pt] 0 \end{matrix} \right) dz, \nonumber 
\end{align}
where we use the \gls{pdf} of $\norm{\mathbf{H}}_{\mathrm{F}}^{2}$ from \eqref{eq:gm_frobenius_series_pdf} and \({Q}(a\sqrt{x}) \!=\! \frac{1}{2} \operatorname{erfc} \left( \sqrt{\frac{a^2 x}{2}} \right)\) in $\stackrel{(\mathrm{a})}{\geq}$, and in $\stackrel{(\mathrm{b})}{=}$, we express the erfc function in its Meijer-$G$ function form \cite{prudnikov1986integrals}, \(\operatorname{erfc}(\sqrt{x}) \!=\! \frac{1}{\sqrt{\pi}} {G}^{2,0}_{1,2} \left( x \middle|\begin{matrix}1 \\0, \frac{1}{2}\end{matrix}\right)\), and use the Meijer-$G$ function expression of the exponential, $e^{-\,\tfrac{z}{2\epsilon_{\mathbf{i}}}} \!=\! G_{0,1}^{1,0} \left[ {\,\tfrac{z}{2\epsilon_{\mathbf{i}}}} \Bigg| \begin{array}{c} \sim \\ 0 \end{array} \right]$. Finally, the Meijer-$G$ function integration property \cite{website_wolfram} is used to obtain \eqref{eq:prp_gm_series}. To prove \eqref{eq:prp_gm_hyper}:
\begin{align}
&\mathrm{Pr}_{\mathrm{P}}^{\mathrm{ML}}
\geq\!\sum_{\mathbf i\in\{1,\dots,K\}^{L}}\! w_{\mathbf i}\!
\sum_{k=0}^{\infty}\!
\frac{c_{\mathbf i,k}}{(2\epsilon_{\mathbf i})^{\tfrac{L}{2}+k}\Gamma\left(\tfrac{L}{2}+k\right)}
\!\int_0^{\infty} \tfrac{\operatorname{erfc}\!\big(\sqrt{\eta_{\mathrm P} z}\big)}{2}\nonumber \\ & \times z^{\tfrac{L}{2}+k-1}e^{-\omega z}
\,dz \stackrel{(\mathrm b)}{=}
\sum_{\mathbf i\in\{1,\dots,K\}^{L}}\! w_{\mathbf i}
\sum_{k=0}^{\infty}\!
\frac{c_{\mathbf i,k}}{(2\epsilon_{\mathbf i})^{\tfrac{L}{2}+k}\Gamma\left(\tfrac{L}{2}+k\right)}
\nonumber\\[-0.6ex]
&\times\!\int_0^{\infty}\!\Bigg[\frac{1}{\pi}
\int_{0}^{\tfrac{\pi}{2}}\!e^{-\frac{\eta_{\mathrm P} z}{\sin^2\theta} }\,d\theta\Bigg]
z^{\tfrac{L}{2}+k-1}e^{-\omega z}\,dz 
\stackrel{(\mathrm c)}{=}\!\!
\sum_{\mathbf i}\! 
\sum_{k=0}^{\infty}\! \nonumber\\[-0.6ex] & 
\frac{w_{\mathbf i}\,c_{\mathbf i,k}}{(2\epsilon_{\mathbf i})^{\tfrac{L}{2}+k}\Gamma\left(\tfrac{L}{2}+k\right)\pi}\!\int_{0}^{\tfrac{\pi}{2}}\!\Bigg[\int_0^{\infty}
z^{\tfrac{L}{2}+k-1}e^{-\left(\omega+\frac{\eta_{\mathrm P}}{\sin^2\theta}\right)z}\,dz\Bigg]d\theta
\nonumber\\[-0.6ex]
&\stackrel{(\mathrm d)}{=}\!\!\!\!\!
\sum_{\mathbf i\in\{1,\dots,K\}^{L}}\!\!\! w_{\mathbf i}
\sum_{k=0}^{\infty}\!
\tfrac{c_{\mathbf i,k}\Gamma\left(\tfrac{L}{2}+k\right)}{(2\epsilon_{\mathbf i})^{\tfrac{L}{2}+k}\Gamma\left(\tfrac{L}{2}+k\right)\pi}
\!\int_{0}^{\tfrac{\pi}{2}}\!\!\left(\omega+\frac{\eta_{\mathrm P}}{\sin^2\theta}\right)^{-\left(\tfrac{L}{2}+k\right)}\! \! d\theta, \nonumber
\end{align}
where $\eta_{\mathrm P}=\frac{P_{\mathrm t}\|\mathbf d\|_2^2}
{4\sigma^2Q_{\mathrm t}}$, $\omega=\frac{1}{2\epsilon_{\mathbf i}}$. In $\stackrel{(\mathrm b)}{=}$, we replace $\operatorname{erfc}$ by Craig’s identity, $\tfrac{1}{2}\operatorname{erfc}(\sqrt{x})=\tfrac{1}{\pi}\int_{0}^{\frac{\pi}{2}}\!e^{-\frac{x}{\sin^2\theta}}\,d\theta$, for $x>0$.
Here, $x=\eta_{\mathrm P} z$ and $\eta_{\mathrm P}>0$, so $x>0$ for $z>0$. In $\stackrel{(\mathrm c)}{=}$, we interchange the order of integration ($z\leftrightarrow\theta$), as justified by Tonelli's theorem.
In $\stackrel{(\mathrm d)}{=}$, we use $\int_0^\infty z^{a-1}e^{-bz}\,dz=\frac{\Gamma(a)}{b^a}$ for $\Re(a)>0$ and $\Re(b)>0$, with
$a=\frac{L}{2}+k$ and $b=\omega+\frac{\eta_{\mathrm P}}{\sin^2\theta}$. In the last step, we evaluate the $\theta$-integral via $x\!=\!\sin^2\theta$ and Euler’s ${}_2F_1$. Let $x\!=\!\sin^2\theta\in(0,1)$, $d\theta\!=\!\tfrac{dx}{2\sqrt{x(1-x)}}$. The integral is $
\int_{0}^{\pi/2} \left(\omega+\frac{\eta_{\mathrm P}}{\sin^2\theta}\right)^{-\left(\frac{L}{2}+k\right)}d\theta \!=\! \frac{\eta_{\mathrm P}^{-\tfrac{L}{2}-k}}{2}\int_0^1
x^{\tfrac{L}{2}+k-\frac{1}{2}}(1\!-\!x)^{-\frac{1}{2}}
\left(1+\frac{\omega}{\eta_{\mathrm P}}x\right)^{-\tfrac{L}{2}-k}dx$, which we match to Euler’s representation \cite{prudnikov1986integrals},
\begin{align}
{}_2F_1(a,b;c;-\lambda)
= \tfrac{\Gamma(c)}{\Gamma(b)\Gamma(c\!-\!b)}
  \!\int_0^1\! \frac{x^{b-1}(1\!-\!x)^{c-b-1}}{(1\!+\!\lambda x)^{a}}\,dx,
\label{eq:euler_2f1}
\end{align}
which is valid when $\Re(c)\!>\!\Re(b)\!>\!0$ with $a\!=\!\frac{L}{2}\!+\!k$, $b\!=\!\frac{L}{2}\!+\!k\!+\!\frac{1}{2}$, $c\!=\!\frac{L}{2}\!+\!k\!+\!1$, and $\lambda\!=\!\frac{\omega}{\eta_{\mathrm P}}$. Here, $a>0$, $b>0$, and $c-b=\tfrac12>0$, so the validity conditions are satisfied. As $P_{\mathrm t}\!\rightarrow\!\infty$, ${}_2F_1\!\left(
\frac{L}{2}\!+\!k,\frac{L}{2}\!+\!k\!+\!\frac{1}{2};
\frac{L}{2}\!+\!k\!+\!1;
-\frac{2\sigma^2Q_{\mathrm t}}
{\epsilon_{\mathbf i}P_{\mathrm t}\|\mathbf d\|_2^2}
\right)
\!=\!1\!+\!\mathcal O(P_{\mathrm t}^{-1})$. By~\eqref{eq:gm_pep_chernoff_tail} with $N_{\mathrm{GM}}\!=\!0$, the terms with $k\geq1$ contribute $\mathcal O(P_{\mathrm t}^{-L/2-1})$. Thus, the $k\!=\!0$ term gives~\eqref{eq:GM_PrP_high_snr}, with absolute remainder $\mathcal O(P_{\mathrm t}^{-L/2-1})$, using $c_{\mathbf i,0}$ from Appendix~\ref{sec:appendix_GM_pdf_mixture}.
For the $\alpha\mhyphen\mu$ case, convolution gives
$f_Z(z)\sim C_{\alpha\mu}z^{\alpha_z\mu_z-1}$
as $z\downarrow0$, where, by the matching condition
in Section~\ref{subsec:alpha_mu_sec_III}, $C_{\alpha\mu}=\frac{\alpha_z\beta_z^{\alpha_z\mu_z}}{\Gamma(\mu_z)}
\sum_{m=1}^{\Psi}\frac{c_m}{(\omega_m\bar z)^{\alpha_z\mu_z}}$.
Using $\int_0^\infty z^{p-1}Q(\sqrt{2\eta_{\mathrm P}z})\,dz
=\frac{\Gamma(p+\tfrac12)\eta_{\mathrm P}^{-p}}
{2p\sqrt{\pi}}$ for $p>0$, with $p=\alpha_z\mu_z$, gives~\eqref{eq:alpha_PrP_high_snr}.

\section{}
\label{sec:appendix_MG_Cerg_upper}
To prove Corollary~\ref{thm:theo6}, we proceed from \eqref{eq:mg_frobenius_pdf} as follows:
\begin{align}
& C_{\mathrm{erg}}^{(\mathrm U),\mathrm{MG}}
\approx s 
   \sum_{\mathbf{i}\in \{1,\dots,K\}^{L}}
   w_{\mathbf{i}}\,A_{\mathbf{i}}\,
   \left(\frac{P_{\mathrm t}}{Q_{\mathrm t}s\sigma^2}\right)^{-k_{\mathbf{i}}}
   \sum_{m=1}^{\Psi} c_{\mathbf{i},m} \nonumber\\
&\quad\times 
   \int_0^{\infty} 
   z^{k_{\mathbf{i}} - 1}\,
   \log_2(1 + z)\,
   e^{-\rho_{\mathbf{i},m}\sqrt{\tfrac{Q_{\mathrm t}s\sigma^2}{P_{\mathrm t}}}\,\sqrt{z}}\,dz \nonumber\\
&\stackrel{(\mathrm{a})}{=}
   2 s \!\!\!\!\!\!
   \sum_{\mathbf{i}\in \{1,\dots,K\}^{L}}\!\!\!\!\!\!
   w_{\mathbf{i}}\,A_{\mathbf{i}}\,
   \left(\frac{P_{\mathrm t}}{Q_{\mathrm t}s\sigma^2}\right)^{-k_{\mathbf{i}}}
   \sum_{m=1}^{\Psi} c_{\mathbf{i},m} \nonumber \\
   & \times
   \int_0^{\infty} 
   t^{2k_{\mathbf{i}} - 1}\,
   e^{-\rho_{\mathbf{i},m}\sqrt{\tfrac{Q_{\mathrm t}s\sigma^2}{P_{\mathrm t}}}\,t}\,
   \log_2(1 + t^2)\,dt \nonumber\\
&\!\!\stackrel{(\mathrm{b})}{=}
   \frac{s}{\ln 2} 
   \!\sum_{\mathbf{i}\in \{1,\dots,K\}^{L}} 
   \!\!\!\!\!\!\!\!\!w_{\mathbf{i}}\,A_{\mathbf{i}}\,
   \!\left(\frac{Q_{\mathrm t}s\sigma^2}{P_{\mathrm t}}\!\right)^{k_{\mathbf{i}}}\!
   \sum_{m=1}^{\Psi} \!c_{\mathbf{i},m}\,
   \mathcal{J}\!\left(\!k_{\mathbf{i}},\, \rho_{\mathbf{i},m}\sqrt{\tfrac{Q_{\mathrm t}s\sigma^2}{P_{\mathrm t}}}\right), \nonumber
\end{align}
where in $\stackrel{(\mathrm{a})}{=}$ we use the change of variable $z=t^2$, and in $\stackrel{(\mathrm{b})}{=}$ we define the canonical integral,
\begin{align}
    \mathcal J(k,r)=2\int_{0}^{\infty} u^{2k-1} e^{-r u}\,\ln(1+u^2)\,du.
    \label{eq:J_capacity}
\end{align}
To evaluate $\mathcal{J}(k,r)$, we split the integration domain $[0,\infty)$ into $[0,1]$ and $[1,\infty)$, using the convergent expansions
\begin{align}
\ln(1+u^2)&=\sum_{n=1}^{\infty}\frac{(-1)^{n+1}}{n}u^{2n}, \quad (0\le u\le1),\\[-3pt]
\ln(1+u^2)&=2\ln u+\sum_{n=1}^{\infty}\frac{(-1)^{n+1}}{n}u^{-2n}, \quad (u\ge1).
\end{align}
Interchanging sum and integral (via dominated convergence) produces three terms: a series on $[0,1]$ yielding incomplete lower gamma functions, an integral on $[1,\infty)$ with $\ln u$, and a series on $[1,\infty)$ giving incomplete upper gamma functions:
\begin{align}
& \mathcal J(k,r)
=2\sum_{n=1}^{\infty}\frac{(-1)^{n+1}}{n}\,
   \frac{\gamma(2k+2n,r)}{r^{2k+2n}}\nonumber\\ & 
   +4\int_{1}^{\infty} u^{2k-1}\ln u\,e^{-r u}\,du 
+2\sum_{n=1}^{\infty}\frac{(-1)^{n+1}}{n}\,
   \frac{\Gamma(2k-2n,r)}{r^{2k-2n}}. \nonumber
\end{align}
For the middle term, we use the identity (valid for $\nu>0$)~\cite{prudnikov1986integrals}, $\int_{1}^{\infty} u^{\nu-1} e^{-r u}\,du 
= r^{-\nu}\,\Gamma(\nu,r)$,
and differentiate both sides with respect to $\nu$, $\int_{1}^{\infty} u^{\nu-1} \ln u\, e^{-r u}\,du = \frac{\partial}{\partial \nu}\!\left(r^{-\nu}\Gamma(\nu,r)\right)$. Then, we evaluate at $\nu=2k$, $\int_{1}^{\infty} u^{2k-1} \ln u\, e^{-r u}\,du
= \left[\frac{\partial}{\partial \nu}\!\left(r^{-\nu}\Gamma(\nu,r)\right)\right]_{\nu=2k}$.
Substituting $r=\rho_{\mathbf i,m}\sqrt{\frac{Q_{\mathrm t}s\sigma^2}{P_{\mathrm t}}}$ gives~\eqref{eq:Trace_capacity_upper_series}.

For evaluation under \gls{mg} fading, let $\mathcal J_{N_{\log}}(k,r)$ denote the result obtained by truncating both logarithmic series after $N_{\log}$ terms. The alternating-series remainder gives
\begin{align}
\left|\mathcal R_{<,N_{\log}}(k,r)\right|
&\leq
\frac{2}{N_{\log}+1}
\frac{
\gamma\!\left(2k+2N_{\log}+2,r\right)
}{
r^{2k+2N_{\log}+2}
}, \nonumber\\
\left|\mathcal R_{>,N_{\log}}(k,r)\right|
&\leq
\frac{2}{N_{\log}+1}
\frac{
\Gamma\!\left(2k-2N_{\log}-2,r\right)
}{
r^{2k-2N_{\log}-2}
},
\end{align}
and therefore
$\left|\mathcal J(k,r)-\mathcal J_{N_{\log}}(k,r)\right|
\leq
\left|\mathcal R_{<,N_{\log}}(k,r)\right|
+\left|\mathcal R_{>,N_{\log}}(k,r)\right|$.
The logarithmic expansions converge absolutely for $0\leq u<1$ and $u>1$, and conditionally at $u=1$ by the alternating-series criterion. The resulting integrated series are absolutely convergent for $k,r>0$.

For the $\alpha$--$\mu$ evaluation in~\eqref{eq:upperbound_capacity_alpha_mu},
let $a=\frac{P_{\mathrm t}}{Q_{\mathrm t}s\sigma^2}$ and
$r_{<,N_{\log}}(z)$ and $r_{>,N_{\log}}(z)$ denote the pointwise logarithmic-series remainders after $N_{\log}$ terms, respectively. The alternating-series bound gives
$|r_{<,N_{\log}}(z)|\leq\frac{(az)^{N_{\log}+1}}{N_{\log}+1}$
for $az\leq1$, and $|r_{>,N_{\log}}(z)|\leq\frac{(az)^{-N_{\log}-1}}{N_{\log}+1}$ for $az\geq1$. Integration against the normalized finite density bounds the resulting
numerical rate error by $\frac{s}{(N_{\log}+1)\ln 2}$,
excluding density-approximation error. The lower bound evaluation follows by setting $s=1$.

For the exact \gls{gm} capacity series, let $C_{\mathrm{erg},N_{\mathrm{GM}}}^{(\mathrm U),\mathrm{GM}}$ denote \eqref{eq:ergcapGM} truncated to $k=0,\ldots,N_{\mathrm{GM}}$. Using $\log_2(1+x)\leq\frac{x}{\ln2}$ and the mean of each gamma component gives
\begin{align}
0
\! \leq \!
C_{\mathrm{erg}}^{(\mathrm U),\mathrm{GM}}
\!- \!
C_{\mathrm{erg},N_{\mathrm{GM}}}^{(\mathrm U),\mathrm{GM}}
\leq
\frac{2P_{\mathrm t}}{Q_{\mathrm t}\sigma^2\ln2}
\sum_{\mathbf i}w_{\mathbf i}\epsilon_{\mathbf i}
\!\!\!\!\!\sum_{k=N_{\mathrm{GM}}+1}^{\infty}
\!\!\!\!c_{\mathbf i,k}\left(\frac{L}{2}+k\right).\nonumber
\end{align}
Using the Cauchy coefficient estimate in Remark~\ref{rem:gm_truncation}, for $p>1$ satisfying $p e_{\mathbf i}<1$ for every $\mathbf i$ with $w_{\mathbf i}>0$, $C_{\mathrm{erg}}^{(\mathrm U),\mathrm{GM}}
\!-\!
C_{\mathrm{erg},N_{\mathrm{GM}}}^{(\mathrm U),\mathrm{GM}}
\leq
\frac{2P_{\mathrm t}}{Q_{\mathrm t}\sigma^2\ln2}
\sum_{\mathbf i}\frac{w_{\mathbf i}\epsilon_{\mathbf i}m_{\mathbf i}(p)}{p^{N_{\mathrm{GM}}+1}}
\left[
\frac{\frac{L}{2}+N_{\mathrm{GM}}+1}{1-p^{-1}}
\!+\!
\frac{p^{-1}}{(1-p^{-1})^2}
\right]$. The \gls{gm} truncation error decays exponentially with $N_{\mathrm{GM}}$. Adding the derived truncation error bound to the truncated series provides an upper bound on $C_{\mathrm{erg}}$ for any admissible $N_{\mathrm{GM}}$.

\section{}
\label{sec:appendix_MG_GM_Pe_OSTBC}
Eq.~\eqref{eq:BER_MG_OSTBC} follows from the \gls{pdf} in \eqref{eq:mg_frobenius_pdf} and the steps in Appendix~\ref{sec:appendix_MG_PrP}, where the upper incomplete gamma function is written in Meijer-$G$ form, $\Gamma(\eta,z)=G_{1,2}^{2,0}\!\left[z \,\Big|\, \begin{array}{c} 1 \\ 0,\eta \end{array}\right]$, and the standard Meijer-$G$ integration property~\cite{website_wolfram} is applied. For \gls{gm}, the Fox-$H$ expression follows by substituting \eqref{eq:gm_frobenius_series_pdf} into the average \gls{ber} integral and applying the product-integration identity. To obtain the representation in \eqref{eq:Pe_GM_otsbc}, we evaluate
\begin{align}
&\bar{P}_E^{\mathrm{GM}}
= \sum_{\mathbf{i}\in\{1,\dots,K\}^{L}}
\frac{w_{\mathbf{i}}}{2\Gamma(\eta)}
\sum_{k=0}^{\infty}
\frac{c_{\mathbf{i},k}}
{(2\epsilon_{\mathbf{i}})^{\frac{L}{2}+k}\Gamma\left(\frac{L}{2}+k\right)}
\nonumber\\
&\quad\times
\int_0^{\infty}
z^{\frac{L}{2}+k-1}
e^{-\frac{z}{2\epsilon_{\mathbf{i}}}}
\Gamma\!\left(\eta,a_{\mathrm b}\Upsilon z\right)\,dz,
\nonumber
\end{align}
and the problem reduces to evaluating the canonical integral
\begin{align}
&I(\nu;\om,\sig,\eta)
=\int_0^\infty z^{\nu-1}e^{-\om z}\Gamma(\eta,\sig z)\,dz \\
&\stackrel{(\mathrm a)}{=}
\int_0^\infty z^{\nu-1}e^{-\om z}(\sig z)^\eta e^{-\sig z}
\left[\int_0^\infty e^{-(\sig z)t}(1+t)^{\eta-1}dt\right]dz
\nonumber\\
&\stackrel{(\mathrm b)}{=}
\sig^\eta\int_0^\infty(1+t)^{\eta-1}
\left[\int_0^\infty z^{\nu+\eta-1}
e^{-[\om+\sig(1+t)]z}\,dz\right]dt
\nonumber\\
&\stackrel{(\mathrm c)}{=}
\sig^\eta\Gamma(\nu+\eta)
\int_0^\infty
(1+t)^{\eta-1}
[\om+\sig(1+t)]^{-(\nu+\eta)}dt
\nonumber\\
&\stackrel{(\mathrm d)}{=}
\sig^{-\nu}\Gamma(\nu+\eta)
\int_1^\infty
u^{\eta-1}
\left(u+\frac{\om}{\sig}\right)^{-(\nu+\eta)}du
\nonumber\\
&\stackrel{(\mathrm e)}{=}
\sig^{-\nu}\Gamma(\nu+\eta)
\left(\frac{\om}{\sig}\right)^{-\nu}
\int_{t_0}^{1}t^{\eta-1}(1-t)^{\nu-1}dt
\nonumber\\
&\stackrel{(\mathrm f)}{=}
\om^{-\nu}
\left[
\Gamma(\eta)\Gamma(\nu)
-\Gamma(\nu+\eta)B_{t_0}(\eta,\nu)
\right]
\nonumber\\
&\stackrel{(\mathrm g)}{=}
\om^{-\nu}
\left[
\Gamma(\eta)\Gamma(\nu)
-\frac{\Gamma(\nu+\eta)}{\eta}
t_0^\eta
{}_2F_1\!\left(\eta,1-\nu;\eta+1;t_0\right)
\right].
\nonumber
\end{align}
In $\stackrel{(\mathrm a)}{=}$, we use the upper incomplete gamma identity $\Gamma(\eta,x)=x^\eta e^{-x}U(1,1+\eta,x)$, with Kummer's $U$ integral form $U(1,1+\eta,x)=\int_0^\infty e^{-xt}(1+t)^{\eta-1}dt$, valid for $\Re(\eta)\!>\!0$~\cite{prudnikov1986integrals}. In $\stackrel{(\mathrm b)}{=}$, absolute convergence justifies interchanging the integrations, and in $\stackrel{(\mathrm c)}{=}$ the inner $z$-integral is evaluated using the gamma function. In $\stackrel{(\mathrm d)}{=}$, we set $u=1+t$ and factor out $\sig^{-\nu}$, while in $\stackrel{(\mathrm e)}{=}$ we use $t=\frac{u}{u+a}$, where $a=\frac{\om}{\sig}$ and $t_0=\frac{\sig}{\sig+\om}$. In $\stackrel{(\mathrm f)}{=}$, the result is expressed using the incomplete Beta function, and in $\stackrel{(\mathrm g)}{=}$ we apply~\cite{prudnikov1986integrals} $B_x(\eta,\nu)=\frac{x^\eta}{\eta}{}_2F_1(\eta,1-\nu;\eta+1;x)$. Finally, substituting $\om=\frac{1}{2\epsilon_{\mathbf i}}$, $\sig=a_{\mathrm b}\Upsilon$, and $\nu=\frac{L}{2}+k$ yields~\eqref{eq:Pe_GM_otsbc}. The derivation holds for $\Re(\nu)>0$, $\Re(\eta)>0$, $\sig>0$, and $\om>0$.

\bibliographystyle{IEEEtran}
\bibliography{IEEEabrv,my_bibliography}

@STRING{IEEE_J_COML       = "{IEEE} Commun. Lett."}

@STRING{IEEE_J_COM        = "{IEEE} Trans. Commun."}

@STRING{IEEE_J_IOT        = "{IEEE} Internet Things J."}

@STRING{IEEE_J_PROC       = "Proc. {IEEE}"}

@STRING{IEEE_O_ACC        = "{IEEE} Access"}

@STRING{IEEE_M_WC         = "{IEEE} Wireless Commun."}

@STRING{VTC            = "Proc. IEEE Vehic. Technol. Conf. (VTC)"}

@STRING{ICCIT            = "Proc. IEEE Int. Conf. Comput. Inf. Technol. (ICCIT)"}

@STRING{IEEE_J_Micro       = "IEEE J. Microwaves"}

@string{IEEE_OJCS = "{IEEE} Open J. Commun. Soc."}

@string{IEEE_J_TVT="IEEE Trans. Veh. Technol."}

@string{IEEE_P="Proc. IEEE"}

@string{Sci_Rep="Sci. Rep."}

@string{IEEE_C_L="IEEE Commun. Lett."}

@string{IEEE_J_W="IEEE Trans. Wirel. Commun."}

@string{W_P_C= "Wirel. Pers. Commun."}

@article{sheikh2022thz,
  title={{THz} measurements, antennas, and simulations: from the past to the future},
  author={Sheikh \emph{et al.}, F.},
  journal=IEEE_J_Micro,
  volume={3},
  number={1},
  pages={289--304},
  year={2023}
}

@article{garcia2024broad,
  title={A Broad Gaussian Class of Power Sums Are Gamma Mixtures},
  author={Garc{\'\i}a \emph{et al.}, Fernando Dar{\'\i}o Almeida},
  volume  = {24},
  number  = {1},
  pages   = {479--493},
  journal=IEEE_J_W,
  year    = {2025},
}

@article{akyildiz2022terahertz,
  title = {Terahertz band communication: an old problem revisited and research directions for the next decade},
  author = {Akyildiz \emph{et al.}, I. F.},
  journal = IEEE_J_COM,
  volume = {70},
  number = {6},
  pages = {4250--4285},
  year = {2022}
}

@ARTICLE{Jemaa2024Performance,
  author={Jemaa \emph{et al.}, Hakim},
  journal=IEEE_J_COML,
  title={{P}erformance analysis of outdoor {THz} links under mixture {G}amma fading with misalignment},
year={2024},
  volume={28},
  number={11},
  pages={2668-2672}
}

@ARTICLE{10806487,
  author={Li, Yuanjian and Madhukumar, A. S.},
  journal=IEEE_J_W, 
  title={Hybrid Near- and Far-Field {THz} UM-MIMO Channel Estimation: A Sparsifying Matrix Learning-Aided Bayesian Approach}, 
  year={2025},
  volume={24},
  number={3},
  pages={1881-1897},
  doi={10.1109/TWC.2024.3514141}}

@ARTICLE{10945439,
  author={Lin, Hongxin and Li, Yuanjian and Chen, Guanghui and Liu, Zening and Huang, Yongming},
  journal=IEEE_C_L, 
  title={Performance Analysis for {mmWave} Cell-Free Access Network Based on Terahertz Backhaul}, 
  year={2025},
  volume={29},
  number={6},
  pages={1181-1185},
  doi={10.1109/LCOMM.2025.3555748}}

@ARTICLE{Jemaa2025MIMO,
  author={Jemaa \emph{et al.}, Hakim},
  journal=IEEE_OJCS, 
  title={Performance and Complexity Analysis of Terahertz-Band {MIMO} Detection}, 
  year={2025},
  volume={6},
  number={},
  pages={9821-9839},
  doi={10.1109/OJCOMS.2025.3634331}}

@ARTICLE{10649605,
  author={Le, Ngoc Phuc and Alouini, Mohamed-Slim},
  journal=IEEE_J_COM, 
  title={Distributed Hybrid Active-Passive RIS-Assisted THz Wireless Systems: Performance Analysis and Optimization}, 
  year={2025},
  volume={73},
  number={2},
  pages={1399-1414},
  doi={10.1109/TCOMM.2024.3450791}}

@ARTICLE{10159392,
  author={Le, Ngoc Phuc and Alouini, Mohamed-Slim},
  journal=IEEE_J_IOT, 
  title={Performance Analysis of RIS-Aided THz Wireless Systems Over $\alpha$--$\mu$ Fading: An Approximate Closed-Form Approach}, 
  year={2024},
  volume={11},
  number={1},
  pages={1328-1343},
  doi={10.1109/JIOT.2023.3288588}}

@article{wang2022union,
  title={Union bound on the bit error rate for {MIMO-GFDM} systems},
  author={Wang, Yanpeng and Fortier, Paul},
  journal=W_P_C,
  volume={123},
  number={2},
  pages={1825--1839},
  year={2022},
  publisher={Springer}
}

@article{chatzidiamantis2011distribution,
  title={On the distribution of the sum of gamma-gamma variates and applications in RF and optical wireless communications},
  author={Chatzidiamantis, Nestor D and Karagiannidis, George K},
  journal=IEEE_J_COM,
  volume={59},
  number={5},
  pages={1298--1308},
  year={2011},
  publisher={IEEE}
}

@article{chaayra2020new,
  title={New accurate approximation for the sum of generalized gamma distributions and its applications},
  author={Chaayra, Toufik and Ben-azza, Hussain and El Bouanani, Faissal},
  journal={Applied Mathematics \& Information Sciences},
  volume={14},
  number={6},
  pages={1121--1136},
  year={2020}
}

@article{marques2019series,
  title={Series representations for densities functions of a family of distributions—application to sums of independent random variables},
  author={Marques, Filipe J and Loots, M Theodor and Bekker, Andri{\"e}tte},
  journal={Math. Methods Appl. Sci.},
  volume={42},
  number={17},
  pages={5718--5735},
  year={2019},
  publisher={Wiley Online Library}
}

@article{kuchi2011performance,
  title={Performance analysis of {ML} detection in {MIMO} systems with co-channel interference},
  author={Kuchi, Kiran and Ayyar, Arun B},
  journal=IEEE_C_L,
  volume={15},
  number={8},
  pages={786--788},
  year={2011},
  publisher={IEEE}
}

@article{sarieddeen2020overview,
  author={Sarieddeen, Hadi and Alouini, Mohamed-Slim and Al-Naffouri, Tareq Y},
  journal=IEEE_P, 
  title={{A}n overview of signal processing techniques for terahertz communications}, 
  year={2021},
  volume={109},
  number={10},
  pages={1628-1665},
  doi={10.1109/JPROC.2021.3100811}
}

@ARTICLE{tarboush9591285,
  author={Tarboush \emph{et al.}, Simon},
  journal=IEEE_J_TVT, 
  title={{T}era{MIMO}: A channel simulator for wideband ultra-massive {MIMO} terahertz communications}, 
  year={2021},
  volume={70},
  number={12},
  pages={12325-12341},
  doi={10.1109/TVT.2021.3123131}
}

@article{papasotiriou2023outdoor,
  title={Outdoor {THz} fading modeling by means of {G}aussian and {G}amma mixture distributions},
  author={Papasotiriou \emph{et al.}, E. N.},
  journal=Sci_Rep,
  volume={13},
  number={1},
  pages={6385},
  year={2023}
}

@article{papasotiriou2021experimentally,
  title={An experimentally validated fading model for {THz} wireless systems},
  author={Papasotiriou \emph{et al.}, E. N.},
  journal=Sci_Rep,
  volume={11},
  number={1},
  pages={18717},
  year={2021}
}

@article{payami2020accurate,
  title={Accurate variable-order approximations to the sum of $\alpha$--$\mu$ variates with application to {MIMO} systems},
  author={Payami, Mostafa and Falahati, Abolfazl},
  journal=IEEE_J_W,
  volume={20},
  number={3},
  pages={1612--1623},
  year={2021},
}

@inproceedings{uddin2014performance,
  title={Performance analysis of {N}akagami-m fading massive {MIMO} channels with linear receivers},
  author={Uddin \emph{et al.}, M. B.},
  booktitle=ICCIT,
  pages={510--513},
  year={2014},
  organization={IEEE}
}

@INPROCEEDINGS{kobayashi2014performance,
  author={Kobayashi, Ricardo Tadashi and Ciriaco, Fernando and Abrão, Taufik},
  booktitle={Proc. Int. Telecommun. Symp. (ITS)}, 
  title={Performance and complexity analysis of sub-optimum {MIMO} detectors under correlated channel}, 
  year={2014},
  pages={1-5},
  doi={10.1109/ITS.2014.6948035}}

@book{kilbas2004h,
  title={H-transforms: Theory and Applications},
  author={Kilbas, Anatoly A},
  year={2004},
  publisher={CRC press}
}

@article{gautschi1999quadrature,
  author  = {Walter Gautschi},
  title   = {Orthogonal Polynomials and Quadrature},
  journal={Electron. Trans. Numer. Anal.},
  volume  = {9},
  pages   = {65--76},
  year    = {1999}
}

@book{folland1999real,
  author    = {Gerald B. Folland},
  title     = {Real Analysis: Modern Techniques and Their Applications},
  edition   = {2},
  publisher = {John Wiley \& Sons},
  address   = {New York, NY, USA},
  year      = {1999}
}

@book{nist2010handbook,
  editor    = {F. W. J. Olver and D. W. Lozier and
               R. F. Boisvert and C. W. Clark},
  title     = {{NIST} Handbook of Mathematical Functions},
  publisher = {Cambridge University Press},
  year      = {2010}
}

@electronic{website_wolfram,
 title     = "Meijer {G}-function: integration",
 url       = "https://functions.wolfram.com/HypergeometricFunctions/MeijerG/21/02/03/01/0001/"
}

@ARTICLE{Sarieddeen8186206, 
author={Sarieddeen, Hadi and Mansour, Mohammad M and Chehab, Ali}, 
journal=IEEE_J_COM, 
title={{L}arge {MIMO} detection schemes based on channel puncturing: performance and complexity analysis}, 
year={2018}, 
volume={66}, 
number={6}, 
pages={2421-2436},
}

@article{tarboush2022single,
  title={{S}ingle- versus multicarrier terahertz-band communications: a comparative study},
  author = {Tarboush \emph{et al.}, S.},
  journal=IEEE_OJCS,
  year={2022},
  volume={3},
  pages={1466-1486}
}

@ARTICLE{8610080,
  author={Boulogeorgos, Alexandros-Apostolos A and Papasotiriou, Evangelos N and Alexiou, Angeliki},
  journal=IEEE_O_ACC, 
  title={{A}nalytical performance assessment of {THz} wireless systems}, 
  year={2019},
  volume={7},
  number={},
  pages={11436-11453},
}

@book{simon2001digital,
  title={{D}igital communication over fading channels},
  author={Simon, Marvin K and Alouini, Mohamed-Slim},
  year={2001},
  publisher={New York: Wiley}
}

@inproceedings{ozcelik2005makes,
  title={What makes a good {MIMO} channel model?},
  author={Ozcelik, M and Czink, Nicolai and Bonek, Ernst},
  booktitle = {Proceedings of the IEEE 61st Vehicular Technology
               Conference (VTC Spring)},
  volume    = {1},
  pages     = {156--160},
  year      = {2005},
}

@book{prudnikov1986integrals,
  title={Integrals and series: special functions},
  author = {Prudnikov, A. P. and Brychkov, Yu. A.
          and Marichev, O. I.},
  volume={2},
  year={1986},
  publisher={CRC press}
}

@ARTICLE{jornet2024evolution,
  author={Jornet \emph{et al.}, Josep M},
  journal=IEEE_J_PROC, 
  title={{T}he evolution of applications, hardware design, and channel modeling for terahertz ({TH}z) band communications and sensing: ready for 6{G}?}, 
  year={2025},
    volume={113},
    number={9},
    pages={920--951},
  doi={10.1109/JPROC.2024.3412828}}

@article{sarieddeen2023bridging2,
title={{B}ridging the complexity gap in {Tbps-achieving THz-band} baseband processing},
  author={Sarieddeen \emph{et al.}, Hadi},
  journal=IEEE_M_WC,
  year={2024},
  volume={31},
  number={5},
  pages={287-294},
}

@article{kotz1967series,
  title={Series representations of distributions of quadratic forms in normal variables II. Non-central case},
  author={Kotz, Samuel and Johnson, Norman L and Boyd, DW},
  journal={Ann. Math. Statist.},
  volume={38},
  number={3},
  pages={838--848},
  year={1967},
  publisher={JSTOR}
}

@inproceedings{sagias2005distribution,
  title={On the distribution of the sum of generalized Gamma variates and applications to satellite digital communications},
  author={Sagias \emph{et al.}, Nikolaos C},
  booktitle={Int. Symp. Wirel. Commun. Syst (ISWCS)},
  pages={785--789},
  year={2005},
  organization={IEEE}
}

@article{sandhu2002space,
  title={Space-time block codes: A capacity perspective},
  author={Sandhu, Sumeet and Paulraj, Arogyaswami},
  journal=IEEE_C_L,
  volume  = {4},
  number  = {12},
  pages   = {384--386},
  year={2000},
  publisher={IEEE}
}
\end{document}